\documentclass[a4paper,fleqn]{cas-dc}

\ExplSyntaxOn
\cs_gset:Npn \__first_footerline:
{
    \group_begin:
    \small
    \sffamily
    \__short_authors:
    \group_end:
}
\ExplSyntaxOff

\usepackage{cuted}
\usepackage{etoolbox}
\AfterEndEnvironment{strip}{\leavevmode}
\usepackage[numbers]{natbib}
\usepackage[acronym]{glossaries}
\usepackage{amsmath}
\usepackage{amsthm}
\usepackage{bbm}
\usepackage{amssymb}
\usepackage{lipsum} 
\usepackage{tikz}
\usetikzlibrary{arrows.meta, positioning, fit, calc, shapes.geometric, decorations.pathreplacing, backgrounds, arrows.meta, shadows}

\usepackage{moresize}
\usepackage{subcaption}
\usepackage{graphicx}
\usepackage{rotating}
\usepackage{xurl}
\usepackage{float}
\usepackage{caption}
\usepackage{hyperref}
\usepackage{thmtools}
\usepackage{tabularx}
\usepackage{adjustbox}
\newcount\Comments  
\usepackage{color}
\definecolor{darkgreen}{rgb}{0,0.5,0}
\definecolor{purple}{rgb}{1,0,1}
\newcommand{\kibitz}[2]{\ifnum\Comments=1\textcolor{#1}{#2}\fi}

\newcommand{\kizito}[1]{\kibitz{red}      {[Kizito: #1]}}
\newcommand{\rabiu}[1]{\kibitz{blue}      {[Rabiu: #1]}}

\newcommand{\qstar}{%
\mathord{\ooalign{\hss\raise1.2ex\hbox{$\scriptstyle *$}\hss\cr$q$\cr}}%
}
\newcommand{\xstar}{%
\mathord{\ooalign{\hss\raise1.2ex\hbox{$\scriptstyle *$}\hss\cr$x$\cr}}%
}

\newcommand{\qvstar}{%
\mathord{\ooalign{\hss\raise1.9ex\hbox{$\scriptstyle *$}\hss\cr$\Vec{q}$\cr}}%
}

\newcommand{\psistar}{%
\mathord{\ooalign{\hss\raise1.3ex\hbox{$\scriptstyle *$}\hss\cr$\psi$\cr}}%
}

\def\tsc#1{\csdef{#1}{\textsc{\lowercase{#1}}\xspace}}
\tsc{WGM}
\tsc{QE}
\tsc{EP}
\tsc{PMS}
\tsc{BEC}
\tsc{DE}

\newtheorem{theorem}{Theorem}
 
 \newdefinition{rmk}{Remark}
 \newproof{pf}{Proof}
 \newproof{pot}{Proof of Theorem \ref{thm2}}

\makeatletter
\newtheoremstyle{pkstyle}%
{}{}
{\itshape}
{}
{\bfseries}
{}
{0.5em}
{\thmname{#1}\thmnumber{#2.}\thmnote{ (#3)}}
\makeatother

\theoremstyle{pkstyle}

\newtheorem{aggregate}{PKA}

\newtheorem{pathwisefirst}{PKB}

\newtheorem{pathwisesecond}{PKB}

\newtheorem{window}{PKC}

\begin{document}
\let\WriteBookmarks\relax
\def\floatpagepagefraction{1}
\def\textpagefraction{.001}
\shorttitle{Conservative Reliability Assessment of Continually Learning Software}
\shortauthors{R. T. Muhammad and K. Salako}

\title[mode=title]{In Learning We Trust? Conservative Reliability Assessment of Continually Learning Software}





\author[1]{Rabiu Tsoho Muhammad}[
    orcid=0009-0002-0700-6344]
\ead{rabiu-tsoho.muhammad@city.ac.uk}

\credit{Conceptualization, Methodology,
Formal analysis, Visualization, Software, Investigation, Writing - original draft,
Writing - review \& editing}

\affiliation[1]{
    organization={The Centre for Software Reliability,
    Department of Computer Science,
    City St. George's, University of London},
    addressline={Northampton Square},
    postcode={EC1V 0HB},
    country={United Kingdom}
}

\author[1]{Kizito Salako}[
    orcid=0000-0003-0394-7833]
\ead{k.o.salako@city.ac.uk}

\credit{Conceptualization, Methodology,
Formal analysis, Supervision,
Writing - review \& editing}



\begin{abstract}
Continually learning safety-critical software poses a fundamental reliability assessment challenge, because the software's failure propensity can change in response to feedback the software receives whenever it succeeds or fails during operation. A sufficiently effective learning algorithm can be expected to improve the software as operational experience accumulates---operational evidence of such improvements (e.g. favourable sequences of software successes and failures) can engender confidence that the software is very likely to succeed on future tasks. Conservative software reliability claims must therefore balance three interacting considerations: learning-induced reliability variability, evidence-based confidence in the effectiveness of the learning algorithm, and operational evidence comprising observed software successes and failures. By extending \textit{conservative Bayesian inference} (CBI) methods for software reliability assessments, we show that reliability claims can be sensitive both to the form and strength of confidence that can justifiably be placed in the learning algorithm and to the horizon of past software operation over which that confidence is expressed. Strikingly, even very high, justifiable confidence in a highly effective learning algorithm may nevertheless support a very high probability of the software failing its next task, despite a failure-free operational history. We show how this and more favourable conservative claims can arise in practice.
\rabiu{Journal requires max of $200$ words}\end{abstract}




\maketitle

\section*{List of Acronyms and Symbols}

\begingroup
\small
\setlength{\tabcolsep}{3pt}
\renewcommand{\arraystretch}{0.95}

\noindent\begin{tabular}{ll}
\textbf{Acronym} & \textbf{Description} \\
AI      & Artificial Intelligence \\
AMLAS & Assurance of Machine Learning for use \\
& in Autonomous Systems \\
ASIL    & Automotive Safety Integrity Level \\
AV      & Autonomous Vehicle \\
CBI     & Conservative Bayesian Inference \\
CII    & Confidence In Improvement\\
CLEAR  & Continual Learning with Experience and Replay\\
DNN     & Deep Neural Network\\
EWC    &Elastic Weight Consolidation\\
FuSa    & Functional Safety \\
GEM     &Gradient Episodic Memory\\
GNSS    & Global Navigation Satellite System \\
IMU     & Inertial Measurement Unit \\
IVT     & Intermediate Value Theorem\\
LLM & Large Language Model \\
MAS     & Memory Aware Synapses \\
ML      & Machine Learning \\
MPC     & Model Predictive Controller\\
NWTES  &Not Worse Than the Existing System\\
ODD     & Operational Design Domain \\
pfd     & Probability of Failure on Demand \\
PK      & Prior Knowledge \\
RAM & Reliability
Assessment Model \\
RSS     & Responsibility-Sensitive Safety \\
SIL & Safety Integrity Level \\
SOTIF   & Safety of the Intended Functionality \\
SRGMs   &Software Reliability Growth Models\\
UI      & Unconditional Improvement\\
VCN    & Vehicle Control Network\\





V\&V    & Verification and Validation \\
\end{tabular}

\noindent\begin{tabular}{ll}
\textbf{Symbol} & \textbf{Description} \\

$\Sigma^{(i)}$
& Random binary outcome on demand $i$ \\

$\sigma^{(i)}$
& Realisation of $\Sigma^{(i)}$\\

$\vec{\Sigma}_{1:n}$
& Random vector of first $n$ outcomes \\

$\vec{\sigma}$
& Binary history \\

$\vec{\sigma}^*$
& Particular observed binary history \\

$\vec{\sigma}_k$ & $k$th possible binary history\\

$\vec{\sigma}^*_w$ & Failure-free sequence of length $w$ including\\
& next-demand success \\

$n$
& Number of observed demands \\

$w$
& Length of the recent failure-free window \\
&including success on the next demand \\

$\mathcal S$
& Binary outcome state space, $\{0,1\}$ \\

$U$
& Set of binary histories of length $n$ \\

$m$
& Total number of possible histories, $m=2^n$ \\

$Q^{(i)}$ & Transition matrix on demand $i$ \\

$Q^{(1)}_1$
& Unknown probability of first-demand failure \\

$Q^{(i)}_{01}$
& Failure probability following success \\

$Q^{(i)}_{11}$
& Failure probability following failure \\

$ Q$ & Common transition matrix\\

$\vec Q$ &Random reliability-parameter vector \\

$\vec q$  &Reliability-parameter vector realisation  \\

$\qvstar$& worst-case support locations \\
$a,b$
& Lower/upper bounds on probabilities of:\\
&initial success; success following success \\
$G_{\vec{\sigma}}(\vec q)$
& Likelihood of observing history $\vec{\sigma}$ \\
$L_{\vec{\sigma}}(\vec q)$
& Likelihood of $\vec{\sigma}$ followed by success \\

$L(\vec q)$
& Probability of next-demand success, \\
& marginalised over all possible histories \\

$L_{\vec{\sigma}^*_w}(\vec q)$
& Failure-free window probability given $\vec q$ and\\
& immediately preceding outcome (if any) \\

$\mathcal D$
& Set of admissible prior distributions \\
${\Theta}$ & Parameter space \\

$\Theta_{\mathrm{feas}}$
& Subset of $\Theta$ satisfying PK support bounds \\

$\widetilde{\Theta}$ & The reduced parameter space $[0,1]^2$  \\
$\mathbbm P$
& Prior distribution \\

$x_j$
& Prior mass assigned to partition subset $A_j$ \\

\end{tabular}

\par\newpage

\noindent\textbf{Acronyms and Symbols (continued)}\par\smallskip

\noindent\begin{tabular}{ll}
\textbf{Symbol} & \textbf{Description} \\

$\phi_n^*$
& Conservative posterior probability of\\
&success on the next demand\\

$l$
& Lower bound for aggregate/path-wise PK \\

$l_1,l_2$
& Window-PK lower and upper bounds \\

$\varepsilon$
& Target reliability threshold \\
$\rho$
& Ratio of $\varepsilon$ to its upper bound $b^w$ \\

$\theta$
& Prior confidence in meeting the target \\
&reliability threshold $\varepsilon$\\


$A_S$
& Parameter subset where precisely the paths \\
& indexed by $S$ have probabilities in $[l,\varepsilon)$ \\

$x_S$
& Prior probability mass assigned to partition subset $A_S$ \\

$\mathcal M_{\mathrm{miss}}$
& Collection of index sets $S$ with $A_S=\emptyset$ \\

$\mathcal X$
& Polytope of PK-admissible vectors of $\mathbb{P}(A_S)$ \\

$h_\phi(\vec q)$
& Dinkelbach difference function \\

$m_S(\phi)$
& Infimum of $h_\phi$ over non-empty $A_S$;
zero otherwise \\

$\mathcal N_S(\phi)$
& Minimisers of $h_\phi$ over the closure \\
& of $A_S$ relative to $\Theta_{\mathrm{feas}}$ \\

$F(\phi)$
& Residual function with unique root $\phi_n^*$ \\
$x^*$
& Optimal vector of $\mathbb{P}(A_S)$ \\

$\mathcal S_{x^*}$
& Collection of index sets $S$ for which $x_S^*>0$
\end{tabular}
\par\endgroup

\rabiu{ensure every paragraph has a topic sentence}
\section{Introduction}\label{sec_intro}
\rabiu{do not limit discussion to classifiers only; replace "classifier" with more general term}
Recent advances in \textit{machine learning} (ML) suggest next-generation autonomous safety-critical systems will increasingly
incorporate ML components
\cite{kuwajima2020engineering,paterson2025safety,perez2024artificial},
including components that update continually using accumulated operational experience \cite{stocco2022confidence}. Whenever a situation arises
that could require the software to act---i.e. whenever a \emph{demand}
occurs---the software responds and its internal
parameters are updated using the resulting operational experience. For example,
Stocco and Tonella~\cite{stocco2022confidence} develop a
continual-learning framework for a misbehaviour predictor in an
autonomous-driving system, where in-field behavioural data is used to
adapt the predictor to changes in the nominal data distribution. More
generally, continual-learning concerns the adaptation of
learning models as data distributions and operating conditions evolve
\cite{hadsell2020,nagabandi2018deep,parisi2019}.

Learning-enabled software may be evaluated using operational data without the software's outputs affecting live operation; e.g. Corbin et
al.~\cite{corbin2023deployr} demonstrate silent prospective
deployment of ML classifiers that process real operational inputs without
their predictions entering a clinical workflow. Athni Hiremath and
Bajcinca~\cite{HiremathBajcinca2026} propose a hybrid autonomous-driving
architecture in which a \textit{deep neural network} (DNN)-based \emph{vehicle
control network} (VCN) operates in shadow mode while a \textit{model
predictive controller} (MPC) retains vehicle control. The VCN learns and progressively assumes control as sufficient
trust is established.

Consider deployed software that remains fixed while initially identical shadow software operates concurrently on the
operational stream. On each demand, the shadow processes operational experience without influencing the live system and updates its internal parameters. Successive demands are processed by successive learned states of
the shadow. The updates can cause variation in the shadow's reliability
characteristics as learning proceeds. The shadow is assessed before any approved replacement of the deployed software.

Assessing the shadow requires evidence about its reliability.
For on-demand software, reliability is typically characterised by a 
\textit{probability of failure on demand} (\emph{pfd}) whose value is not known to the assessor. To overcome this uncertainty when making reliability claims based on the \emph{pfd}, the assessor supports their claims using  ancillary evidence, such as operational testing,
experience with similar systems, development and verification evidence,
architectural information, and expert judgement
\cite{littlewood1995,littlewoodconservative,bishop2010toward,
popov201398}. 

 Bayesian inference allows assessors to update their beliefs about the software's \textit{pfd} using operational evidence \cite{bishop2010toward,littlewood1995,strigini2013software}. Before observing such evidence, the assessor represents their beliefs about possible \textit{pfd} values as a prior distribution. However, fully specifying this prior is difficult and risks omitting beliefs the assessor holds, or introducing unjustified ones, potentially leading to overly optimistic or pessimistic reliability claims. In \textit{conservative Bayesian inference} (CBI), the assessor instead specifies only those aspects of the prior justified by available reliability evidence, defining a set $\mathcal{D}$ of admissible priors. After observing operational evidence, the assessor obtains a conservative reliability claim by optimising a posterior reliability measure over $\mathcal{D}$ \cite{bishop2010toward,strigini2013software}.

Early CBI formulations assess software with fixed \emph{pfd}, treating successive operational
outcomes as an \textit{independent and identically distributed}
(\textit{i.i.d.}) Bernoulli process whose parameter is the unknown \emph{pfd}
\cite{bishop2010toward,strigini2013software,zhao2015conservative,
zhao2019assessing}. Subsequent CBI research relaxes i.i.d. \cite{salako2023independence,salako2024demonstrating} and
addresses the use of operational evidence across related systems and
software changes
\cite{zhao2018previoussystems,littlewood2020reliability,
AghazadehChakherlouStrigini2024PreChange}. See Section~\ref{sec_cbi_literature} for more details.

For continually learning software, accumulated operational evidence cannot generally be treated as observations from a process with fixed reliability. The assessor must account for both random reliability evolution and uncertainty about learning effectiveness. This raises three questions: \textbf{i)} ``How can the assessor's uncertainty about learning effectiveness be incorporated into the assessment?'', \textbf{ii)} ``What conservative reliability claims are justified when reliability evolves through learning?'', and \textbf{iii)} ``How do these claims change when further learning no longer alters the software's reliability characteristics?''. \rabiu{we need to revisit this part to ensure consistency with what we actually did}We address these by extending CBI methods to assess continually learning software. The key research contributions are:

\begin{enumerate}
    \item a sequential reliability model for continually
    learning on-demand software, which accommodates dependent software outcomes and changing reliability without prescribing the evolution law
    (Section~\ref{sec_meth}).

    \item three formulations of assessors' uncertainty
    about learning effectiveness. Strong, evidence-based
    confidence in high next-demand reliability (averaged over
    sequences of successes and failures) permits a next-demand
    failure probability of $1$, even after failure-free operation. Prior beliefs about the probability of each possible sequence ending in next-demand success avoid this, but at rapidly prohibitive evidential, elicitation and computational cost (Sections~\ref{sec_pk}, \ref{sec_theorem12_disc}).

    \item four theorems deriving conservative next-demand success probabilities from operational evidence and justified beliefs. With beliefs about fixed-length success sequences that include the next demand, further successes can weaken assurance when reliability varies, but strengthen assurance when reliability remains fixed. Prior beliefs limit assurance despite extensive successful testing (Section~\ref{sec_res}).

    \item practical guidance on deriving sequences from
    operational records, grounding both beliefs and fixed-reliability assumptions in engineering evidence, and examining conclusions under alternative judgements as evidence accumulates
    (Sections~\ref{sec_meth} and~\ref{sec_practical_guidance}).
\end{enumerate}

The paper is organised as follows.
Section~\ref{sec_related_work} reviews related work.
Section~\ref{sec_meth} presents the proposed CBI methodology and learning-effectiveness belief formulations, while Section~\ref{sec_res} derives the corresponding
conservative reliability assessments. Section~\ref{sec_disc} discusses
their interpretation and practical implications.
Section~\ref{sec_limitation} presents limitations and future work, ending with the conclusion in Section~\ref{sec_conclusion}.

\section{Related Work}\label{sec_related_work}

\subsection{Safety Standards}


The assurance of safety-critical systems is supported by \textit{functional safety} (FuSa) standards. IEC~61508 provides a framework for electrical, electronic, and programmable electronic safety-related systems, including lifecycle requirements and \textit{safety integrity levels} (SILs) \cite{iec61508}. Its automotive adaptation, ISO~26262, introduces \textit{automotive safety integrity levels} (ASILs), determined through hazard analysis based on severity, exposure, and controllability \cite{iso26262}.


These standards primarily address conventional engineering lifecycles and do not directly provide assurance methods for ML components that continue adapting after deployment \cite{paterson2025safety,soleimani2026unified}. ML also poses assurance challenges involving training and verification data, generalisation beyond training/validation conditions, and complex, variable operating environments \cite{amodei2016concreteproblemsaisafety,burton2023uncertainty}.


Complementary standards address some of these challenges. ISO~21448 addresses hazards arising from functional insufficiencies under the \textit{safety of the intended functionality} (SOTIF) framework \cite{iso21448}, while UL~4600 provides a technology-agnostic framework for evidence-supported safety arguments for autonomous systems \cite{ul4600}. ISO/PAS 8800 addresses safety risks associated with AI elements in road vehicles \cite{iso_pas8800}. Soleimani and Sari~\cite{soleimani2026unified} integrate ISO~26262, ISO~21448, and UL~4600 into a unified framework for automated-vehicle safety assurance.

Related research provides more specific ML assurance methods. Dong et
al.~\cite{dong2023} propose a model-agnostic \textit{reliability
assessment model} (RAM) that combines operational-profile information
with robustness-verification evidence to estimate the reliability of
pre-trained ML classifiers. Paterson et al.~\cite{paterson2025safety}
propose \textit{assurance of machine learning for use in autonomous systems} (AMLAS), a six-stage methodology integrating safety assurance
with the ML lifecycle from safety requirements through deployment and
monitoring. RAM does not model successive changes in a classifier's
reliability characteristics as operational experience accumulates. AMLAS accommodates through-life monitoring and operational updates, but leaves unaddressed the problem of deriving conservative quantitative reliability claims from operational histories of continually learning software. We address these problems.

\subsection{ML Software Usage in Safety-critical Systems}

ML has been applied in safety- and security-relevant applications including transportation \cite{kuwajima2020engineering},
healthcare \cite{ehteshami2017diagnostic}, and nuclear energy
\cite{ayodeji2022deep}. Autonomous driving is a prominent example, with
ML supporting functions such as perception, prediction, and planning
\cite{hu2023planning}.

Continual-learning approaches have also been investigated for
safety-relevant autonomous-driving functions. We referenced Stocco and
Tonella's work which uses \emph{deep neural networks} (DNN) \cite{stocco2022confidence}. Chen et
al.~\cite{chen2025continualdriving} propose a vehicle--cloud continual
reinforcement-learning framework for motion planning, in which driving
strategies are updated using operational experience. For perception,
Verwimp et al.~\cite{verwimp2023clad} investigate continual learning for
object classification and detection under naturally occurring
distribution shifts in chronological driving-data streams.

The use of ML in safety-critical functions raises questions about
how performance should be assessed. Gharib et
al.~\cite{gharib2022properness}, considering binary classifiers used as
error, intrusion, or failure detectors, show that 
assessments should account for the distribution of misclassifications.


Continually learning software poses an additional reliability assessment challenge: successive operational outcomes may arise from learned states with different reliability characteristics. Existing work does not establish how the assessor should conservatively use these outcomes to assess the evolving software. The following subsection reviews some Bayesian approaches to assessing software with changing reliability characteristics.

\subsection{Bayesian Assessment of Evolving Software}

Bayesian methods have long been used in reliability
assessment to combine prior information with operational
evidence. Martz et al.~\cite{martz1988bayesian} develop a
Bayesian procedure for estimating series-system reliability using prior
and test information at different system levels. Littlewood et
al.~\cite{littlewood2002diverse} use Bayesian inference to assess the
\emph{pfd} of a diverse fault-tolerant software-based system from
observed system behaviour. These approaches update uncertainty about
reliability using available evidence without modelling reliability
growth across successive software modifications.

Bayesian methods have also been developed for evolving software
reliability. Littlewood and Verrall~\cite{littlewood1973bayesian} model
reliability growth across successive periods of operation and
programmer intervention. Subsequent approaches represent reliability
evolution through stochastic models, including non-homogeneous
autoregressive processes \cite{singpurwalla1992nonhomogeneous},
state-space models \cite{chen1994kalman}, and non-homogeneous
Poisson-process models \cite{kuo1996bayesian}.

Bayesian assessment has also been considered following changes to
safety-critical systems. Popov~\cite{popov201398}
assesses an upgraded legacy system using reliability information from a
more detailed model of the new component to update predictions for the
overall system. Zhao et
al.~\cite{zhao2019assessing} analyse road-testing data containing
software updates and use \textit{software reliability growth models}
(SRGMs) to forecast changing disengagement rates.

These studies show that Bayesian reliability assessment can accommodate
changing reliability through specified reliability-growth or evolution
models and discrete software changes. In contrast, for continually learning software, operational evidence
accumulates while successive learned states may have different
reliability characteristics, without sufficient evidence to prescribe a
particular stochastic model for how those characteristics evolve. 

\subsection{Conservative Bayesian Reliability Assessment}\label{sec_cbi_literature}

CBI belongs to a broader tradition of Bayesian inference under partial or imprecise probabilistic specification. The imprecise-probability framework replaces the probability of an event with an interval whose end-points bound the probability. Coolen~\cite{coolen2004imprecise} describes the application of this framework to reliability analysis. For a given set of events, the intervals associated with the event probabilities define a collection of admissible priors: each prior assigns a probability value for each event that lies in the respective interval. 

Berger~\cite{berger1990robust} uses a class of admissible prior distributions to assess robustness by determining the range of posterior quantities as the prior varies over that class. Specific constructions include the $\epsilon$-contamination classes studied by Berger and Berliner~\cite{BergerBerliner1986AoS}, in which a specified base prior is mixed with a class of contaminating distributions. Moreno and Cano~\cite{moreno1991robust} consider a partially specified version of this construction, where only selected quantiles of the contaminating distribution are known. They derive ranges of posterior means and probabilities over the resulting prior class. More generally, Lavine~\cite{lavine1991sensitivity} formulates Bayesian sensitivity analysis in terms of classes of priors and sampling distributions, deriving the corresponding ranges of posterior quantities. Wasserman et al. ~\cite{wasserman1993linearization} consider classes defined by partial prior information and compute upper posterior expectations using linearization as the prior varies over the class. These robust-Bayesian constructions are related to the broader theory of imprecise probabilities; see Walley~\cite{walley1991statistical}.

CBI applies this general principle to dependability and reliability assessment. Rather than requiring a complete prior distribution, it imposes only prior constraints justified by available evidence---so-called \emph{prior knowledge} (PK). These constraints define the set of admissible priors $\mathcal D$; Bayesian updating is performed for each prior, and a conservative claim is obtained by optimising the posterior quantity of interest over $\mathcal D$. Bishop et al.~\cite{bishop2010toward} consider PKs expressed as confidence in a fixed software \textit{pfd} lying below a specified bound. They derive the worst-case posterior probability of failure on the next demand after observing failure-free operation. Accumulating failure-free operational evidence reduces this conservative posterior probability, but under the PK specifications it converges to the \textit{pfd} bound specified in the PKs and cannot fall below it. They then augment the same prior specification by assigning positive prior probability to the software being fault-free. Retaining the original \textit{pfd}-bound PK while adding this fault-freeness belief allows failure-free operational evidence to reduce the conservative posterior failure probability below the original bound.

Further work examined the role of PKs about software fault-freeness or perfection. Strigini and Povyakalo~\cite{strigini2013software} combine prior confidence in software fault-freeness with failure-free operational evidence to derive conservative predictions of success on future demands. Zhao et al.~\cite{zhao2015conservative} instead consider the probability that the software is perfect. They show how failure-free operation can update this probability and demonstrate that, without sufficiently informative prior constraints on the \textit{pfd} of an imperfect system, even extensive failure-free operation may provide only limited conservative evidence of perfection.

 CBI research also considers transferring reliability evidence across systems or assessment contexts. Zhao et al.~\cite{zhao2018previoussystems} incorporate operational experience from previous similar systems produced using the same development process. Littlewood et al.~\cite{littlewood2020reliability} consider replacement of an existing system $A$ by a system $B$ believed to be no worse, using \emph{not-worse-than-existing-system} (NWTES) beliefs about their relative reliability. They show that reliability information about $A$ cannot in general be transferred to $B$ as though it were direct evidence about $B$; even with complete confidence in the NWTES belief, naive transfer can produce an optimistic posterior assessment. Salako et al.~\cite{salako2021generalised} generalise this to related situations in which the system, its operating environment, or both may differ. They formulate \textit{ confidence in improvement} (CII) beliefs and show that the form and strength of beliefs can materially affect reliability claims.

Aghazadeh-Chakherlou et al.'s \emph{unconditional improvement} (UI) beliefs assume that an assessor's confidence that the post-change system is not worse than the pre-change system would remain unchanged, regardless of what they might learn about the pre-change system's reliability \cite{ChakherlouSalakoStrigini2022ArguingSafety}. Aghazadeh-Chakherlou and Strigini~\cite{AghazadehChakherlouStrigini2024PreChange} examine the use of failure-free pre-change operational evidence for assessing reliability after a change. They show such evidence can substantially support the post-change assessment, particularly when post-change operational evidence is limited, but this depends on the confidence that the change has not degraded dependability. Thus, discarding pre-change evidence can be unnecessarily conservative, whereas treating it as direct post-change evidence can be overly optimistic. Aghazadeh-Chakherlou and Strigini~\cite{chakherlou2024impact} further show that different mathematical translations of engineering beliefs about a changed system can alter the resulting conservative predictions.

Other forms of uncertainty and modelling assumptions that affect conservative reliability assessment have been examined. Salako~\cite{salako2020loss} applies CBI to binary classifiers and identifies a trade-off between reliability and failure-loss size. Assumptions about dependence between operational executions can also fundamentally affect what is learnt from operational evidence. Salako and Zhao~\cite{salako2023independence} show how uncertainty about independence can be incorporated into assessments, allowing conservative \textit{pfd} bounds to be obtained without assuming statistically independent executions. They also show that imposing independence when dependence remains plausible can produce optimistic reliability claims. Salako and Zhao~\cite{salako2024demonstrating} develop this treatment further, examining how alternative PKs concerning dependence affect reliability demonstration. Under some PKs, failure-free evidence does not strengthen the reliability claim and eventually reduces confidence in the required reliability level being satisfied. Thus, the evidential value of failure-free evidence depends on both the observations and how dependence between executions is represented in the PKs.

Salako and Muhammad~\cite{salako2025conservative} extend CBI to operational histories containing both successes and failures and derive worst-case posterior probabilities of no failure over future demands. For fixed PKs and prediction horizon, their results show that accumulating successes strengthens the conservative reliability claim, whereas observed failures weaken it. They also show how, under some PKs, a failure can impose a limit on the reliability claim that subsequent failure-free operation can establish. Their later work~\cite{salako2026impact} examines the fidelity of the operational evidence itself, particularly whether different types of failure are distinguished in the recorded data. Reliability claims based on coarse success/failure records can be optimistic relative to assessments using more detailed failure information, even when the coarse data are analysed conservatively. Thus, the resulting conservative claim depends on the amount of operational evidence, on the distinctions retained in that evidence, and on the PKs and statistical model used to represent it.

Salako and Muhammad~\cite{salako2026fixedpoint} develop fixed-point characterisations of extremal distributions for robust-inference problems under partial distributional specification. Their framework provides conditions under which optimisation over admissible distributions can be reduced to discrete extremal distributions and characterises the locations and masses of their support points. We use this framework.


In contrast with previous CBI applications with PKs that relate reliability before and after a
discrete change, the PKs in Section~\ref{sec_meth} express prior confidence about reliability-related
events associated with learning across successive operational demands---this constrains the admissible priors over potentially evolving
reliability parameters. Demands are discrete event times at
which the current software produces an outcome and learns from the newly available experience
\cite{widmer1996learning,bifet2007learning,rolnick2019experience}.
In particular, Section~\ref{sec_pk} develops three such PK formulations---history-agnostic,
history-robust, and recent-history-selective---while
Section~\ref{sec_res} derives their corresponding conservative
reliability claims.


\section{Methodology}\label{sec_meth}
\rabiu{revise deep learning notes to explain why learning takes place (and why not if possible) on each demand}
We present a CBI model for
assessing ML-based safety-critical software that continually learns from experience.

\subsection{Assessment Problem}
\label{subsec_assessment_prob}

The objective is to assess the reliability of ML software that evolves as
operational experience accumulates.
We assume an architecture with deployed software that remains fixed and,
in parallel, continually learning shadow-software that is initially
identical to the deployed software---shadow continual learning has
precedent in autonomous-driving \cite{HiremathBajcinca2026}.
As operational demands arise, data concerning the demands, the
corresponding executions of the deployed software, and relevant aspects
of the state of the operational environment are logged to support
continual learning by the shadow. The shadow learns from operational experience without influencing the
operational system. Appropriate assurance activities (for examples, see Section~\ref{sec_practical_guidance}) are undertaken to assess the
shadow as it learns, including the reliability assessment that is
the focus of this paper.
The shadow eventually replaces the deployed software upon satisfying
the requisite assurance and approval requirements.

For each successive operational demand, the shadow in its current learned
state processes the demand and generates an output. After each demand,
the shadow's internal parameters are updated using the newly available
operational experience, typically in conjunction with retained experience
from earlier demands and, where appropriate, other training data.
The update takes place before the shadow processes the next demand; so,
successive outputs may be generated by successive learned states.

The shadow may need to operate asynchronously with the deployed software; e.g. obtaining suitable learning feedback may require further
investigation of operational experience through counterfactual analysis
or simulation. Despite such delays, learning remains an ongoing process
driven by the accumulation of operational experience. Moreover, when an
approved shadow replaces the deployed software, a new shadow is
instantiated to continue learning from subsequent operational experience.
So, continual learning takes place throughout the operational life of
the system.

Successive updates to the shadow's internal parameters do not imply that
the software's reliability characteristics must change after every
demand; the reliability model merely ``allows'' reliability to change as
learning proceeds. At an assessment point, the assessor uses the recorded
shadow outputs and associated evaluation evidence, including evidence
obtained through any subsequent investigations, to determine whether
each demand was handled successfully or not. This produces a
chronological binary history. The ordering of the outcomes is retained
to account for possible operational/learning dependence.

\subsection{Sequential Reliability Model for Evolving-Software Success/Failure Outcomes}
\label{sec_markov_model}

At an assessment point, the assessor has a
chronological binary history of length $n$. Let random variable $\Sigma^{(i)}\in\{0,1\}$ denote the assessed outcome on the $i^{\mathrm{th}}$ demand, where $0$ is
success and $1$ is failure. A realisation of $\Sigma^{(i)}$ is $\sigma^{(i)}$, where
\[
\sigma^{(i)}
=
\begin{cases}
0, & \text{if the $i^{\mathrm{th}}$ demand is assessed as a success},\\
1, & \text{if the $i^{\mathrm{th}}$ demand is assessed as a failure}.
\end{cases}
\]
The observed history is $\vec{\sigma}
=
\bigl(\sigma^{(1)},\ldots,\sigma^{(n)}\bigr)$. Conditional on its unknown reliability parameters, the sequence
$\{\Sigma^{(i)}\}_{i=1}^{n+1}$ is modelled as a two-state,
time-inhomogeneous discrete-time process with state space
$\mathcal{S}=\{0,1\}$. Let
\[
\vec Q
=
\left(
Q^{(1)}_{1},
Q^{(2)}_{01},Q^{(2)}_{11},
\ldots,
Q^{(n+1)}_{01},Q^{(n+1)}_{11}
\right)
\]
be the random vector of unknown reliability parameters, taking
values in $\Theta=[0,1]^{1+2n}$. A realisation of $\vec Q$ is 
\[
\vec q
=
\left(
q^{(1)}_{1},
q^{(2)}_{01},q^{(2)}_{11},
\ldots,
q^{(n+1)}_{01},q^{(n+1)}_{11}
\right)
\in\Theta.
\]

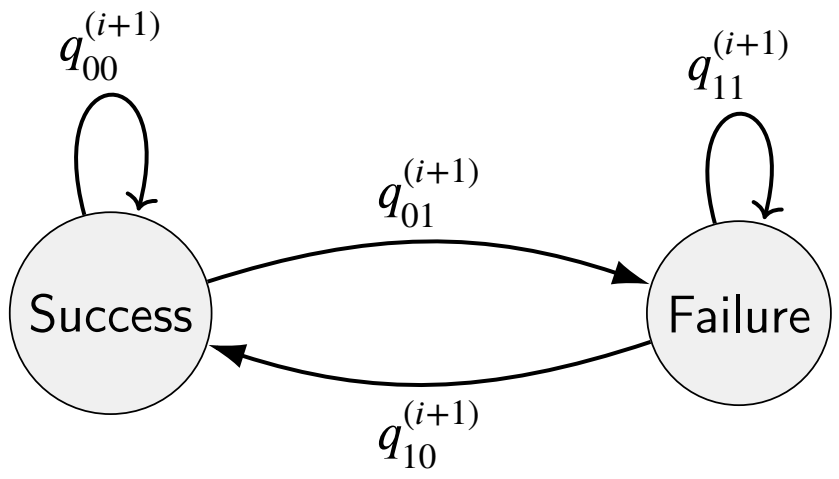
\begin{figure}[pos=!t]
\centering
\resizebox{0.65\linewidth}{!}{%
\begin{tikzpicture}[
    font=\large,
    state/.style={
        circle,
        draw,
        minimum size=10mm,
        align=center,
        fill=gray!12
    },
    arrow/.style={
        -{Latex[length=3mm,width=2mm]},
        line width=0.9pt
    },
    looparrow/.style={
        -{Latex[length=0.1mm,width=4mm]},
        line width=0.9pt,
        looseness=3
    }
]

\node[state] (S) at (0,0) {Success};
\node[state] (F) at (5,0) {Failure};

\draw[looparrow]
(S) edge[loop above]
node[above] {$q^{(i+1)}_{00}$} (S);

\draw[looparrow]
(F) edge[loop above]
node[above] {$q^{(i+1)}_{11}$} (F);

\draw[arrow,bend left=18]
(S) to node[above] {$q^{(i+1)}_{01}$} (F);

\draw[arrow,bend left=18]
(F) to node[below] {$q^{(i+1)}_{10}$} (S);

\end{tikzpicture}%
}
\caption{Illustrative two-state time-inhomogeneous random process for consecutive outcomes. The transition probabilities may vary between demands, allowing the reliability characteristics of the shadow software to change without assuming a predefined Markovian law for how those probabilities evolve.}
\label{fig_markov_evolution_model}
\end{figure}

The parameter $q^{(1)}_1$ is the probability that the first
demand is a failure, so that the initial distribution of the process is 
\[
Q^{(1)}_0(\vec q)=1-q^{(1)}_1,
\qquad
Q^{(1)}_1(\vec q)=q^{(1)}_1,
\]
and, for $i=2,\ldots,n+1$, the transition probabilities are
\[
Q^{(i)}_{01}(\vec{q})=q^{(i)}_{01},
\qquad Q^{(i)}_{00}(\vec{q})=1-q^{(i)}_{01},
\]
\[
Q^{(i)}_{11}(\vec{q})=q^{(i)}_{11},
\qquad
Q^{(i)}_{10}(\vec{q})=1-q^{(i)}_{11}.
\]
Hence, for $i=2,\ldots,n+1$, the transition matrix is
\[
Q^{(i)}(\vec q)
=
\begin{pmatrix}
1-q^{(i)}_{01} & q^{(i)}_{01}\\
1-q^{(i)}_{11} & q^{(i)}_{11}
\end{pmatrix}.
\]
Fig.~\ref{fig_markov_evolution_model} illustrates a random process consistent with a given $\vec q$.

The shadow updates its internal parameters after
every demand, but the corresponding transition matrices need not be
different: distinct learned states may induce the same reliability
characteristics. The demand index therefore allows, but does not require,
the transition probabilities to change from one demand to the next. Importantly, although these transition probabilities can vary between demands, they are not assumed to follow a prescribed
stochastic evolution law. The $\vec q$ parameters' subscripts identify the consecutive success/failure outcomes---they do not assert that the underlying software or learning mechanism necessarily has first-order Markov dependence. The $\vec q$ parameters represent potentially different reliability characteristics at successive stages of the learning
process. This methodology does not require the assessor to specify a reliability-growth trajectory or a Markov evolution mechanism for the evolving software. The model also applies to a sequence of predetermined demands, with the $q$ parameters interpreted as failure probabilities conditional on those demands.

The likelihood of the history $\vec{\sigma}$  conditional on
$\vec Q=\vec q$ is
\begin{equation}
\label{eq_history_likelihood}
G_{\vec{\sigma}}(\vec q)
=
Q^{(1)}_{\sigma^{(1)}}(\vec q)
\prod_{i=2}^{n}
Q^{(i)}_{\sigma^{(i-1)}\sigma^{(i)}}(\vec q).
\end{equation}
Thus, the joint likelihood of observing $\vec{\sigma}$ and then obtaining a
success on the $(n+1)^{\mathrm{th}}$ demand is
\begin{equation}
\label{eq_scenario_b}
L_{\vec{\sigma}}(\vec q)
=
Q^{(1)}_{\sigma^{(1)}}(\vec q)
\prod_{i=2}^{n}
Q^{(i)}_{\sigma^{(i-1)}\sigma^{(i)}}(\vec q)
(1-Q^{(n+1)}_{\sigma^{(n)}1}(\vec q)).
\end{equation}

Let $\mathbbm P$ be a prior distribution for $\vec Q$ on $\Theta$.
Provided that
$\mathbbm E_{\mathbbm P}[G_{\vec{\sigma}}(\vec Q)]>0$,
Bayes' theorem gives the posterior predictive probability of success on
the $(n+1)^{\mathrm{th}}$ demand as
\begin{equation}
\label{eq_posterior}
\mathbbm P
\!\left(
\Sigma^{(n+1)}=0
\mid
\vec{\Sigma}_{1:n}=\vec{\sigma}
\right)
=
\frac{
\mathbbm E_{\mathbbm P}
\!\left[L_{\vec{\sigma}}(\vec Q)\right]
}{
\mathbbm E_{\mathbbm P}
\!\left[G_{\vec{\sigma}}(\vec Q)\right]
}
\end{equation}
where $\vec{\Sigma}_{1:n}:=(\Sigma^{(1)},\ldots,\Sigma^{(n)})$ is the random vector of outcomes on the first $n$ demands, and $\vec{\sigma}$ its observed realisation.

Rather than adopting a single prior distribution $\mathbbm P$, the
assessor specifies only prior beliefs justified by available evidence,
defining a non-empty set $\mathcal D$ of admissible prior distributions
on $\Theta$. The conservative posterior probability of success is then the
smallest value of \eqref{eq_posterior} over those priors in $\mathcal{D}$, and is formally given by
\begin{align}
\label{eq_cbi}
\phi^*_n
&=
\inf_{\mathbbm P\in\mathcal D}\mathbb{P}(\text{next-demand success}\mid\text{history }\vec{\sigma})\nonumber\\
&=
\inf_{\mathbbm P\in\mathcal D}
\frac{
\mathbbm E_{\mathbbm P}
\!\left[L_{\vec{\sigma}}(\vec Q)\right]
}{
\mathbbm E_{\mathbbm P}
\!\left[G_{\vec{\sigma}}(\vec Q)\right]
},
\end{align}
The infimum is taken only over admissible priors for which $\mathbb{E}_{P}[G_{\vec{\sigma}}(\vec{Q})]>0$.

Since the next demand is processed before learning from it can occur,
this conservative prediction characterises the reliability of the
attained learned state intended for deployment without further learning.

Section~\ref{sec_pk} develops the partial prior specifications defining $\mathcal D$, while Section~\ref{sec_operationalEvidence} exemplifies how the assessed history
$\vec{\sigma}$ is constructed from operational evidence.

\subsection{Prior Knowledge}\label{sec_pk}


The assessor expresses only justifiable prior beliefs
about the software's unknown reliability characteristics. This constrains the
set $\mathcal D$ of admissible joint prior distributions of the
reliability parameters $\vec Q$ introduced in \eqref{eq_cbi}.

 Directly expressing beliefs about the high-dimensional parameter
vector $\vec Q$ is difficult; instead,  beliefs can be expressed about reliability-related events defined in terms of $\vec Q$. We refer
to these expressions of confidence or doubt as learning-effectiveness
\emph{prior knowledge} (PK).

The level of detail in a PK should be commensurate with the
evidence that justifies the PK. More informative PKs restrict $\mathcal D$ more tightly and, therefore, require correspondingly
stronger evidential justification. Section~\ref{sec_practical_guidance}
discusses supporting evidence for different PK specifications.

\begin{figure}[pos=!t]
\centering
\resizebox{0.95\columnwidth}{!}{%
\begin{tikzpicture}[
    font=\small,
    obs/.style={draw, rounded corners, minimum width=5mm, minimum height=5mm,
        align=center, fill=white!},
    future/.style={draw, rounded corners, minimum width=5mm, minimum height=5mm,
        align=center, fill=gray!55},
    arrow/.style={-{Latex[length=1.5mm,width=1.2mm]}, line width=0.6pt}
]

\node[obs] (x1) at (0,0) {$1$};
\node[obs] (x2) at (0.65,0) {$0$};
\node[obs] (x3) at (1.3,0) {$0$};
\node at (1.9,0) {$\cdots$};
\node[future] (x5) at (2.6,0) {$0$};
\node[future] (x6) at (3.25,0) {$0$};
\node[future] (x7) at (3.9,0) {$0$};
\node[future] (x8) at (4.55,0) {$0$};
\node[future] (xf) at (5.35,0) {$0$};

\node[above=1mm] at (x1.north) {\scriptsize $\sigma^{(1)}$};
\node[above=1mm] at (x2.north) {\scriptsize $\sigma^{(2)}$};
\node[above=1mm] at (x3.north) {\scriptsize $\sigma^{(3)}$};
\node[above=1mm] at (x5.north) {\tiny $\sigma^{(n-w+2)}$}; 
\node[above=1mm] at (x8.north) {\scriptsize $\sigma^{(n)}$};
\node[above=1mm] at (xf.north) {\scriptsize $\sigma^{(n+1)}$};

\draw[arrow] (x8.east) -- (xf.west);

\draw[decorate,decoration={brace,mirror,amplitude=4pt}]
(-0.25,-0.35)--(4.8,-0.35)
node[midway,below=4pt,font=\scriptsize]
{Observed history ($n$ demands)};

\draw[decorate,decoration={brace,amplitude=4pt}]
(2.35,0.35)--(5.6,0.35)
node[midway,above=8pt,font=\scriptsize]
{Window ($w$)};

\node[font=\scriptsize,align=center] at (5.35,-0.75) {Next\\demand};

\end{tikzpicture}%
}
\caption{Illustrative recent failure-free window comprising the most
recent $w-1$ outcomes, with success on the $(n+1)^{\mathrm{th}}$ demand.
}
\label{fig_failure_free_window}
\end{figure}
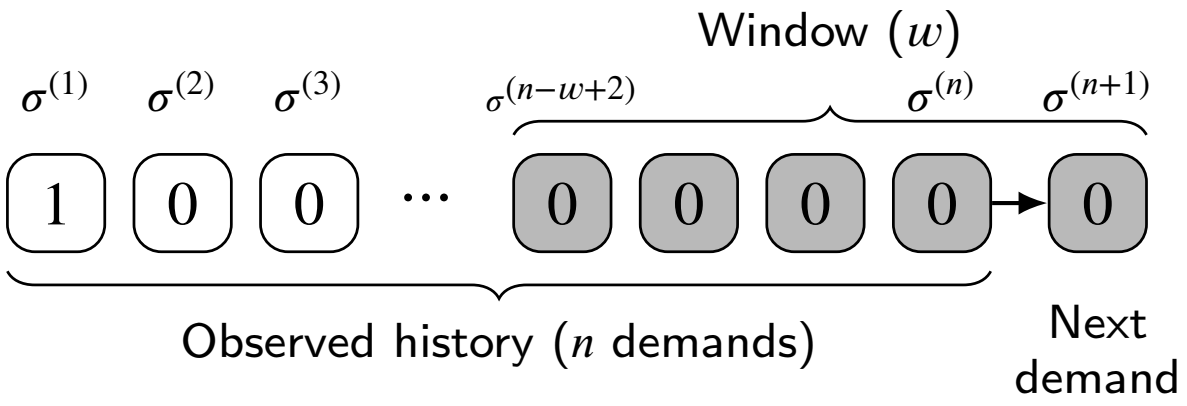

We consider three forms of learning-effectiveness PK that differ in their
detail. ``History-agnostic'' PKs
concern an aggregate next-demand reliability measure without requiring
separate beliefs about individual preceding histories. ``History-Robust''
PKs express beliefs about the likelihood of each possible history followed by next-demand success. ``Recent-History-Selective''
PKs provide an intermediate formulation, expressing prior confidence
about a reliability event defined over a recent-history horizon without
requiring corresponding beliefs for every possible history.
The PKs therefore differ in evidential requirements, elicitation
burden, and the  conservative claims they support.
\subsubsection{History-Agnostic Learning-Effectiveness PK}\label{subsec_aggregate_pk}

Our focus is the assessment problem \eqref{eq_cbi}. The
assessor may specify PKs that constrain the admissible set $\mathcal{D}$ as follows. For a history of length $n$, there are $2^n$ possible binary histories
that may precede success on the $(n+1)^{\mathrm{th}}$ demand. Refer to each such
history together with the next-demand success as a \emph{path}. Let $U=\{0,1\}^n$ denote the set of $m=2^n$ possible length-$n$ binary histories, and let
$\vec{\sigma}_k\in U$ denote the history associated with the $k$th
path.

For $\vec{\sigma}_k\in U$, $L_{\vec{\sigma}_k}(\vec q)$ is the joint probability of history $\vec{\sigma}_k$ followed by success on the $(n+1)^{\mathrm{th}}$ demand 
as defined in \eqref{eq_scenario_b}. Summing over all possible
length-$n$ histories marginalises over the preceding
history and gives
\begin{equation}
\label{eq_scenario_a}
L(\vec q)
=
\sum_{k=1}^{m}
L_{\vec{\sigma}_k}(\vec q).
\end{equation}
Thus, $L(\vec q)$ is the marginal probability of success on the $(n+1)^{\mathrm{th}}$ demand under the reliability parameters $\vec q$.

``History-agnostic'' PK expresses beliefs about events defined by
$L(\vec q)$. For example, the assessor might declare ``I am
$\theta\times100\%$ confident that the probability of success on the next demand lies in $[\varepsilon,1]$'', and ``I am
$(1-\theta)\times100\%$ confident that this probability lies in
$[l,\varepsilon)$''. For
$l,\varepsilon,\theta\in(0,1)$ with $l<\varepsilon$, these beliefs are
formalised as follows.

\begin{aggregate}
\label{pka1}
The assessor is $\theta\times100\%$ confident that the probability
of success on demand $(n+1)$ lies in $[\varepsilon,1]$. Formally, $\mathbbm P\,(
\varepsilon\leqslant L(\vec Q)\leqslant1
)
=
\theta$.
\end{aggregate}

\begin{aggregate}
\label{pka2}
The assessor is $(1-\theta)\times100\%$ confident that the probability
of success on demand $(n+1)$ lies in $[l,\varepsilon)$. Formally, $\mathbbm P\,(
l\leqslant L(\vec Q)<\varepsilon
)
=
1-\theta$.
\end{aggregate}
The related CBI problem is solved in
Theorem~\ref{thrm1}. This PK has a relatively small elicitation
burden but constrains only the marginal probability of next-demand
success, without distinguishing among alternative
histories through which that demand may be reached.

\subsubsection{History-Robust Learning-Effectiveness PK}\label{subsec_pathwise_pk}

An assessor may possess more detailed evidence about the
software. Such evidence might justify beliefs about the probability of each possible path,
rather than only about the aggregate probability of success defined in
\eqref{eq_scenario_a}. Path-wise PKs express confidence in each possible history through which success on the $(n+1)^{\mathrm{th}}$ demand may be reached.

For each $\vec{\sigma}_k\in U$, the corresponding path probability
$L_{\vec{\sigma}_k}(\vec q)$ defines events concerning the probability
of the $k$th path, as established in \eqref{eq_scenario_b}. For
$k=1,\ldots,m$, the assessor's beliefs about these events are
formalised below. The parameters $l$, $\varepsilon$, and $\theta$ are
chosen so that the resulting collection of path-wise PK constraints is
feasible.

\begin{pathwisefirst}
\label{pkb1}
The assessor is $\theta\times100\%$ confident that the probability
of the $k^\mathrm{th}$ path lies in $[\varepsilon,1]$. Formally,
\[
\mathbbm P\!\left(
\varepsilon
\leqslant
L_{\vec{\sigma}_k}(\vec Q)
\leqslant 1
\right)
=
\theta,
\qquad k=1,\ldots,m.
\]
\end{pathwisefirst}

\begin{pathwisesecond}
\label{pkb2}
The assessor is $(1-\theta)\times100\%$ confident that the probability
of the $k^\mathrm{th}$ path lies in $[l,\varepsilon)$. Formally,
\[
\mathbbm P\!\left(
l
\leqslant
L_{\vec{\sigma}_k}(\vec Q)
<
\varepsilon
\right)
=
1-\theta,
\qquad k=1,\ldots,m.
\]
\end{pathwisesecond}
Thus, the $m$ possible paths give rise to $2m$ path-wise PKs. 
The related CBI problem is solved in
 Theorem~\ref{thrm2}. 

\subsubsection{Recent-History-Selective Learning-Effectiveness PK}
\label{sec_window_pk}

``Recent-history-selective'' PKs provide an intermediate formulation between the two preceding approaches. Unlike ``history-agnostic'' PKs, they express a prior belief about a reliability event associated with a particular recent history. And, unlike ``history-robust'' PKs, such beliefs are not required for every possible history. Instead, the assessor's belief is expressed over a recent-history horizon of length $w$; i.e. $w$ specifies how far back in the history this belief extends. Requiring separate beliefs for every possible history within this horizon still gives $2^{w-1}$ possibilities, retaining much of the elicitation burden of ``history-robust'' PKs.

The proposed PKs focus on failure-free horizons;  it is natural to consider failure-free operation as evidence for reliability \cite{bishop2010toward,strigini2013software}. Here, the relevant PK event concerns the most recent $w-1$ failure-free demands together with success on the next demand. Thus, $w$ defines the history horizon of the reliability event--- $w$ is an assessment parameter and not a window governing the software's learning algorithm.

The recent-history-selective PKs consider a failure-free
window of $w-1$ successive successes followed by success on the
$(n+1)^{\mathrm{th}}$ demand, so $2\leqslant w\leqslant n+1$
(see Fig.~\ref{fig_failure_free_window}). Let $\vec{\sigma}^{*}_w
=
\bigl(
\sigma^{*(n-w+2)},\ldots,\sigma^{*(n)},0
\bigr)$ denote the failure-free window, where the final $0$ is
success on the $(n+1)^{\mathrm{th}}$ demand. Conditional on $\vec Q=\vec q$, its
likelihood is
\[
\begin{aligned}
\label{eq_scenario_c}
L_{\vec{\sigma}^{*}_w}(\vec q)
=
\begin{cases}
\displaystyle
\prod_{i=n-w+2}^{n+1}(1-q^{(i)}_{01}),
&
\substack{
w\leqslant n,\\
\sigma^{*(n-w+1)}=0,
}
\\[2ex]
\displaystyle
(1-q^{(n-w+2)}_{11})
\prod_{i=n-w+3}^{n+1}(1-q^{(i)}_{01}),
&
\substack{
w\leqslant n,\\
\sigma^{*(n-w+1)}=1,
}
\\[2ex]
\displaystyle
(1-q^{(1)}_1)
\prod_{i=2}^{n+1}(1-q^{(i)}_{01}),
&
\substack{w=n+1}.
\end{cases}
\end{aligned}
\]
 For $l_1,\varepsilon,l_2,\theta\in(0,1)$ with
$l_1<\varepsilon< l_2$, the assessor's beliefs are formalised as
follows.
\begin{window}
\label{pkc1}
The assessor is $(1-\theta)\times100\%$ confident that the probability
of the recent failure-free window lies in $[l_1,\varepsilon)$.
Formally, $\mathbbm P\!\left(
l_1
\leqslant
L_{\vec{\sigma}^{*}_w}(\vec Q)
<
\varepsilon
\right)
=
1-\theta$.
\end{window}
\begin{window}
\label{pkc2}
The assessor is $\theta\times100\%$ confident that the probability
of the recent failure-free window lies in $[\varepsilon,l_2]$.
Formally, $\mathbbm P\!\left(
\varepsilon
\leqslant
L_{\vec{\sigma}^{*}_w}(\vec Q)
\leqslant
l_2
\right)
=
\theta$.
\end{window}
A related CBI problem is solved in
Theorem~\ref{thrm3}.

\subsection{PK-Induced Parameter-Space Partitions and Joint-Prior Constraints}\label{sec_illustration_of_pk} 

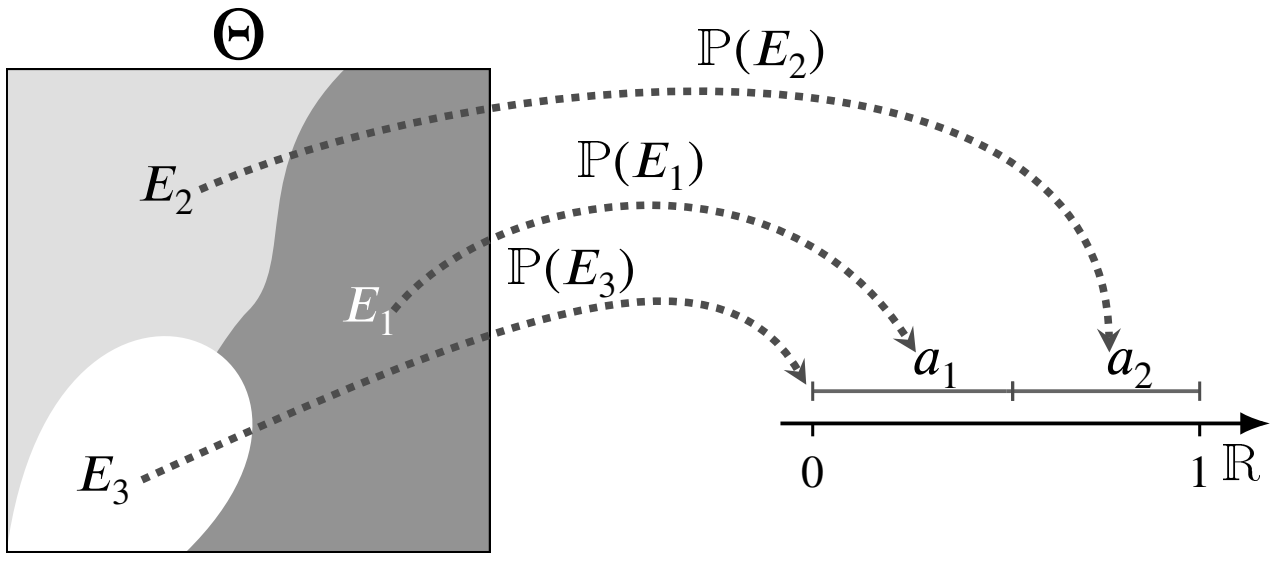
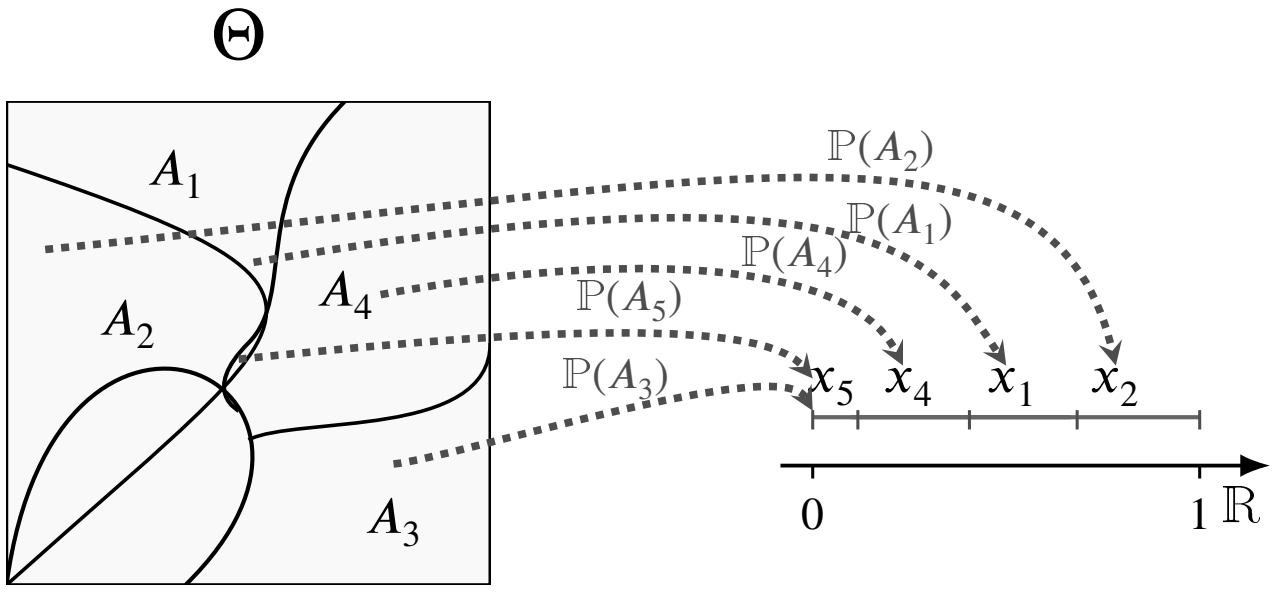
\begin{figure}[pos=!t]
\centering
\subfloat[First path-wise partition $\{E_1,E_2,E_3\}$]{%
\resizebox{1.0\linewidth}{!}{%
\begin{tikzpicture}[thick,scale=0.85,every node/.style={scale=0.95}]
\node[font=\HUGE\bfseries, anchor=south] at (0.1, 6) {$\Theta$};

\begin{scope}[shift={(-3.5,-1.5)}, scale=7.5
]
    \clip (0,0) rectangle (1,1);
    
    \fill[gray!85] (0,0) rectangle (1,1);
    
    \fill[gray!25] (0,0) .. controls (0.3,0.1) and (0.4,0.4) .. (0.5,0.5)
                        .. controls (0.6,0.6) and (0.5,0.8) .. (0.7,1)
                  -- (0,1) -- (0,0) -- cycle;
                  
    \fill[white] (0,0) .. controls (0.1,0.75) and (0.8,0.42) .. (0.37,0) -- cycle;
    
    \draw[black, line width=1.1pt] (0,0) rectangle (1,1);

    \coordinate (Region_E3) at (0.28, 0.15);
    \coordinate (Region_E2) at (0.4, 0.75);
    \coordinate (Region_E1) at (0.80, 0.50);
    
    \node[font=\huge\bfseries, black] at (0.2, 0.15) {$E_3$};
    \node[font=\huge\bfseries, black] at (0.33, 0.75) {$E_2$};
    \node[font=\huge\bfseries, white] at (0.75, 0.50) {$E_1$};
\end{scope}

\begin{scope}[shift={(0, -0.05)}] 
    \draw[line width=0.05cm, black!60] (9.0, 1.05) -- (12, 1.05);
    \draw[line width=0.05cm, black!60] (12, 1.05) -- (15.0, 1.05);

    \draw[line width=0.04cm, black!70] (9.0, 0.9) -- (9.0, 1.2) ;
    \draw[line width=0.04cm, black!70] (12.1, 0.9) -- (12.1, 1.2); 
    \node[scale=2.5, anchor=west] at (10.2, 1.4) {$a_1$};
    \draw[line width=0.04cm, black!70] (12.1, 0.9) -- (12.1, 1.2) ;
    \draw[line width=0.04cm, black!70] (15.0, 0.9) -- (15.0, 1.2) ; 
    \node[scale=2.5, anchor=west] at (13.2, 1.4) {$a_2$};
    
    \coordinate (Mass_0)  at (9.0, 0.85);
    \coordinate (Mass_A1) at (10.45, 0.9);
    \coordinate (Mass_A2) at (13.55, 0.9);
\end{scope}

\begin{scope}[shift={(0, 0.0)}]
    \draw[line width=0.05cm, -{Latex[length=4mm]}] (8.5, 0.5) -- (16.1, 0.5);
    \node[font=\huge\bfseries, anchor=west] at (15.2, -0.1) {$\mathbbm{R}$};

    \draw[line width=0.04cm] (9.0, 0.3)  -- (9.0, 0.5)  node[below=5pt,scale=2] {$0$};
    \draw[line width=0.04cm] (15.0, 0.3) -- (15.0, 0.5) node[below=5pt,scale=2] {$1$};
\end{scope}

\begin{scope}[line width=0.1cm, black!70, >=stealth, dashed] 
    \draw[->] (Region_E3) .. controls (4.0, 2.1) and (7.5, 3.5) .. (8.9, 1.1) node[midway, above=2pt, font=\huge, black] {$\mathbbm P(E_3)$};
    \draw[->] (Region_E2) .. controls (4.0, 6.1) and (13.5, 6.9) .. (13.6, 1.6)node[midway, above=2pt, font=\huge, black] {$\mathbbm P(E_2)$};
    \draw[->] (Region_E1) ..controls (4.0, 4.1) and (8.5, 4.9) .. (10.6, 1.6)node[midway, above=2pt, font=\huge, black] {$\mathbbm P(E_1)$};
\end{scope}

\end{tikzpicture}%
}%
\label{fig_sub_pathwise_a}
}

\vspace{1.5ex}

\subfloat[Second path-wise partition $\{\bar E_1,\bar E_2,\bar E_3\}$]{%
\resizebox{1.0\linewidth}{!}{%
\begin{tikzpicture}[thick,scale=0.85,every node/.style={scale=0.95}]

\node[font=\HUGE\bfseries,anchor=south] at (0.1,6) {$\Theta$};

\begin{scope}[shift={(-3.5,-1.5)},scale=7.5]
    \clip (0,0) rectangle (1,1);
    \fill[white] (0,0) rectangle (1,1);

    \fill[gray!85] (0,0) .. controls (0.,0.5) and (1,0.2) .. (1,0.5)
                        .. controls (1,0.8) and (1,0.9) .. (1,1)
                        -- (0,1) -- cycle;

    \fill[gray!25] (0,0) .. controls (0.725,0.65) and (0.83,0.6) .. (-0.4,1) -- (-0.94,-1) -- cycle;

    \draw[black,line width=1.1pt] (0,0) rectangle (1,1);

    \coordinate (RegionBarE3) at (0.77,0.18);
    \coordinate (RegionBarE2) at (0.37,0.63);
    \coordinate (RegionBarE1) at (0.84,0.5);

    \node[font=\huge\bfseries,black] at (0.68,0.18) {$\bar E_3$};
    \node[font=\huge\bfseries,black] at (0.28,0.65) {$\bar E_2$};
    \node[font=\huge\bfseries,white] at (0.65,0.49) {$\bar E_1$};
\end{scope}

\begin{scope}[shift={(0,-0.05)}]
    \draw[line width=0.05cm,black!60] (9.0,1.05) -- (10.45,1.05);
    \draw[line width=0.05cm,black!60] (10.55,1.05) -- (13.45,1.05);
    \draw[line width=0.05cm,black!60] (13.55,1.05) -- (15.0,1.05);

    \draw[line width=0.04cm,black!70] (9.0,0.9) -- (9.0,1.2);
    \draw[line width=0.04cm,black!70] (10.5,0.9) -- (10.5,1.2);
    \draw[line width=0.04cm,black!70] (13.5,0.9) -- (13.5,1.2);
    \draw[line width=0.04cm,black!70] (15.0,0.9) -- (15.0,1.2);

    \node[scale=1.1,text=black!60] at (9.75,1.35) {$\overbrace{\hspace{1.1cm}}$};
    \node[scale=1.1,text=black!60] at (12.0,1.35) {$\overbrace{\hspace{2.4cm}}$};
    \node[scale=1.1,text=black!60] at (14.25,1.35) {$\overbrace{\hspace{1.1cm}}$};

    \node[scale=2.5,anchor=south] at (9.75,1.25) {$a_{2a}$};
    \node[scale=2.5,anchor=south] at (12.0,1.25) {$\bar a_1$};
    \node[scale=2.5,anchor=south] at (14.25,1.25) {$a_{2b}$};

    \node[scale=2.5, font=\bfseries] (TotalA2) at (12.0,3.2) {$\bar a_2$};

    \draw[black!50, line width=0.03cm, ->, >=stealth]
        (9.75,2.1) .. controls (9.75,2.7) and (11.3,3.2) .. (TotalA2);

    \draw[black!50, line width=0.03cm, ->, >=stealth]
        (14.25,2.1) .. controls (14.25,2.7) and (12.7,3.2) .. (TotalA2);

    \coordinate (BarMassZero) at (9.0,1.18);
    \coordinate (BarMassAOne) at (12.0,1.18);
    \coordinate (BarMassATwo) at (14.25,1.18);
\end{scope}

\begin{scope}[shift={(0,-0.15)}]
   \draw[line width=0.05cm, -{Latex[length=4mm]}] (8.5, 0.5) -- (16.1, 0.5);
    \node[font=\huge\bfseries, anchor=west] at (15.2, -0.1) {$\mathbbm{R}$};

    \draw[line width=0.04cm] (9.0,0.3) -- (9.0,0.5) node[below=5pt,scale=2] {$0$};
    \draw[line width=0.04cm] (15.0,0.3) -- (15.0,0.5) node[below=5pt,scale=2] {$1$};
\end{scope}

\begin{scope}[line width=0.1cm, black!70, dashed, >=stealth]
    \draw[->] (RegionBarE3) .. controls +(2.0,1.2) and +(-1.0,1.20) .. (BarMassZero)
        node[pos=0.55, below=2pt, font=\huge, black] {$\mathbbm{P}(\bar E_3)$};

    \draw[->] (RegionBarE2) .. controls +(7,2.0) and +(-0,1.80) .. (12,3.4)
        node[pos=0.6, above=2pt, font=\huge, black] {$\mathbbm{P}(\bar E_2)$};

    \draw[->] (1.8,2) .. controls +(2.4,0.50) and +(-0.66,1.46) .. (11.5,2.2)
        node[pos=0.55, above=2pt, font=\huge, black] {$\mathbbm{P}(\bar E_1)$};
\end{scope}

\end{tikzpicture}%
}%
\label{fig_sub_pathwise_b}
}

\vspace{1.5ex}

\subfloat[Induced partition $\{A_{j}\}$]{%
\resizebox{1.0\linewidth}{!}{%
\begin{tikzpicture}[
    thick,
    scale=0.85,
    every node/.style={scale=0.95},
    maparrow/.style={
        dashed,
        -{Latex[length=3.2mm,width=2.2mm]},
        line width=0.9pt,
        black!75
    }
]

\node[font=\HUGE\bfseries, anchor=south] at (0.1,6.5) {$\Theta$};

\begin{scope}[shift={(-3.5,-1.5)},scale=7.5]
    \clip (0,0) rectangle (1,1);
    \fill[gray!5] (0,0) rectangle (1,1);

    \draw[line width=1.55pt] (0.48,0.36) .. controls (0.48,0.36) and (0.40,0.40) .. (0.50,0.50)
        .. controls (0.60,0.60) and (0.50,0.80) .. (0.70,1.00);

    \draw[ line width=1.55pt] (0,0) .. controls (0.10,0.75) and (0.80,0.42) .. (0.37,0);

    \draw[black,  line width=1.35pt] (0.5,0.3)
        .. controls (0.6,0.35) and (1.00,0.30) .. (1.00,0.50);

    \draw[black, line width=1.35pt] (0,0)
        .. controls (0.725,0.65) and (0.83,0.60) .. (-0.40,1.00) -- (-0.94,-1.00);

    \draw[black, line width=1.3pt] (0,0) rectangle (1,1);

    \node[font=\huge\bfseries,black] at (0.35,0.85) {$A_{1}$};
     \node[font=\huge\bfseries,black] at (0.25,0.54) {$A_{2}$};
    \node[font=\huge\bfseries,black] at (0.80,0.13) {$A_{3}$};
    \node[font=\huge\bfseries,black] at (0.7,0.6) {$A_{4}$};

    \coordinate (AtomA2a) at (0.45,0.76);
    \coordinate (AtomA2b) at (0.22,0.62);
    \coordinate (AtomA1)  at (0.72,0.43);
    \coordinate (AtomZero) at (0.80,0.25);
\end{scope}

\begin{scope}[shift={(0,-0.05)}]
    \draw[line width=0.055cm,black!60] (9,1.15) -- (15,1.15);
    \draw[line width=0.055cm,black!60] (9.59,1.15) -- (13.,1.15);

    \foreach \x in {9,9.7,11.43,13.1,15}
    {
        \draw[line width=0.04cm,black!70] (\x,0.96) -- (\x,1.26);
    }

    \node[scale=2.4, anchor=south] at (13.7,1) {$x_{2}$};
    \node[scale=2.4, anchor=south] at (10.5,1) {$x_4$};
    \node[scale=2.4, anchor=south] at (9.3,1) {$x_5$};
    \node[scale=2.4, anchor=south] at (12.1,1) {$x_{1}$};

    \coordinate (TargetA2a) at (9.75,1.20);
    \coordinate (TargetA1)  at (12.00,1.20);
    \coordinate (TargetA2b) at (14.25,1.20);
    \coordinate (TargetZero) at (8.35,1.35);
\end{scope}

\begin{scope}[shift={(0,-0.15)}]
   \draw[line width=0.05cm, -{Latex[length=4mm]}] (8.5, 0.5) -- (16.1, 0.5);
    \node[font=\huge\bfseries, anchor=west] at (15.2, -0.1) {$\mathbbm{R}$};

    \draw[line width=0.04cm] (9.0,0.3) -- (9.0,0.5) node[below=5pt,scale=2] {$0$};
    \draw[line width=0.04cm] (15.0,0.3) -- (15.0,0.5) node[below=5pt,scale=2] {$1$};
\end{scope}

\begin{scope}[line width=0.1cm, black!70, dashed, >=stealth]   
\draw[->]  (0.1,2.) .. controls +(3.,0.3) and +(-0.9,1.1) .. (9,1.7)
    node[pos=0.58, above=1pt, font=\LARGE] {$\mathbbm P(A_{5})$};
    
\draw[->] (-2.9,3.7) .. controls +(11,1.1) and +(-1.,4.2) .. (13.7,1.9)
    node[pos=0.56, above=0.1pt, font=\LARGE] {$\mathbbm P(A_{2})$};

\draw[->] (0.33,3.5) .. controls +(10.0,1.7) and +(-1.,1.5) .. (12,1.9)
    node[pos=0.6, above=0.1pt, font=\LARGE] {$\mathbbm P(A_{1})$};

\draw[->] (2.3,3) .. controls +(3.2,0.6) and +(-0.9,1.8) .. (10.4,1.9)
    node[pos=0.68, above=0.1pt, font=\LARGE] {$\mathbbm P(A_{4})$};

\draw[->] (AtomZero) .. controls +(1,0.1) and +(-0.5,0.9) .. (9,1.2)
    node[pos=0.5, above=1.1pt, font=\LARGE] {$\mathbbm P(A_{3})$};
\end{scope}
\end{tikzpicture}%
}%
\label{fig_sub_pathwise_c}
}

\caption{
Construction of the path-wise induced $\Theta$ partition.
Figs.~\ref{fig_sub_pathwise_a} and \ref{fig_sub_pathwise_b} show the partitions
$\{E_1,E_2,E_3\}$ and
$\{\bar E_1,\bar E_2,\bar E_3\}$ induced by two paths. Fig.~\ref{fig_sub_pathwise_c} shows their common refinement, whose relevant
intersections form the subsets $A_j$ used in the optimisation, with $x_j=\mathbbm P(A_j)$. Since the PK constraints imply
$\mathbbm P(E_3)=\mathbbm P(\bar E_3)=0$, refined subsets contained
in these regions have zero prior mass and are not labelled in Fig.~\ref{fig_sub_pathwise_c} except $A_3$.
}
\label{fig_pathwise_partition_construction}

\end{figure}

To illustrate how PKs constrain the joint distribution of $\vec Q$, consider history-robust PKs path-wise. Each path partitions the sample space according to the interval in which the corresponding path probability lies. 
The probability of the path must lie in  $[0,l)$,
$[l,\varepsilon)$ or $[\varepsilon,1]$. These intervals have
corresponding pre-images, $E_3$, $E_2$, and $E_1$, respectively, in the
sample space $\Theta$. Another path-wise PK induces a different
partition $\bar E_1,\,\bar E_2$ and $\bar E_3$. Both partitions are
exemplified in Figures~\ref{fig_sub_pathwise_a} and
\ref{fig_sub_pathwise_b}. Since $\{E_1,E_2,E_3\}$ and
$\{\bar E_1,\bar E_2,\bar E_3\}$ are two partitions of $\Theta$, their
common refinement is obtained by their pairwise intersections, as
illustrated in Fig.~\ref{fig_sub_pathwise_c}.

$\mathbbm P(A_j)=x_j$ is the prior mass assigned to each induced
subset. The $x_j$ satisfy $\sum_j x_j=1$. The probability masses associated
with the original path-wise partitions are recovered by suitably summing the
$x_j$s. For example, the subsets in the partition from
Fig.~\ref{fig_sub_pathwise_a} are recovered as $E_1=A_3\sqcup A_4\sqcup A_5$ and $E_2=A_1\sqcup A_2$ where $\sqcup$ denotes a disjoint union. So, $\mathbbm P(E_1)=x_3+x_4+x_5$ and $\mathbbm P(E_2)=x_1+x_2$.
The PK constraints imply
$\mathbbm P(E_3)=\mathbbm P(\bar E_3)=0$. Hence, all refinement subsets
contained in $E_3$ or $\bar E_3$ have zero prior mass. In
particular, $A_3$ is contained in a zero-prior-mass region, so that
$x_3=\mathbbm P(A_3)=0$. The optimisation needs to only consider the four remaining subsets:
\begin{align*}
A_1 = E_2\cap\bar E_1, \quad A_2 = E_2\cap\bar E_2,\\
A_4 = E_1\cap\bar E_1, \quad A_5 = E_1\cap\bar E_2.
\end{align*}
Thus, $\mathbbm P(E_1)=x_4+x_5$ and $\mathbbm P(E_2)=x_1+x_2$. Analogously, subset probabilities in 
Fig.~\ref{fig_sub_pathwise_b} can be recovered from
Fig.~\ref{fig_sub_pathwise_c}.

\subsection{Constructing $\vec{\sigma}$ from Operational Evidence}
\label{sec_operationalEvidence}

The CBI problem \eqref{eq_cbi} requires an operational history $\vec{\sigma}$ from the shadow. Here are two examples of obtaining $\vec\sigma$.

\subsubsection{Example 1: Autonomous Vehicle Scenario}
\label{sec_example_av_scenario}

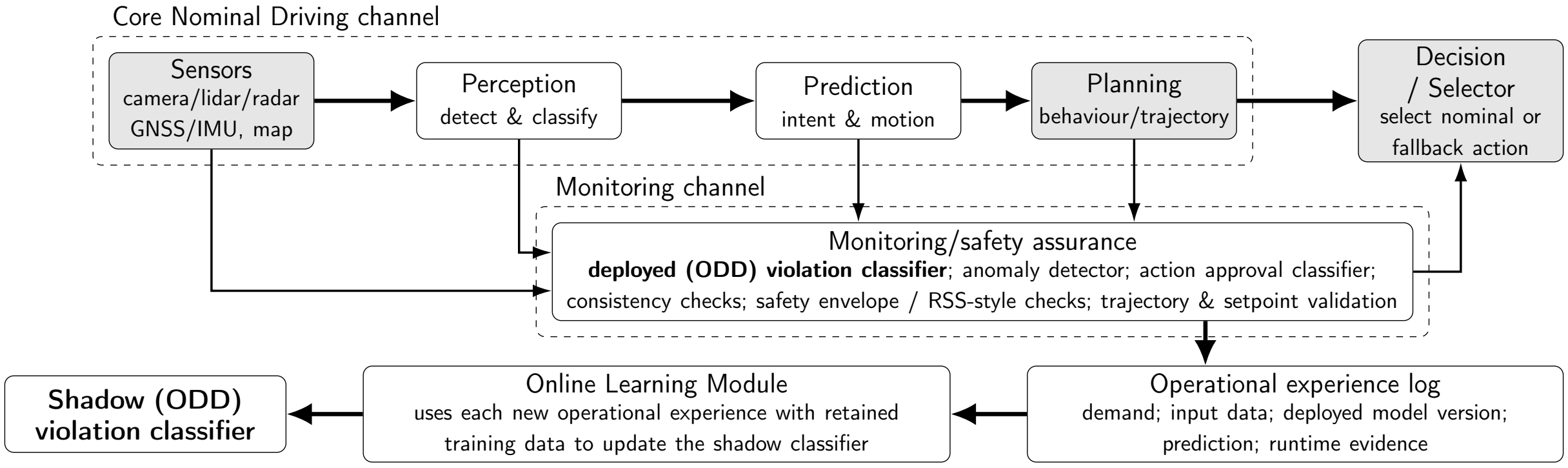
\begin{figure*}[pos=!t]
\centering
\resizebox{0.92\textwidth}{!}{%
\begin{tikzpicture}[
  font=\large,
  node distance=14mm and 16mm,
  block/.style={draw,rounded corners,align=center,minimum height=12mm,text width=30mm},
  binary/.style={fill=gray!20},
  wideblock/.style={draw,rounded corners,align=center,minimum height=14mm,text width=133mm},
  evidence/.style={draw,rounded corners,align=center,minimum height=12mm,text width=42mm},
  arrow/.style={-{Latex[length=4mm,width=3.5mm]},line width=1.9pt},
  feed/.style={-{Latex[length=3mm,width=2mm]},line width=1pt},
  learningarrow/.style={-{Latex[length=4mm,width=3.5mm]},line width=1.9pt,dashed},
  groupbox/.style={draw,dashed,rounded corners,inner sep=7pt}
]
\node[block,binary] (sensors)
{Sensors\\
\normalsize camera/lidar/radar\\
GNSS/IMU, map};
\node[block,right=of sensors] (perception)
{Perception\\
\normalsize detect \& classify};
\node[block,right=21mm of perception] (prediction)
{Prediction\\
\normalsize intent \& motion};
\node[block,binary,right=11mm of prediction] (planning)
{Planning\\
\normalsize behaviour/trajectory};
\draw[arrow] (sensors) -- (perception);
\draw[arrow] (perception) -- (prediction);
\draw[arrow] (prediction) -- (planning);
\node[wideblock,below=13mm of prediction,xshift=19.5mm] (monitor)
{
Monitoring/safety assurance\\
\normalsize
\textbf{deployed (ODD) violation classifier}; anomaly detector; action approval classifier;\\
consistency checks; safety envelope / RSS-style checks; trajectory \& setpoint validation};
\draw[feed] (sensors.south) |- ([yshift=-3mm]monitor.west);
\draw[feed] (perception.south) |- ([yshift=3mm]monitor.west);
\draw[feed] (prediction.south) -- (prediction.south |- monitor.north);
\draw[feed] (planning.south) -- (planning.south |- monitor.north);
\node[block,binary,right=19mm of planning] (selector)
{
Decision / Selector\\
\normalsize
select nominal or\\
fallback action
};
\draw[arrow] (planning.east) -- (selector.west);
\draw[feed] (monitor.east) -| (selector.south);
\node[evidence,text width=82mm,anchor=north east] (log)
at ($(selector.east |- monitor.south)+(0,-7mm)$)
{
{Operational experience log}\\
\normalsize
demand; input data; deployed model version;\\
prediction; runtime evidence
};
\coordinate (logfeed) at ([xshift=35mm]monitor.south);
\draw[arrow] (logfeed) -- (logfeed |- log.north);
\node[evidence,text width=90mm,left=12mm of log] (learning)
{
Online Learning Module\\
\normalsize
uses each new operational experience with retained\\
training data to update the shadow classifier
};
\node[evidence,left=12mm of learning] (shadow)
{
\textbf{Shadow (ODD) violation classifier}
};
\draw[arrow] (learning.west) -- (shadow.east);
\draw[arrow] (log.west |- learning.center) -- (learning.east);
\node[groupbox,fit=(sensors)(perception)(prediction)(planning)] (pipelinebox) {};
\node[font=\large,anchor=south west,inner sep=0pt] at ($(pipelinebox.north west)+(3mm,0.8mm)$) {Core Nominal Driving channel};
\node[groupbox,fit=(monitor)] (monitorbox) {};
\node[font=\large,anchor=south west,inner sep=0pt] at ($(monitorbox.north west)+(3mm,0.8mm)$) {Monitoring channel};
\end{tikzpicture}%
}
\caption{Illustrative architecture of a learning-enabled AV-safety subsystem. The deployed ODD-violation classifier remains fixed as it generates operational experience that is recorded. After each demand, the recorded experience and retained training data are used by the online learning module to update the shadow classifier. The figure is adapted from the AV architecture in \cite{salako2026impact}. 
\kizito{We should ensure that the discussion and lessons learnt from the analyses later are in terms of the ``shadow classifier'' architecture.}
}
\label{fig_operational_pipeline}
\end{figure*}

Fig.~\ref{fig_operational_pipeline} illustrates an autonomous vehicle (AV) architecture based on a Doer/Checker/Fallback
safety design, which separates the nominal driving function from an
independent safety-checking function and a fallback capability for
handling hazardous situations \cite{AutonomousWorkingGroup2023}.
During vehicle operation, the nominal driving (Doer) channel repeatedly
performs sensing, perception, prediction and planning to generate
candidate driving actions for successive demands
\cite{Pendleton2017,Schwarting2018}. As illustrated in
Fig.~\ref{fig_operational_pipeline}, the sensing stage collects
information from cameras, lidar and radar, together with localisation
and motion information from the \textit{global navigation satellite
system} (GNSS), \textit{inertial measurement unit} (IMU), and map data.
The perception stage uses these inputs to detect and classify relevant
objects, while the prediction stage estimates their intent and motion.
The planning stage then uses this information to generate a candidate
behaviour and trajectory.

The monitoring (Checker) channel independently evaluates the proposed
driving action before execution. Depending on the adopted safety
architecture, the Checker may assess whether the proposed action
satisfies safety requirements, validate that predicted vehicle states
remain within a permissible safe set, and initiate an appropriate safety
intervention when necessary \cite{Terrosi2022,Kojchev2020}. As
illustrated in Fig.~\ref{fig_operational_pipeline}, the monitoring
channel may incorporate an \textit{operational design domain} (ODD)
violation classifier, an anomaly detector, an action-approval classifier,
consistency checks, and safety-envelope mechanisms such as
\textit{responsibility-sensitive safety} (RSS) checks
\cite{Shalev2017}. The outputs of the Doer and Checker are supplied to
the Decision/Selector, which either selects the nominal action or invokes
a fallback action when required \cite{AutonomousWorkingGroup2023}.
Although the primary purpose of this architecture is to support safe
vehicle operation, it also generates operational experience and runtime
evaluation evidence that can support continual learning and subsequent
reliability assessment.

Consider the ML-based ODD-violation classifier. A deployed, approved classifier remains fixed
while information about each demand, each classification and associated
runtime-evaluation evidence, are recorded. Such evidence may include
information from other monitoring mechanisms and whether the classification was appropriate or not.

In parallel, a shadow ODD-violation classifier is the learning-enabled candidate model under assessment. Each invocation of the ODD-violation classifier constitutes a demand. Operational
experience from each demand, together with retained training data, is
used to update the shadow.

On each demand, the shadow in its current learned state
generates a classification that is retained with the associated
evaluation evidence. The assessor uses
this evidence to determine whether the $i$th classification satisfies the
required assessment criterion, recording a success,
$\sigma^{(i)}=0$, or failure, $\sigma^{(i)}=1$. This
chronological sequence forms $\vec{\sigma}$.







\subsubsection{Example 2: LLM-Based Content Moderation}
\label{sec_example_llm_scenario}

Another example is a \textit{large language model}
(LLM) used to evaluate user-generated
content against predefined policies and produce decisions such as
\emph{approve}, \emph{flag}, or \emph{reject}
\cite{AWSModeration2023,AWSJumpStart2023,kumar2024watch}. Such moderation can constitute a safety-critical function where failure to identify harmful content, e.g. content encouraging suicide or serious self-harm, can expose users to risks of severe injury or loss of life. Each item of user-generated content is a demand.

During assessment, a fixed deployed LLM moderates live service content. This generates operational experience, e.g. the submitted content,
moderation decision, contextual information, and evidence for evaluating that decision. The evidence may arise from
policy-based checks, independent safety classifiers, human moderation,
appeals, offline auditing, or subsequently established ground truth
\cite{AWSModeration2023,Sokoto2024,kumar2024watch}.

In parallel, a shadow LLM is the
learning-enabled candidate replacement model. Operational
experience and suitable feedback from each request, together with
retained training data, are used to update the shadow. The shadow remains isolated from live
decision making, and its successive learned states may have varying reliability characteristics.

For each request, the shadow's candidate moderation decision is recorded along with the corresponding
evaluation evidence. The evidence is used to determine if the $i$th candidate decision satisfies the
moderation criterion ($\sigma^{(i)}=0$) or not ($\sigma^{(i)}=1$). The resulting sequence forms $\vec{\sigma}$. 








\section{Results}\label{sec_res}

\subsection{History-Agnostic PK Assessment}\label{sec_theorem1}
The history-agnostic PKs of Section~\ref{subsec_aggregate_pk} do not support non-zero conservative reliability claims from \eqref{eq_cbi}.

\begin{theorem}\label{thrm1}
For an observed history $\vec{\sigma}^{*}=(\sigma^{*(1)},\ldots,\sigma^{*(n)})$ of length $n$, consider
\begin{equation}
\label{eq_obj}
\phi^*_n
=
\inf_{\mathbbm P\in\mathcal D}\mathbb{P}(\text{next-demand success}\mid\text{history }\vec{\sigma}^{*})
\end{equation}
subject to \textbf{PKA\ref{pka1}} and
\textbf{PKA\ref{pka2}}.

\textbf{Solution:}
There exists a tuple $(
\phi_n^*,\theta,
1-\theta,
\qvstar_1,\allowbreak
\qvstar_2
)$ that solves \eqref{eq_obj}, with the infimum $\phi^*_n=0$. The relevant extremal prior is a two-point prior 
\[
\mathbbm P(\vec Q=\qvstar_j)
=
\begin{cases}
\theta, & j=1,\\
1-\theta, & j=2,\\
0, & \text{otherwise},
\end{cases}
\] where the $\qvstar_j=
\left(
\qstar_{1j}^{(1)},
\qstar_{01j}^{(2)},
\qstar_{11j}^{(2)},
\ldots,
\qstar_{01j}^{(n+1)},
\qstar_{11j}^{(n+1)}
\right)\in\Theta$ are defined as follows. Let $$a_j=
\begin{cases}
(1-\varepsilon)^{1/n}, & j=1,\\
(1-l)^{1/n}, & j=2.
\end{cases}$$ For $j=1,2$, the worst-case support locations
$\qvstar_j$ satisfy 
\begin{align*}
\qstar^{(1)}_{1j}&=\begin{cases}a_j,\quad\hspace{0.65cm} \text{if }\sigma^{*(1)}=1,\\1-a_j,\quad\ \text{if }\sigma^{*(1)}=0,\end{cases}
\\[2pt]
\qstar^{(i)}_{\sigma^{*(i-1)}1j}&=\begin{cases}a_j,\quad\hspace{0.68cm} \text{if }\sigma^{*(i)}=1,\\1-a_j,\quad\ \text{if }\sigma^{*(i)}=0,\end{cases}\\[2pt]
\qstar^{(n+1)}_{\sigma^{*(n)}1j}
&=1,\quad \qstar^{(n+1)}_{(1-\sigma^{*(n)})1j}=0,
\end{align*}
where $i=2,\ldots,n$.
\noindent The remaining components of $\qvstar_j$ may be chosen so that every
other history ending in $\sigma^{*(n)}$ has zero likelihood, except the observed history
$\vec{\sigma}^{*}$. 

\end{theorem}
\begin{pf}
See~\ref{app_prof_of_thrm1}    
\end{pf}
Theorem~\ref{thrm1} shows how history-agnostic PKs can yield a zero
conservative posterior probability. The PK constrains
next-demand success only after marginalising over all possible preceding
histories, so that a worst-case prior can satisfy the PK through unobserved
histories while still assigning zero probability to the observed history
followed by a success. Such extreme evolution is compatible with \emph{catastrophic forgetting}, whereby adaptation can degrade
previously acquired behaviour \cite{goodfellow2015catastrophicforgetting}.
This motivates the richer PKs considered below.
Section~\ref{sec_theorem12_disc} discusses the result further.

\subsection{History-Robust PK Assessment}\label{sec_theorem2}

Under the history-robust PKs of Section~\ref{subsec_pathwise_pk}, the assessor specifies
beliefs about the probability associated with every possible
path that terminates in a success. The following generalises the  induced subsets $A_j$ and
masses $x_j$ used in the partition illustration of
Section~\ref{sec_illustration_of_pk}. 

For all $m=2^n$ possible paths, \textbf{PKB\ref{pkb1}} and
\textbf{PKB\ref{pkb2}} constrain the prior distribution to parameter
vectors
\[
\Theta_{\mathrm{feas}}
=
\bigcap_{k=1}^{m}
\left\{
\vec q\in\Theta:
L_{\vec{\sigma}_k}(\vec q)\geqslant l
\right\}.
\]
Thus, $\Theta_{\mathrm{feas}}\subseteq\Theta$ contains precisely those
parameter vectors that satisfy the lower path-wise PK requirement for
every possible path. Since the $m$ path probabilities satisfy
\[
\sum_{k=1}^{m}L_{\vec{\sigma}_k}(\vec q)
=
L(\vec q)
\leqslant1,
\]
a necessary condition for $\Theta_{\mathrm{feas}}$ to be non-empty is
\[
ml\leqslant1,
\quad\text{or equivalently}\quad
l\leqslant2^{-n}.
\]
In what follows, $l,\,\varepsilon$ and $\theta$ are assumed to be such that the set of admissible priors $\mathcal{D}$ is non-empty.

For each subset $S\subseteq[m]:=\{1,\ldots,m\}$, define the parameter subset
\[
A_S
=
\left\{
\vec{q}\in\Theta_{\mathrm{feas}}
:
\begin{array}{ll}
l\leqslant L_{\vec{\sigma}_k}(\vec{q})<\varepsilon,
    & k\in S,\\[1mm]
\varepsilon\leqslant L_{\vec{\sigma}_k}(\vec{q})\leqslant1,
    & k\notin S.
\end{array}
\right\}.
\] 
The non-empty subsets $A_S$ form a partition of
$\Theta_{\mathrm{feas}}$ generated by the
path-wise PK constraints. Thus, $S$ indexes those paths $\vec{\sigma}_k$ whose probabilities $L_{\vec{\sigma}_k}(\vec{q})$ lie in the lower
interval $[l,\varepsilon)$ for $\vec{q}\in A_S$. Let $\mathcal M_{\mathrm{miss}}
=
\left\{
S\subseteq[m]: A_S=\varnothing
\right\}$ denote the collection of index sets corresponding
to empty subsets $A_S$. A prior distribution over the reliability-parameter vector
$\vec{q}$ induces probability masses on the subsets $A_S$. Let $x_S=\mathbb P(A_S)$ denote the prior probability assigned to $A_S$.
The path-wise PK constraints induce the following polytope
of feasible vectors of prior probabilities $\mathbb{P}(A_S)$:
\begin{equation*}
\adjustbox{max width=\columnwidth}{$\displaystyle
\mathcal X
=
\left\{
x=(x_S)_{S\subseteq[m]} :
\begin{aligned}
&x_S\geqslant0 &&\text{for all }S\subseteq[m],\\
&x_S=0 &&\text{for }S\in\mathcal M_{\mathrm{miss}},\\
&\sum_{S\subseteq[m]}x_S=1,\\
&\sum_{S:\,k\in S}x_S=1-\theta
&&\text{for }k=1,\ldots,m.
\end{aligned}
\right\}.$}
\end{equation*}


For the observed history $\vec{\sigma}^{*}\in U$, consider $G_{\vec{\sigma}^{*}}(\vec q)$ and $L_{\vec{\sigma}^{*}}(\vec q)$ as defined in \eqref{eq_history_likelihood} and \eqref{eq_scenario_b}, respectively. Define the
Dinkelbach difference
\[
h_\phi(\vec q)
=
L_{\vec{\sigma}^{*}}(\vec q)
-
\phi G_{\vec{\sigma}^{*}}(\vec q).
\]
For each non-empty $A_S$, define
\[
m_S(\phi)
=\inf_{\vec{q}\in{A}_S}
h_\phi(\vec{q})=
\min_{\vec{q}\in\overline{A}_S}
h_\phi(\vec{q})
\]
and
\[
\mathcal N_S(\phi)
=
\arg\min_{\vec{q}\in\overline{A}_S}
h_\phi(\vec{q}),
\] with $\overline{A}_S$ the relative closure of $A_S$ in
$\Theta_{\mathrm{feas}}$. For $S\in\mathcal{M}_{\mathrm{miss}}$, set $m_S(\phi)=0$. Theorem~\ref{thrm2} is the related CBI problem and solution.
\begin{theorem}
\label{thrm2}
For an observed history $\vec{\sigma}^{*}=(\sigma^{*(1)},\ldots,\sigma^{*(n)})$ of length $n$, consider
\begin{equation}
\label{eq_obj2}
\phi^*_n
=
\inf_{\mathbbm P\in\mathcal D}\mathbb{P}(\text{next-demand success}\mid\text{history }\vec{\sigma}^{*}),
\end{equation}
subject to
\textbf{PKB\ref{pkb1}} and
\textbf{PKB\ref{pkb2}},
for $k=1,\ldots,m$. 

\textbf{Solution:}
There exist $x^*
=
(x_S^*)_{S\subseteq[m]}
\in\mathcal X $ and
$\qvstar_S
\in
\overline{A}_S,
\,
S\in\mathcal S_{x^*}
:=
\left\{
S\subseteq[m]:x_S^*>0
\right\}$, such that a fixed-point tuple $(
\phi^*_n,
x^*,
(\qvstar_S)_{S\in\mathcal S_{x^*}}
)$ solves \eqref{eq_obj2} and 
satisfies the following three conditions:

\begin{enumerate}

\item[(i)] \textbf{Extremal support locations:}
\[
\qvstar_S
\in
\mathcal N_S(\phi^*_n)
=
\arg\min_{\vec{q}\in\overline{A}_S}
h_{\phi^*_n}(\vec{q}),
\,
S\in\mathcal S_{x^*}.
\]

\item[(ii)] \textbf{Optimal probability masses:}
\[
x^*
\in
\arg\min_{x\in\mathcal X}
\sum_{S\subseteq[m]}
x_S\,m_S(\phi^*_n).
\]

\item[(iii)] \textbf{Objective-value balance:}
\[
\phi^*_n
=
\frac{
\displaystyle
\sum_{S\in\mathcal S_{x^*}}
x_S^*
L_{\vec{\sigma}^*}(\qvstar_S)
}{
\displaystyle
\sum_{S\in\mathcal S_{x^*}}
x_S^*
G_{\vec{\sigma}^*}(\qvstar_S)
}.
\]

\end{enumerate}
Furthermore, define the residual function
\[
F(\phi)
=
\min_{x\in\mathcal X}
\sum_{S\subseteq[m]}
x_Sm_S(\phi).
\]
Then, $F(\phi)$ is continuous and strictly decreasing, and $\phi^*_n$ is
the unique solution of $F(\phi) = 0$. Consequently, $\phi^*_n$ can be computed using a bracketed scalar
root-finding method such as bisection.

Where a minimising support location belongs to the closure but not to the corresponding partition subset $A_S$, the fixed-point tuple characterises an infimum that can be approached arbitrarily closely by admissible priors.
\end{theorem}

\begin{proof}
See the proof of Theorem~3.7 in
\cite{salako2026fixedpoint}.\end{proof}

History-robust PKs prevent the aggregation
over paths that enables the zero result in
Theorem~\ref{thrm1}. 
This comes at substantial practical cost. For a history of length $n$, the $m=2^n$ possible histories
give rise to $2m=2^{n+1}$ path-wise PK statements and $2^m=2^{2^n}$ candidate subsets $A_S$. Elicitation and optimisation become increasingly
impractical as $n$ grows, motivating the recent-history-selective
formulation.

\subsection{Recent-History-Selective PK Assessment}
\label{sec_theorem3}
Theorem~\ref{thrm3} establishes the
conservative claim under the recent-history-selective PK of Section~\ref{sec_window_pk} and the requirement that \textit{no failures be observed during the assessment}.

Suppose that, on a given demand, the probability of success 
is bounded by $a$ and $b$ where $0<a<b<1$, so that $a\leqslant 1-Q_1^{(1)}\leqslant b$ and $a\leqslant 1-Q_{01}^{(i)}\leqslant b$ for $i=2,\ldots, n+1$. Recall $2\leqslant w\leqslant n+1$ and let $l_1=a^w,
\,\,
l_2=b^w,
\,\,
\varepsilon=\rho b^w$,
where $({a}/{b})^w<\rho< 1$.
Equivalently, $a^w<\varepsilon<b^w$, so that $l_1<\varepsilon<l_2$. Thus, $\rho=\varepsilon/b^w$ expresses the required window reliability
$\varepsilon$ relative to its upper bound $b^w$.
\begin{theorem}\label{thrm3}
 For an observed failure-free history $\vec{\sigma}^*=(\sigma^{*(1)},\ldots,\sigma^{*(n)})$ of length $n$, consider
\begin{equation}
\label{eq_obj3}
\phi^*_n
=
\inf_{\mathbbm P\in\mathcal D}\mathbb{P}(\text{next-demand success}\mid\text{history }\vec{\sigma}^{*})
\end{equation}
subject to \textbf{PKC\ref{pkc1}} and
\textbf{PKC\ref{pkc2}}.

\textbf{Solution:}

There exists a tuple $(
\phi_n^*,
1-\theta,\theta,
\qvstar_1,\qvstar_2
)$ that solves \eqref{eq_obj3}, where $\phi_n^*$ is 
\[
\phi_n^*
=
\begin{cases}
a,
&
\varepsilon\leqslant ab^{w-1},
\\[2mm]
\dfrac{
ab^n(1-\theta)
+
a^{n-w+1}\varepsilon\theta
}{
b^n(1-\theta)
+
a^{n-w+1}b^{w-1}\theta
},
&
\varepsilon> ab^{w-1}.
\end{cases}
\] and the relevant extremal prior is a two-point prior
\[
\mathbbm P(\vec Q=\qvstar_j)
=
\begin{cases}
1-\theta, & j=1,\\
\theta, & j=2,\\
0, & \text{otherwise},
\end{cases}
\] where, for $j=1,2$, the worst-case prior support locations $\qvstar_j=
\left(
\qstar_{1j}^{(1)},
\qstar_{01j}^{(2)},
\qstar_{11j}^{(2)},
\ldots,
\qstar_{01j}^{(n+1)},
\qstar_{11j}^{(n+1)}
\right)\in\Theta$ may be chosen as follows: 

\begin{enumerate}
    \item[(i)] for $\varepsilon\leqslant ab^{w-1}$, the worst-case support locations $\qvstar_j$ are not
unique---any admissible two-point prior satisfying the problem constraints and having next-demand success
probabilities $(1-\qstar_{01j}^{(n+1)})=a$ gives $\phi_n^*=a$;

\item[(ii)] for $\varepsilon>ab^{w-1}$, the components of
$\qvstar_j$ may be chosen such that 
\[
\begin{aligned}
1-\qstar_{1j}^{(1)}
=&\,
\begin{cases}
b, & j=1,\\
a, & j=2,\quad w\leqslant n,\\ 
b, & j=2,\quad w=n+1,
\end{cases}
\\[1ex]
1-\qstar_{01j}^{(i)}
=&\,
\begin{cases}
b,
& j=1,\quad i=2,\ldots,n,\\
a,
& j=2,\quad i=2,\ldots,n-w+1,\\
b,
& j=2,\quad i=\max\{2,n-w+2\},\ldots,n,\\
a,
& j=1,\quad i=n+1,\\
\dfrac{\varepsilon}{b^{w-1}},
& j=2,\quad i=n+1.
\end{cases}
\end{aligned}
\]
The remaining components of $\qvstar_j$, that is
$\qstar_{11j}^{(i)}$ for $i=2,\ldots,n+1$, do not affect either the
objective function or the window-based PK constraints and may therefore
be chosen arbitrarily in $[0,1]$.\end{enumerate}

\end{theorem}
\begin{proof}
        See~\ref{app_prof_of_thrm3}
    \end{proof}

Unlike history-robust PKs, the number of recent-history-selective PK
statements does not grow with history length, substantially
easing elicitation and optimisation.

\subsubsection{Reliability-Stationary Regime}
\label{sec_stationary_case}
In Theorem~\ref{thrm3} the
software evolves through successive learnt stages, so its
transition matrices may vary between demands. An important
special case is attaining a learnt stage after which 
further learning does not materially change reliability---the transition
matrices $Q^{(i)}$ become a common matrix $Q$.
This is still compatible with the software's parameters being updated. We refer to this as the
\emph{reliability-stationary regime}.

Once this regime has begun, consider an assessment whose retained history begins immediately after a successful demand. Then $Q^{(1)}_1
=
Q^{(i)}_{01}
=
Q_{01}$ for $i=2,\ldots,n+1$, while $Q^{(i)}_{11}
=
Q_{11}$, for $i=2,\ldots,n+1$. Consequently, the parameter space reduces from $\Theta=[0,1]^{1+2n}$ to $\widetilde{\Theta}=[0,1]^2$ with $\vec q=(q_{01},q_{11})\in\widetilde{\Theta}$, and a corresponding random parameter vector $\vec Q=(Q_{01},Q_{11})$. For realisation $\vec q\in\widetilde{\Theta}$, the common transition
matrix is then
\[
Q(\vec q)
=
\begin{pmatrix}
1-q_{01} & q_{01}\\
1-q_{11} & q_{11}
\end{pmatrix}
\]
For a failure-free history $\vec{\sigma}^*$ of length $n$, stationarity reduces the
likelihoods to $G_{\vec{\sigma}^*}({\vec q})
=(1-q_{01})^n$, $L_{\vec{\sigma}^*}({\vec q})
=(1-q_{01})^{n+1}$, while the likelihood of the failure-free window $\vec\sigma^*_w$ is $L_{\vec{\sigma}^*_w}({\vec q})
=(1-q_{01})^w$.
Moreover, the probability of success on the next demand is $1-Q_{01}$. The parameter $Q_{11}$
does not enter into these probabilities because the failure-free history
contains no transitions originating from a failure state.

The assessment problem of interest and its solution are given in  Theorem~\ref{thrm4}.
\begin{theorem}
\label{thrm4}
 For an observed failure-free history $\vec{\sigma}^*=(\sigma^{*(1)},\ldots,\sigma^{*(n)})$ of length $n$, consider
\begin{equation}
\label{eq_obj4}
\phi^*_n
=
\inf_{\mathbbm P\in\mathcal D}\mathbb{P}(\text{next-demand success}\mid\text{history }\vec{\sigma}^{*})
\end{equation}
subject to \textbf{PKC\ref{pkc1}} and \textbf{PKC\ref{pkc2}}.

\textbf{Solution:}

There exists a tuple $(
\phi_n^*,
1-\theta,\theta,
\qvstar_1,\qvstar_2
)$ that solves \eqref{eq_obj4}, where the infimum $\phi^*_n$ is 
\[\phi_n^*
=
\frac{
(1-\theta)(y_1^*)^{n+1}
+
\theta(y_2^*)^{n+1}
}{
(1-\theta)(y_1^*)^n
+
\theta(y_2^*)^n
},\] and the relevant extremal prior is a two-point prior
\[
\mathbbm P(\vec Q=\qvstar_j)
=
\begin{cases}
1-\theta, & j=1,\\
\theta, & j=2,\\
0, & \text{otherwise}.
\end{cases}
\] The worst-case support locations $\qvstar_j
=
(\qstar_{01j},\qstar_{11j})$ can be chosen to satisfy the following: \textbf{(i)} $\qstar_{01j}=1-y_j^*$ for $j=1,2$ where $y_1^*
:=
\max\{
l_1^{1/w},\,\tilde y_{1n}
\}$, $
y_2^*
:=
\varepsilon^{1/w}$ such that $\tilde y_{1n}$ 
uniquely solves $(1-\theta)y^{n+1}_{1n}
+
\theta\varepsilon^{n/w}
\left(
(n+1)y_{1n}-n\varepsilon^{1/w}
\right)
=0$ for $0< y_{1n}< \varepsilon^{1/w}$; \textbf{(ii)} $\qstar_{11j}$ can be any value in $[0,1]$ because $\qstar_{11j}$ does not enter into either the objective function or the window-based PK constraints.
\end{theorem}

\begin{proof}
See~\ref{app_prof_of_thrm4}.
\end{proof}

\section{Discussion}\label{sec_disc}\rabiu{make sure everything is consistent with the edge cases in the results}

The results in this section concern the learning-enabled shadow software, not the deployed fixed software. 
\subsection{Modelling Generalities and Related Results}
{\setlength{\emergencystretch}{1em}
The statistical model of Section~\ref{sec_meth} represents the software's evolving \emph{pfd} through a discrete-time, time-inhomogeneous, two-state stochastic process. PK-constrained joint priors capture an assessor's uncertainty about the $(1+2n)$ demand-indexed, potentially history-dependent failure probabilities in $\vec q$. These $\vec q$ probabilities may reflect the software's entire preceding evolutionary history, since learning can depend on accumulated experience beyond the most recent outcomes. Neither the evolution of the software's reliability, nor the outcome process obtained after accounting for uncertainty about $\vec q$, is necessarily Markovian. This generality allows assessors to express confidence in the software's ability to improve. Their assessments do not require justification of a specific dependence structure governing reliability evolution, reducing their evidential burden in practice. This generality also accommodates \emph{recursive self-improvement}, whereby software modifies its own learning mechanism, provided the modelling assumptions and PKs remain justified. As in other CBI applications, more detailed beliefs about such dependence can be incorporated into the PKs when justified.\par}

Previous CBI applications have also involved beliefs about the effectiveness of attempted software improvements, but not like this. In line with assessment standards and guidelines requiring arguments that software changes (e.g. changes to its codebase or operating environment) are unlikely to have degraded reliability, such beliefs have been encoded as \emph{not-worse-than-existing-system} (NWTES) or \emph{unconditional improvement} (UI) PKs (see \cite{ChakherlouSalakoStrigini2022ArguingSafety,littlewood2020reliability,salako2021generalised}). These PKs assert that the \emph{pfd} after the change is very likely to be at least as good as the \emph{pfd} before the change. In the intended assessment scenario these changes are infrequent, so that the statistical dependence between the pre- and post-change \emph{pfd}s needs to be justified only for the specific change. The NWTES/UI beliefs are natural in this setting, but more frequent changes may require justifying sequences of NWTES/UI beliefs that account for the cumulative non-stationary impact of the changes. In practice, providing sufficient evidence to justify this NWTES/UI belief sequence may prove challenging. Assessors must justify confidence in orderings of continually varying, unobservable marginal \emph{pfds}. More fundamentally, marginal \emph{pfd}s are generally insufficient for predicting reliability given the observed history. In contrast, our learning effectiveness PKs---i.e. \textbf{PKA\ref{pka1}}, \textbf{PKA\ref{pka2}}, \textbf{PKB\ref{pkb1}} and  \textbf{PKB\ref{pkb2}} for each history $\vec\sigma_k$, \textbf{PKC\ref{pkc1}} and
\textbf{PKC\ref{pkc2}}---are beliefs that express how likely observable sequences of software successes/failures are; the generality of our statistical model facilitates this. In this sense, these PKs extend the NWTES/UI PKs and the assessment scenarios with evolving software that CBI can be applied to.


Theorems~\ref{thrm1}--\ref{thrm4} concern the posterior probability of success on the next demand. Any failure-free sequence beginning with the next demand must include this success, so these probabilities  ``upper bound'' the conservative posterior probability of failure-free operation over any such sequence. If the theorems' worst-case posterior probabilities are too small for an application, so too are the corresponding conservative probabilities of longer failure-free sequences.

\kizito{More general than Markov models, important that the reliability process does not assume particular dependence structures beyond the consequence of learning being that the software's reliability tends to be improved over time (but perhaps still susceptible to regression; e.g. due to ``catastrophic forgetting''). Contextualise confidence in the effectiveness of the learning algorithm within wider and previous NWTES-constrained CBI studies. Also discuss how UI and NWTES approaches can model evolution, but in a more limited fashion (e.g. assuming particular reliability dependence across updates). The model presented here could apply to situations where the operational environment within which the software operates is non-stationary, resulting in variability of software reliability. Beliefs become expressions of confidence in the software's ability to remain likely to succeed despite operational profile variation: this has implications for extending changing-operational-profile-type results and UI-NWTES-type results. The results give upper bounds on ``success over a future horizon''-type claims: if the posterior pobability of success on the next demand is smaller than the required horizon probability, that horizon claim cannot be conservatively supported. It will be interesting to look at how har into the future conservative claims of reliability can be supported with the available evidence; this will require CBI extensions that explicitly model future reliability over specified horizons. Learning from experience is compatible with conservative managed/staged roll-outs. More recently, ``recursive self-improvement'' where AI models train the next generation of AI models might fit into this analysis as well, with temporary dips in reliability when next-generation models begin their training.}\rabiu{few paragraphs on evidence that continual learning can take place; alternative loss functions, alternative learning algorithms, \emph{memory aware synapses} (MAS),elastic-weight-consolidation, replay and distillation method, GEM meta-experience replay. Also relate this to catastrophic forgetting.}

Although the statistical model captures various forms of reliability evolution, our primary interest is in continually learning software. Continual learning does not require the update following an operational
outcome to be determined solely by the training error---i.e. a measure of the error between the software's output(s) on demand(s) and the desired output(s) of the software---associated with
that outcome. Updates may be computed using mini-batches consisting of outcomes with both zero and non-zero errors. More generally, updates in continual-learning methods may depend on both the current outcome and information retained from previous experience. For example, \textit{gradient episodic memory} (GEM) retains examples from previously learned tasks and uses the gradients computed from these episodic memories to constrain the gradient for the current task.  The constraints ensure that the parameter updates suggested by the most recent task are in the same general ``direction'' as the updates suggested by previous tasks \cite{lopezpaz2017gradient}.  

Continual learning mechanisms are motivated in part by the problem of \emph{catastrophic forgetting}---when adaptation to new experience can interfere with previously acquired knowledge \cite{goodfellow2015catastrophicforgetting,hadsell2020}. Different methods address this ``stability--plasticity'' problem in different ways \cite{rolnick2019experience}.\rabiu{rewrite the sentences emphasising how importance is implemented in this scheme specifically: there is a quadratic penalty term in the loss function during training that uses the Fisher information matrix to ensure the chosen model parameter values for a new task are not ``far away'' from the previously chosen parameter values on previous tasks. } For example, \textit{elastic weight consolidation} (EWC) adds a quadratic penalty to the training loss that discourages parameters from moving away from values learned on previous tasks, with the penalty for each parameter weighted by its importance as estimated using the Fisher information matrix \cite{Kirkpatrick2017}. Similarly, \textit{memory-aware synapses} (MAS) penalises changes to important parameters, but estimates their importance from the sensitivity of the model's outputs to small parameter changes, measured using gradients of the output function with respect to those parameters \cite{aljundi2018memory}\rabiu{improve this by linking the gradient of the model during training to definitions of the sensitivity of the model to small changes in each parameter}. Alternatively, replay-based methods preserve previous experience and reuse it during subsequent learning. For example, \textit{continual learning with experience and replay} (CLEAR) combines learning from new experience with off-policy learning from stored experience and uses behavioural-cloning losses to limit changes in the policy and value function associated with that experience \cite{rolnick2019experience}. 

These studies provide evidence that continual learning can incorporate new experience while retaining previously acquired capabilities. They support an assessor's prior confidence in the effectiveness of learning, although the strength of that confidence must be justified by evidence relevant to the particular software being assessed. Mitigating catastrophic forgetting does not, by itself, guarantee that successive learning updates improve reliability.


\subsection{Implications of the Level of Detail in PKs}\label{sec_theorem12_disc}\rabiu{make sure all cross-references are referenced}
 \rabiu{you delay the practical consequences of this extremere}

At different levels of detail, the PKs in Section~\ref{sec_pk} express the assessor's confidence in how well learning prepares the software for future demands. We examine how this detail affects conservative reliability claims, discussing supporting engineering evidence in Section~\ref{sec_practical_guidance}. Our findings show that, even with strong confidence in learning effectiveness, accumulating successes can weaken assurance about preparedness for future demands.

Consider first the history-agnostic \textbf{PKA\ref{pka1}} and \textbf{PKA\ref{pka2}}. After observing the
first $n$ demands, the assessor's concern is with the
outcome of the next ``as-yet-unseen'' demand, namely the
$(n+1)^{\mathrm{th}}$ demand. With these PKs, the assessor can express confidence that the software will successfully handle the next demand, without distinguishing between the possible preceding sequences of successes and failures. Theorem~\ref{thrm1} shows that these beliefs can still be
satisfied even when, given the sequence of successes and failures
observed so far, it is very unlikely that the sequence will end in
success on the next demand. Consequently, the assessor's worst-case posterior probability of next-demand success is zero, providing little practical assurance about reliability.
\rabiu{improve this paragraph fro brevity and clarity}

The support locations $\qvstar_1$ and $\qvstar_2$ of the extremal prior distribution help explain how such a pessimistic assessment can arise. At these locations, the observed history $\vec{\sigma}^{*}$ remains possible, whereas $\vec{\sigma}^{*}$ together with success on the next demand has zero joint likelihood. This remains consistent with the history-agnostic PKs. These PKs express the assessor's beliefs about bounds on the marginal probability of success on the next demand, which accounts for all possible preceding histories (not only the observed  $\vec{\sigma}^{*}$). Thus, other possible histories can contribute sufficient weight for the marginal success probability to satisfy the PK bounds, despite a zero  joint likelihood of $\vec{\sigma}^{*}$ and success on the next demand.

Theorem~\ref{thrm1}'s zero posterior probability is an extreme worst-case result, but it reflects a broader concern. Less extreme admissible priors can still lead the assessor to assign only a small belief to success on the next demand after observing $\vec{\sigma}^{*}$, while remaining consistent with the PKs. Such assessments are plausible when the available prior evidence supports only the history-agnostic PKs. Since PKs reflect the assessor's beliefs about learning effectiveness, low confidence (in next-demand success after $\vec{\sigma}^{*}$) is compatible with continual-learning mechanisms susceptible to catastrophic forgetting. The concern therefore extends beyond the zero posterior result---beliefs about marginal success may still provide little practical assurance about success after the particular observed history $\vec{\sigma}^{*}$.

\rabiu{shorten long sentences and clear relationship between evidence and beliefs. also tell the reader about evidence supporting more detailed pk later dicussed in sec~\ref{sec_practical_guidance}}

At the other extreme, more detailed prior evidence may justify the belief that next-demand success remains possible regardless of the operational history that precedes it. The history-robust PKs (i.e. \textbf{PKB\ref{pkb1}} and \textbf{PKB\ref{pkb2}} for each history $\vec\sigma_k$) express this belief in terms of individual path probabilities (each path is a history followed by next-demand success). Once a history is observed, the associated PK still requires success on the next demand to remain possible. 
In this way, the history-robust formulation rules out the mechanism that leads to the zero posterior result in Theorem~\ref{thrm1}.

\begin{table}[pos=!htbp]
\centering
\caption{Illustration of the rapid growth in path-wise PK 
requirements and the combinatorial size of exhaustive $A_S$ enumeration under the history-robust formulation, even for 
very short operational histories.}
\label{tab_pathwise_complexity}
\begin{tabular}{cccc}
\toprule
Demands & Possible & Path-wise & Candidate \\
        & paths    & PK statements & subsets $A_S$ \\
$n$ & $m=2^{n}$ & $2m$ & $2^{m}$ \\
\midrule
5  & 32        & 64        & $2^{32}$ \\
10 & 1,024     & 2,048     & $2^{1024}$ \\
20 & 1,048,576 & 2,097,152 & $2^{1,048,576}$ \\
\bottomrule
\end{tabular}
\end{table}

But, requiring the PKs to cover every possible history comes at a considerable practical cost. As shown in Section~\ref{sec_theorem2} and Table~\ref{tab_pathwise_complexity}, the number of history-specific PK statements grows exponentially with the history length $n$, while the number of candidate $A_S$ (subsets of the $\vec q$-parameter space defined by combinations of PK intervals) grows doubly exponentially, reaching prohibitively large values even for exceptionally short operational histories. In many safety-critical applications, software encounters substantially more demands than those considered in the table. Although some candidate $A_S$ may be empty, their identities are not generally known \emph{a priori}, and an exhaustive enumeration procedure would need to establish which $A_S$ are non-empty. Moreover, determining the corresponding worst-case prior requires optimising over the relevant $A_S$. Even if structural relationships between path probabilities are exploited to reduce the number of candidate $A_S$ examined, the exponential growth in the number of constraints quickly results in an insurmountable practical obstacle.


So, history-robust PKs provide a useful theoretical benchmark when beliefs for every operational history can be justified. Theorem~\ref{thrm2} allows for more favourable posterior reliability claims than Theorem~\ref{thrm1}, albeit at impractical cost. This is consistent with previous CBI studies showing that richer prior evidence (gathered at increased cost) can support stronger conservative reliability claims  \cite{zhao2015conservative,strigini2013software, ChakherlouSalakoStrigini2022ArguingSafety, salako2021generalised}. This trade-off motivates an intermediate PK formulation that retains some history-specific information without requiring separate beliefs for every possible history.



\subsection{Implications of Recent-History-Selective PKs}
\label{subsec_implicationsofrecenthistory}

Under this intermediate formulation, the assessor expresses beliefs about failure-free operation over a recent-history horizon (i.e. a window) that includes success on the next demand. The window length is $w$, comprising the most recent $w-1$ outcomes together with success on the next demand. Thus, $w$ specifies the horizon of the reliability event to which the beliefs apply. Section~\ref{sec_window_pk} justifies this choice.

\begin{figure*}[pos=!t]
    \centering
    \begin{subfigure}[t]{0.48\textwidth}
        \centering
        \includegraphics[width=\linewidth]{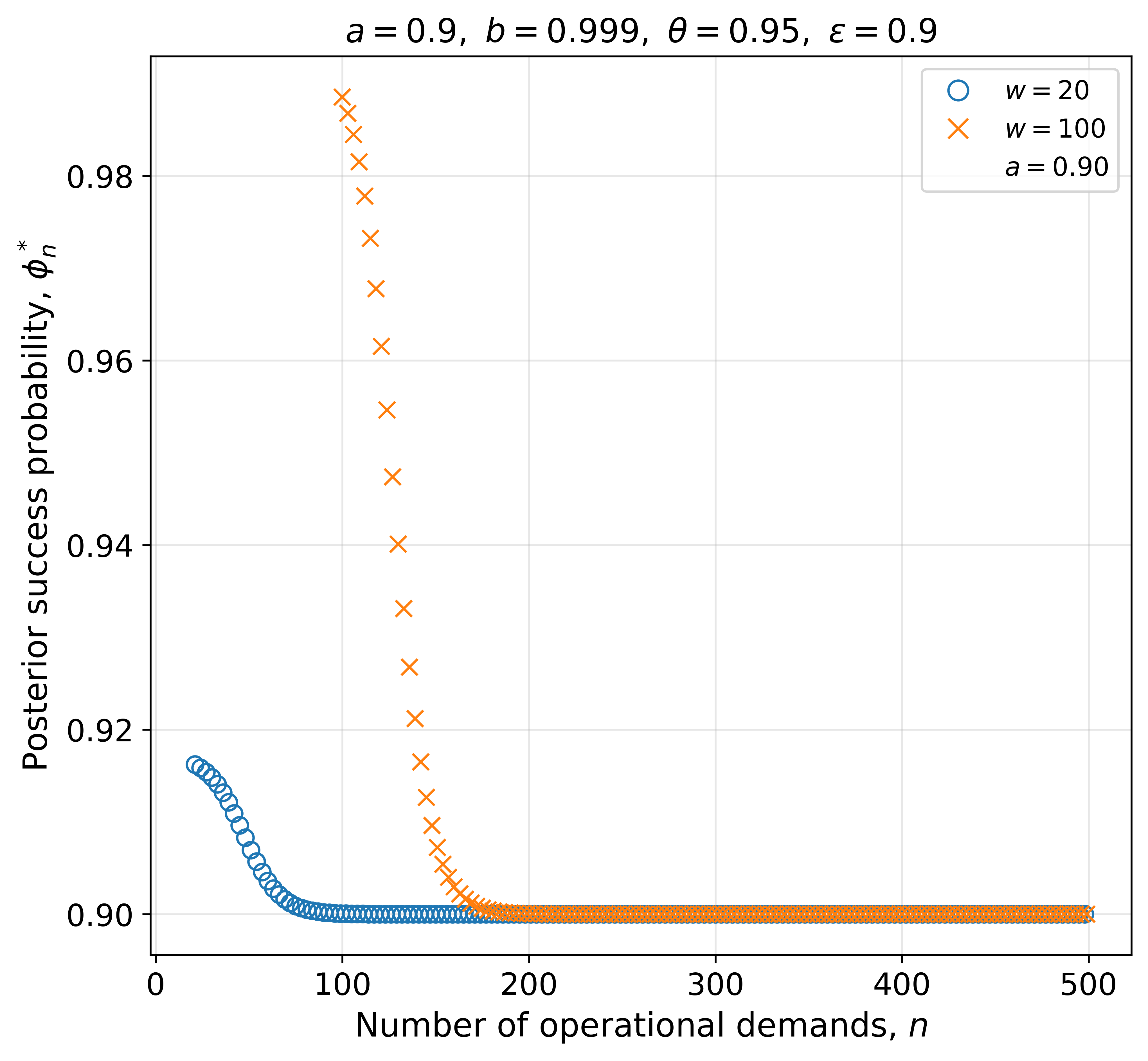}
        \caption{Effect of accumulating failure-free operational evidence.}
        \label{fig_sensitivity_n_thm3}
    \end{subfigure}\hfill
    \begin{subfigure}[t]{0.48\textwidth}
        \centering
        \includegraphics[width=\linewidth]{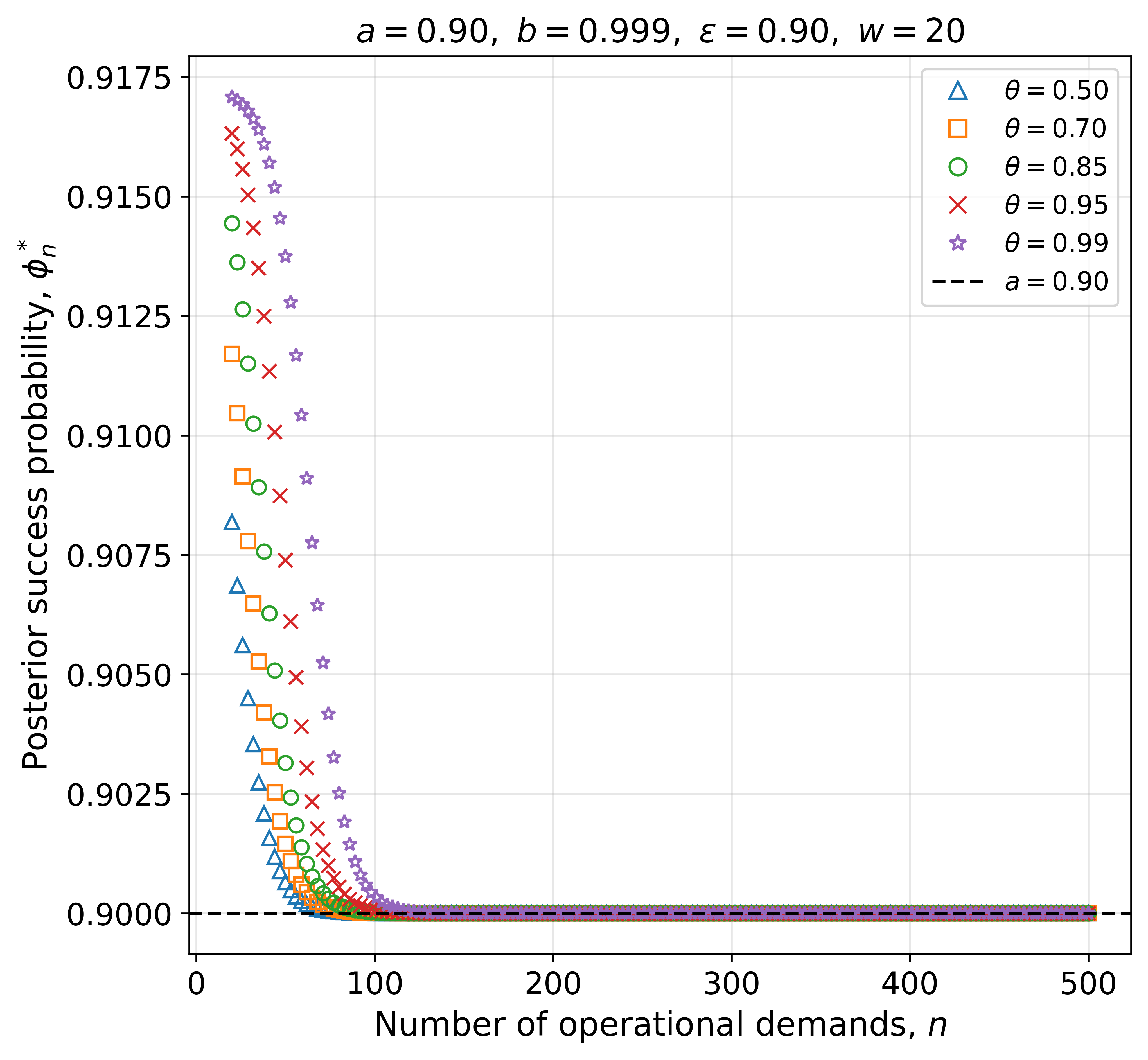}
        \caption{Effect of assessor confidence $\theta$.}\label{fig_sensitivity_theta_thm3}
    \end{subfigure}

    \vspace{0.5em}

    \begin{subfigure}[t]{0.48\textwidth}
        \centering
        \includegraphics[width=\linewidth]{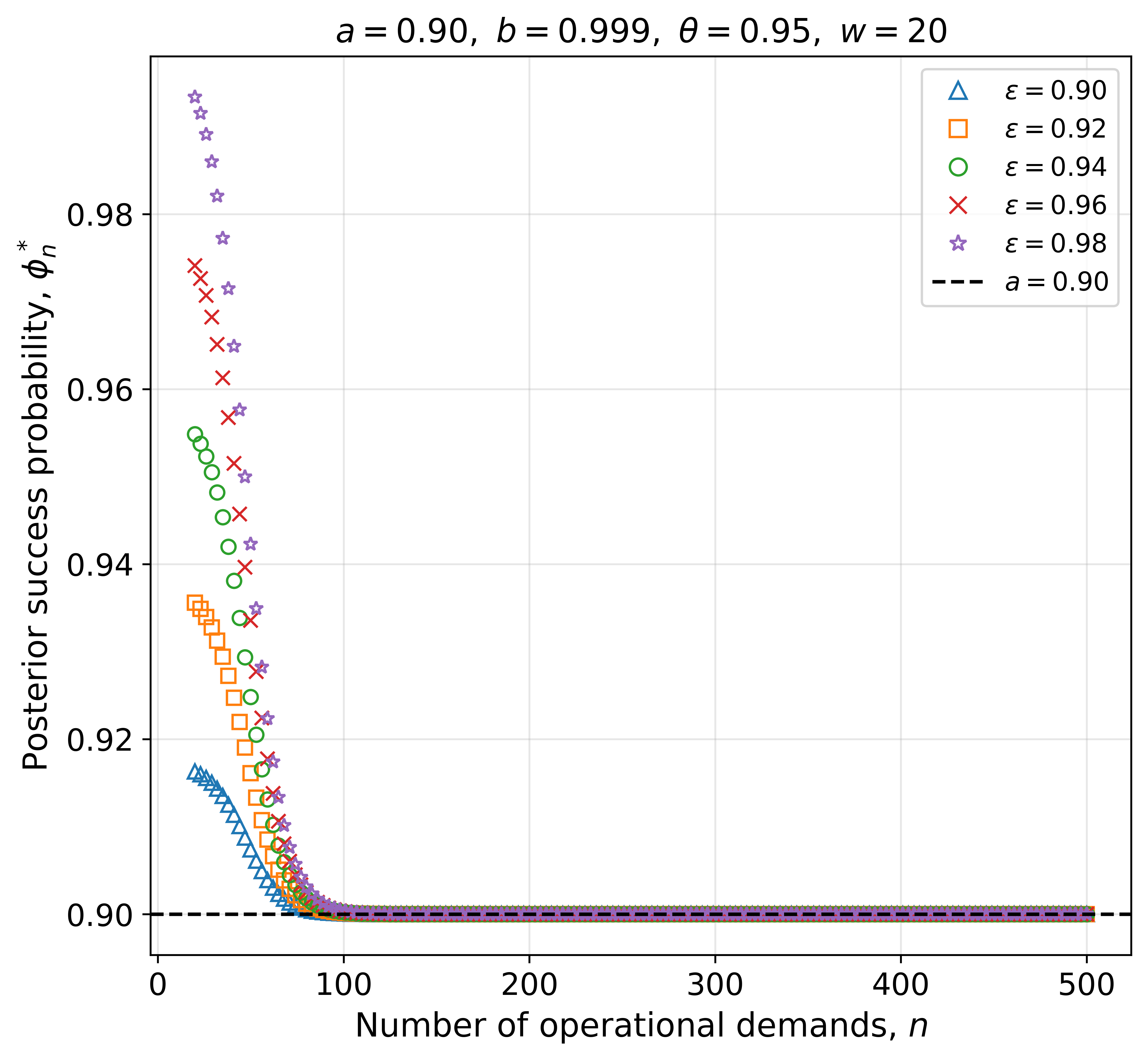}
       \caption{Effect of PK threshold $\varepsilon$.}\label{fig_sensitivity_eps_thm3}
    \end{subfigure}\hfill
    \begin{subfigure}[t]{0.48\textwidth}
        \centering
        \includegraphics[width=\linewidth]{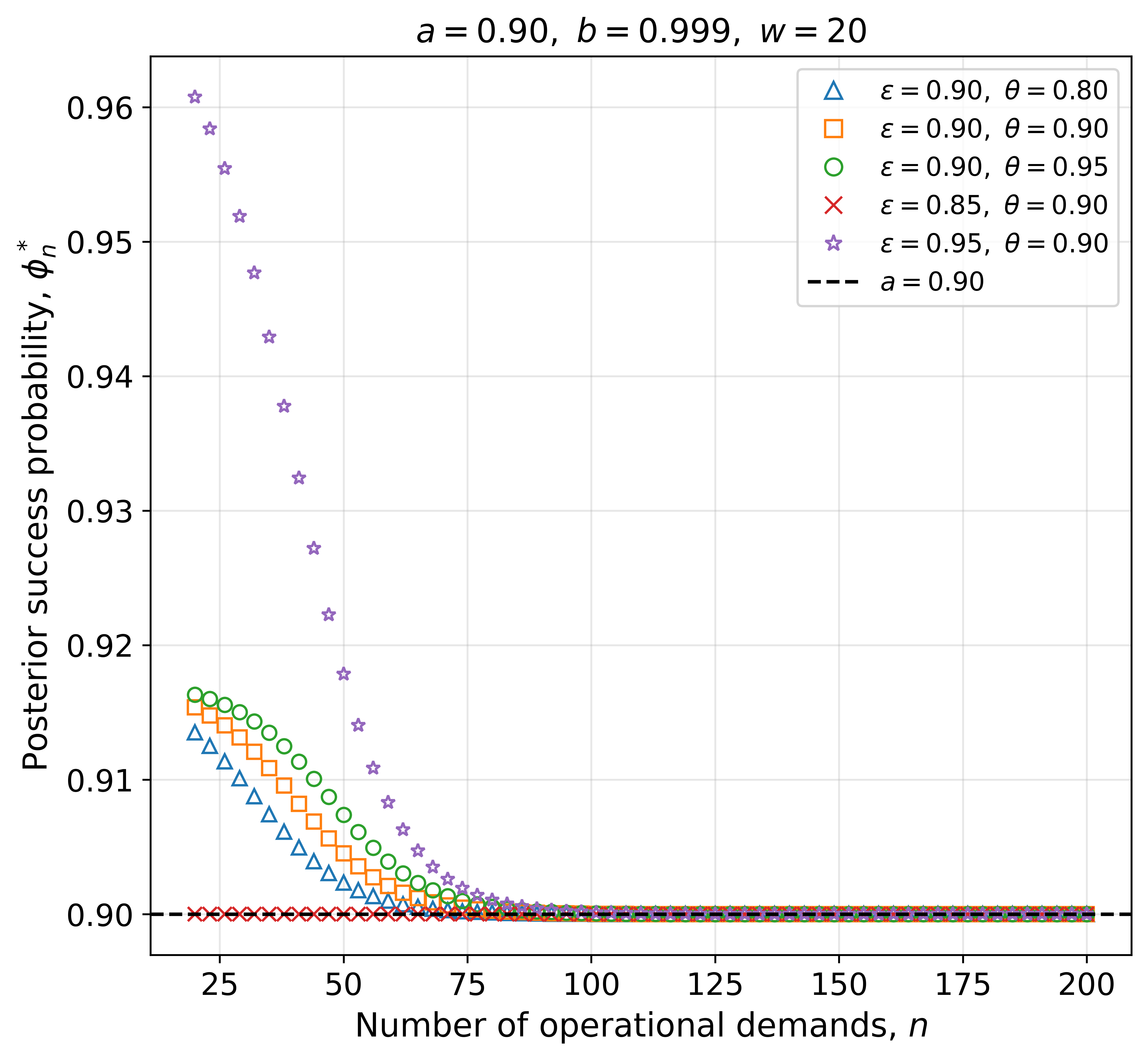}
        \caption{Joint effect of $\varepsilon$ and $\theta$.\kizito{The $\varepsilon=0.9,\theta=0.9$ case is duplicated. Maybe you should compute $\varepsilon=0.95,\theta=0.8$?}}\label{fig_sensitivity_eps_theta_thm3}
    \end{subfigure}

    \caption{Sensitivity analysis of the conservative posterior probability under the window-based worst-case model of Theorem~\ref{thrm3}.}
    \label{fig_thm3_sensitivity}
\end{figure*}

We focus on the non-trivial case \(\varepsilon>ab^{w-1}\) of Theorem~\ref{thrm3}, since for \(\varepsilon\leqslant ab^{w-1}\) the conservative posterior probability of next-demand success is already at its lower bound, \(\phi_n^*=a\). When \(w\) is fixed with \(w\leqslant n\), so that at least one observed demand lies before the recent-history horizon, the conservative posterior probability decreases as failure-free operational evidence accumulates and converges to \(a\). Fig.~\ref{fig_sensitivity_n_thm3} illustrates this counter-intuitive behaviour, and the convergence is established in~\ref{app_prof_of_thmr3_convergence}. \rabiu{change the focus to explain why the counter-intuitive behaviour}  

\rabiu{improve this based on the new understanding/discussion; probability of success on the next demand given the observed history and the parameters satisfying the lower pk band is smaller than the..; probability of observing a failure-free history given the parameters satisfying the lower pk band is larger than ...}

The counter-intuitive behaviour arises from two opposing effects. To explain these effects, we first distinguish between more and less favourable scenarios, according to their probabilities of failure-free operation over the recent window. A higher probability represents a more favourable scenario, while a lower probability represents a less favourable one. In the extremal solution, the support point $\qvstar_1$ lies in the lower PK band and therefore represents the less favourable scenario, whereas $\qvstar_2$ lies in the upper PK band and represents the more favourable scenario.

On the one hand, given the observed history and parameters $\qvstar_1$, the probability of next-demand success is $a$. Given parameters $\qvstar_2$ instead, the corresponding probability is $\varepsilon/b^{w-1}$, which is larger. 

On the other hand, the probability of observing the complete failure-free history is \(b^n\) under \(\qvstar_1\), which is larger than the corresponding probability \(a^{n-w+1}b^{w-1}\) under \(\qvstar_2\). For fixed \(w\), the ratio of these likelihoods is \((b/a)^{n-w+1}\), which increases as \(n\) grows. This means accumulating failure-free operational evidence provides increasing support for the less favourable scenario, and explains why the worst-case posterior probability can decrease even though the software continues to handle demands successfully.

Theorem~\ref{thrm3} clarifies what successful operation tells a sceptical 
assessor about how well learning has prepared the software for 
future demands. In the more favourable extremal scenario, learning 
has prepared the software well despite 
relatively difficult earlier demands. In the less favourable 
scenario, earlier demands were relatively easy, but learning 
has left the software poorly prepared for a more difficult next 
demand. As the number of successes outside the PK horizon increases, the latter explanation is increasingly favoured: that earlier demands were easy, not that learning has been effective. Excluding such scenarios requires engineering evidence supporting stronger PKs (see Section~\ref{sec_limitation}).


The decreasing behaviour in Theorem~\ref{thrm3} has a precedent in CBI, although for a different reason. Salako and Zhao~\cite{salako2023independence} show that conservative software-reliability assessment can be performed without assuming statistically independent executions, and that imposing independence when dependence remains plausible can produce optimistic claims. They also examine alternative PKs concerning dependence between executions~\cite{salako2024demonstrating}. Under some of these PKs, further failure-free operation can eventually erode confidence in the software being sufficiently reliable. Theorem~\ref{thrm3} therefore shares the possibility that additional successful operation weakens a conservative claim, but the mechanism is different. In the correlated-execution setting, further successes can increasingly favour the explanation that executions are strongly positively correlated despite the software being insufficiently reliable. Theorem~\ref{thrm3} also allows dependent outcomes, but successes outside the PK horizon increasingly favour the less favourable reliability trajectory described above.

With fixed but uncertain reliability characteristics, additional successes can strengthen, not weaken, assurance. Bishop et al.~\cite{bishop2010toward} show that further failure-free operation strengthens the conservative \textit{pfd} claim under a threshold-\textit{pfd} PK, but what can ultimately be established depends on the PK specification. Augmenting that threshold PK with prior confidence in software fault-freeness permits stronger \textit{pfd} claims than the threshold PK alone. Strigini and Povyakalo~\cite{strigini2013software} similarly show that prior confidence in fault-freeness can combine with failure-free operational evidence to strengthen predictions of future reliability. More recently, Salako and Muhammad~\cite{salako2025conservative} establish that, for fixed reliability and histories containing both successes and failures, further successes strengthen their conservative claim.


\rabiu{revisit this section after Kizito has written the earlier section discussing NWTES}

\rabiu{highlight previous NWTES results practically, and explain how our results using more general NWTES extend those practical insights}


\kizito{I rewrote all of the following paragraphs till the end of this subsection}

Previous NWTES-based CBI studies also highlight important limitations with using operational evidence across software changes. Littlewood et al.~\cite{littlewood2020reliability} show that, even if a changed system is guaranteed to not be worse than its predecessor, adopting the predecessor's \emph{pfd} distribution as the replacement's prior is not conservative and can yield optimistic reliability assessments. Salako et al.~\cite{salako2021generalised} further show how a strong NWTES PK, expressing high confidence that a change has not degraded dependability, can reduce the amount of failure-free testing required after the change. However, with more failure-free evidence from before the change, the conservative post-change reliability claim can eventually weaken, requiring more post-change testing. This counter-intuitive result arises because the evidence increasingly favours a scenario permitted by the PKs: a highly reliable predecessor with an insufficiently reliable replacement.

Theorem~\ref{thrm3} establishes an analogous counter-intuitive result for continually learning software. Whereas NWTES-based PKs relate the \emph{pfd}s of a predecessor and its replacement, the recent-history-selective PKs distinguish earlier operation from the recent-history horizon over which the probability of failure-free operation is constrained. In both settings, earlier successful operation can have an adverse effect on the conservative claim. For fixed $w\leqslant n$, Theorem~\ref{thrm3}'s conservative posterior probability decreases towards $a$ with more failure-free evidence (see Fig.~\ref{fig_thm3_sensitivity}).

These results also indicate how stronger claims may be supported. 
More informative engineering evidence may justify learning-effectiveness PKs covering a longer operational history, reducing the extent to which earlier successes can make less reliable trajectories appear more plausible. When the PKs cover the entire observed history ($w=n+1$), the adverse effect of more failure-free evidence disappears. Alternatively, evidence that reliability is essentially unchanged by further learning  may justify the reliability-stationarity of Theorem~\ref{thrm4}, under which successes strengthen the conservative claim (see Section~\ref{subsec_practicalimplications_stationarymodel}).

To illustrate, consider  Fig.~\ref{fig_sensitivity_n_thm3}. With history length $n$, a larger recent-history horizon $w$ (hence a larger $w/n$) gives a stronger worst-case posterior claim. Larger $w$ means fewer earlier successes outside the PK horizon to support the less favourable support point $\qvstar_1$. Note that $\varepsilon$ is held fixed here, while $\rho=\varepsilon/b^w$ changes with $w$. The boundary case $w=n+1$ is when the recent-history-selective PKs apply to the complete failure-free history of length $n$ together with success on the next demand. Then, no observed success lies outside the horizon covered by the PKs, and the mechanism responsible for the decreasing worst-case  posterior probability no longer applies. Indeed, both extremal prior support points assign the same probability $b^n$ to the observed failure-free history, so the history itself does not give one support point increasingly more weight than the other. They differ only in the probability of success on the next demand. In this case, $\phi_n^*=a(1-\theta)+\frac{\varepsilon}{b^n}\theta$. For fixed $\varepsilon$, the worst-case posterior probability $\phi_n^*$ increases as the failure-free history grows (for as long as $\varepsilon< b^{n+1}$). This presumes that the assessor can justify the corresponding longer-horizon PK as $n$ increases; unlike the fixed-$w$ analysis, the event constrained by the PK changes with the history length. 

The choice of $w$ is an important assessment judgement founded on whether the related PK can be justified by engineering evidence. The fact that a larger $w$ supports stronger claims is not, by itself, a justification for choosing it.

Figs.~\ref{fig_sensitivity_theta_thm3}--\ref{fig_sensitivity_eps_theta_thm3} show that increasing either $\varepsilon$ or $\theta$ leads to stronger claims. For fixed $w$ and $b$, $\varepsilon$ determines the boundary between the less-favourable lower and more-favourable upper PK bands, while $\theta$ determines how much prior confidence is assigned to the upper band. 

$\phi^*_n$ is more sensitive to $\varepsilon$ than to $\theta$. In Fig.~\ref{fig_sensitivity_eps_theta_thm3}, increasing $\theta$ from $0.80$ to $0.90$ has little effect after $50$ successful demands, whereas increasing $\varepsilon$ from $0.85$ to $0.95$ raises $\phi_n^*$ by about $0.02$, compared with $0.06$ after $25$ demands. This relative sensitivity is specific to the  PKs and parameter ranges considered here, and is not a general CBI property.

 


\rabiu{find works on the assessment challenges arising from software subject to concept drift}\kizito{I have edited the beginning of the following paragraph}

The foregoing makes clear that reliability variability complicates assessments of continually learning software. One might ask: why not suspend learning altogether and undertake a conventional reliability assessment of the resulting fixed software? For one thing, continual learning may be integral to the intended functionality of safety-critical software, particularly when adaptation to changing operational conditions is required. Tsuchiya et al.~\cite{tsuchiya2024online} demonstrate the benefits of online adaptation of a learned vehicle dynamics model to previously unseen road conditions. In experiments with a scaled vehicle, online adaptation yields better prediction and control performance than retaining a fixed model. Similarly, Stocco and Tonella~\cite{stocco2022confidence} show that learning from operational data enables an autonomous-driving misbehaviour predictor to adapt to changes in nominal driving behaviour. Suspending learning during assessment would temporarily prevent such adaptation. If learning continues in a separate software instance, the software under assessment may increasingly lag behind the latest learned state.

Importantly, suspending learning does not necessarily eliminate variability in reliability characteristics. The reliability of fixed software may still vary as its operational profile changes. Existing reliability assessment approaches accommodate such variability under particular modelling assumptions. For example, Bishop and Povyakalo~\cite{bishop2017deriving} characterise reliability under different operational profiles using common demand-class-specific failure probabilities. Pietrantuono et al.~\cite{pietrantuono2020reliability} assume that operational-profile changes affect the occurrence probabilities of input-space partitions but not the conditional distribution of inputs within them. Where such assumptions cannot be justified, assessing fixed software presents a challenge analogous to assessing continually learning software---reliability may evolve in a way the assessor cannot specify precisely.

Our methodology accommodates such variability without prescribing a reliability evolution law, thereby permitting learning to continue during assessment. Indeed, it could also be applied to fixed software under a varying operational profile, if its assumptions and PKs are justified there. In this setting, the mathematical formulations of the learning-effectiveness PKs admit an alternative interpretation. They express the assessor's confidence in the software's resilience—i.e. its ability to sustain reliable operation despite operational-profile variability.

\emph{Concept drift} could explain such variability. The relationships underlying a learning task may change over time, so software that previously performed well may cease to do so. Hinder et al.~\cite{hinder2024concept} discuss the safety implications of such changes and the importance of detecting and analysing them. Poenaru-Olaru et al.~\cite{poenaru2025reliability} study concept-drift monitoring and retraining for software failure-prediction models.


Methods for coping with non-stationarity often determine how past data influence subsequent learning. Widmer and Kubat~\cite{widmer1996learning} retain a window of currently trusted examples and hypotheses that is revised as the underlying concept changes. Bifet and Gavald\`a~\cite{bifet2007learning} use an adaptive window that grows during stable periods and shrinks when change is detected, thereby reducing the influence of older data. De Lange and Tuytelaars~\cite{delange2021continual} take a different approach, allowing class prototypes to evolve continually as new non-stationary data arrive. These methods concern how the learner adapts to changing data. The present work instead examines how operational evidence informs conservative reliability assessments when software reliability evolves.

The ``windows'' used in these learning methods serve a different purpose from the assessment horizon $w$ in the recent-history-selective PKs. In Widmer and Kubat~\cite{widmer1996learning} and Bifet and Gavald\`a~\cite{bifet2007learning}, the ``window'' is part of the learning or change-detection mechanism: it determines which past observations are treated as relevant when adapting the model to current conditions. Changing this ``window'' can affect the information used for learning and, consequently, the behaviour of the resulting model.
\rabiu{make the difference clearer; they use window size to estimate the reliability level of the learner, so that window size contributes to learning algorithms}

The horizon $w$ is not a learner window: it determines neither the observations used by the learning algorithm nor those retained for Bayesian updating. Increasing $w$ extends the history over which the assessor's prior beliefs apply, while decreasing $w$ restricts to more recent operation.

\subsection{The Reliability-Stationary Model}
\label{subsec_practicalimplications_stationarymodel}

\begin{figure*}[pos=!t]
\centering
\begin{subfigure}[t]{0.48\textwidth}
\centering
\includegraphics[width=\linewidth]{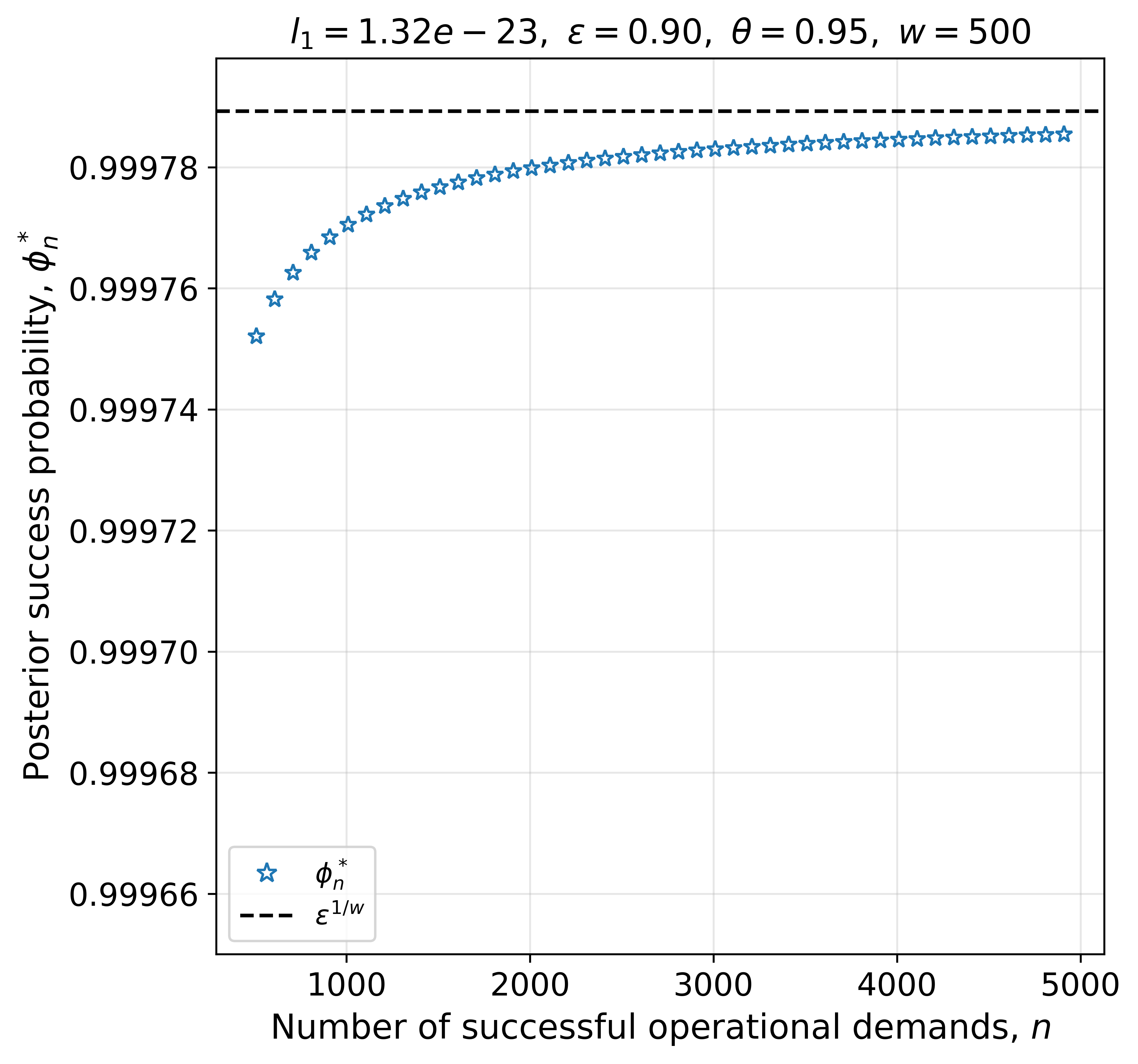}
\caption{Effect of accumulating failure-free operational evidence.}
\label{fig_sensitivity_n_thm4}
\end{subfigure}\hfill
\begin{subfigure}[t]{0.48\textwidth}
\centering
\includegraphics[width=\linewidth]{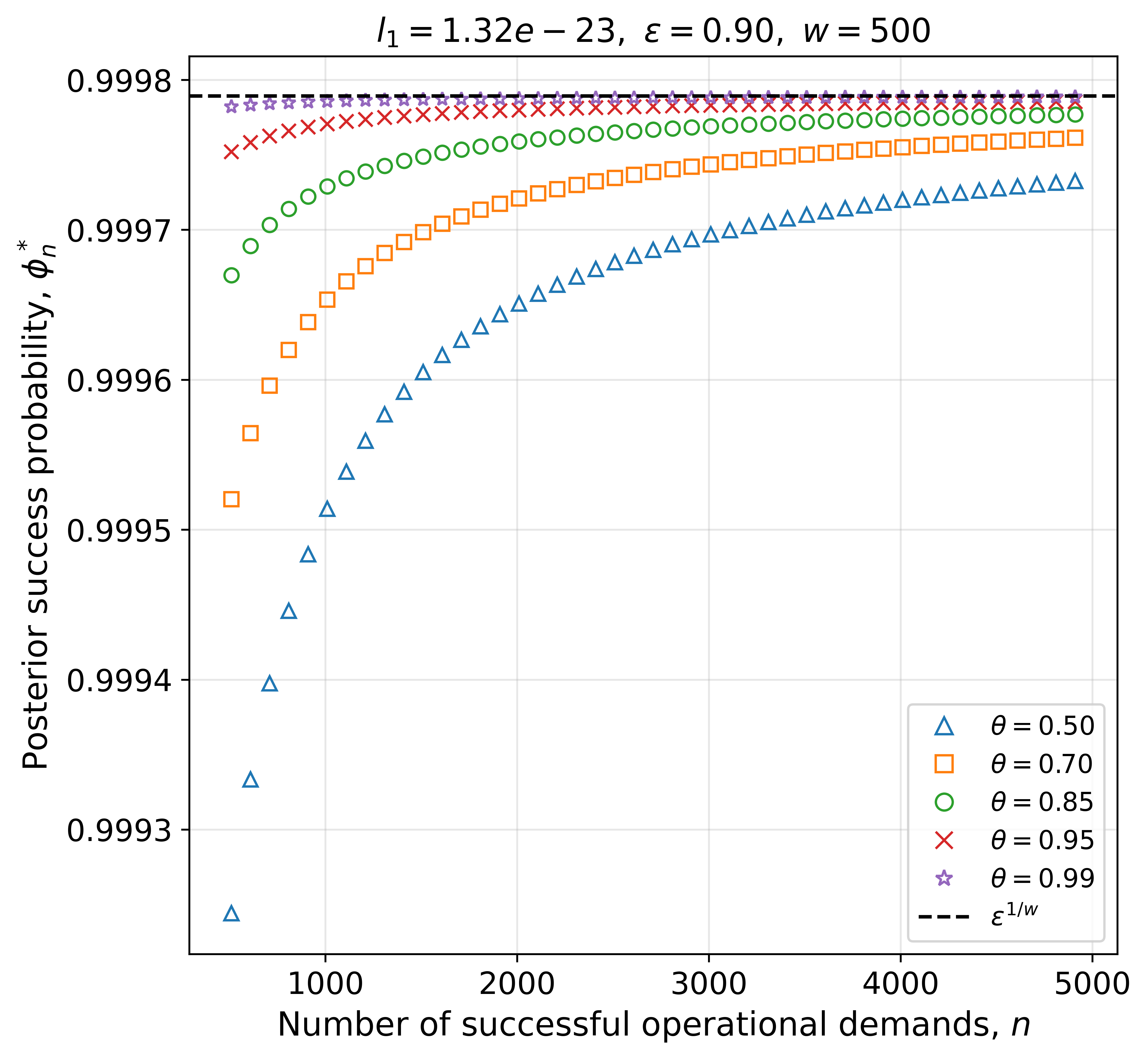}
\caption{Effect of prior confidence $\theta$.}
\label{fig_sensitivity_theta_thm4}
\end{subfigure}

\vspace{0.5em}

\begin{subfigure}[t]{0.48\textwidth}
    \centering
    \includegraphics[width=\linewidth]{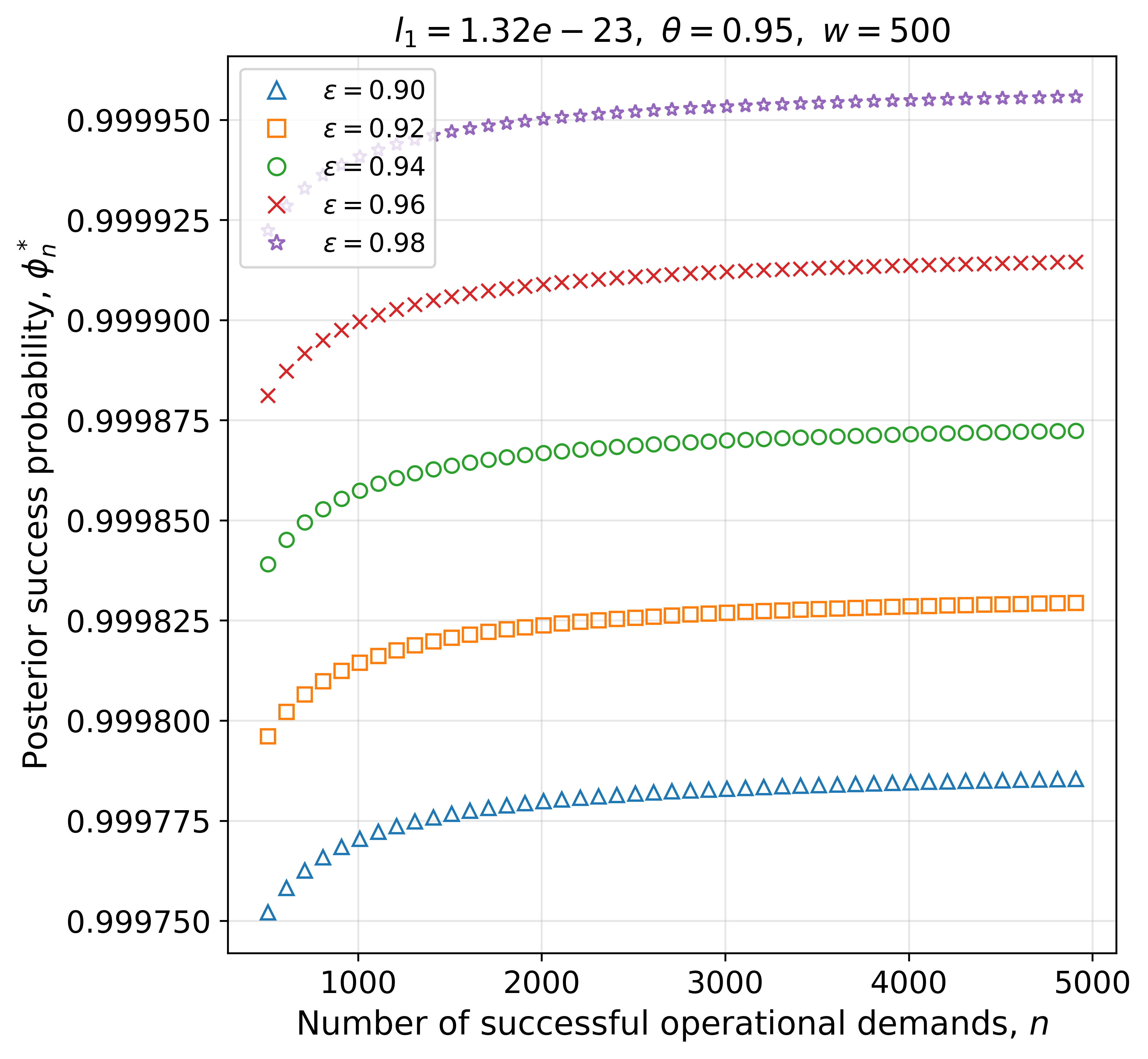}
    \caption{Effect of PK threshold $\varepsilon$.}
    \label{fig_sensitivity_eps_thm4}
\end{subfigure}\hfill
\begin{subfigure}[t]{0.48\textwidth}
    \centering
    \includegraphics[width=\linewidth]{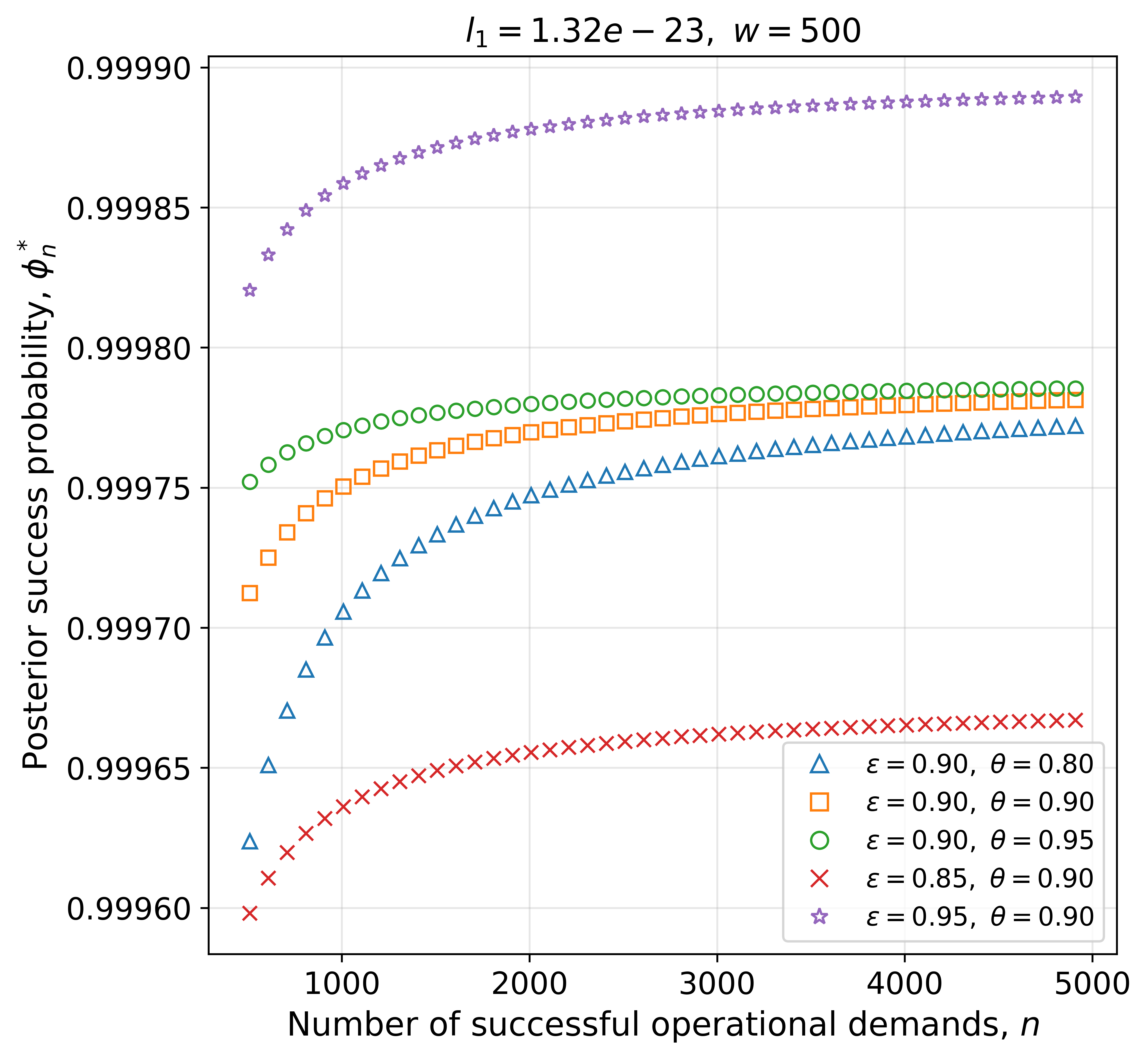}
    \caption{Joint effect of PK threshold $\varepsilon$ and prior confidence $\theta$.\kizito{The $\varepsilon=0.9,\theta=0.9$ case is duplicated. Maybe you should compute $\varepsilon=0.95,\theta=0.8$?}}
    \label{fig_sensitivity_eps_theta_thm4}
\end{subfigure}

\caption{Sensitivity analysis of the conservative posterior
probability under the reliability-stationary model of
Theorem~\ref{thrm4}.}
\label{fig_thm4_sensitivity}

\end{figure*}

Theorem~\ref{thrm4} concerns when further learning does not materially change  reliability. This stationarity is weaker than the assumption of \textit{i.i.d.} outcomes---the probability of the next outcome may still depend on the preceding outcome, while the transition probabilities themselves remain unchanged across demands. 
In Theorem~\ref{thrm4} the retained assessment history begins immediately after a successful demand. Under these conditions, successive successful demands provide evidence about the same unknown success probability that also governs success on the next demand. A long sequence of successes is more likely under the higher-reliability scenarios represented by the upper PK band than under the less reliable scenarios in the lower band. As successes accumulate, the lower-band scenarios become progressively less plausible relative to those in the upper band. Specifically, for any fixed $y_1<y_2^*=\varepsilon^{1/w}$, the likelihood ratio $(y_1/y_2^*)^n$ decreases with $n$. A smaller $y_1$ gives a more pessimistic prediction of next-demand success, but also makes the observed failure-free history less likely, thereby reducing the posterior weight of that scenario. As successes accumulate, the worst-case support location $y_1^*$ balances these competing effects by moving towards $y_2^*$. Consequently, for fixed $w$, $\phi_n^*$ is non-decreasing and converges to $\varepsilon^{1/w}$ (see Fig.~\ref{fig_sensitivity_n_thm4} and~\ref{app_convergnce_thm4}). This contrasts with Theorem~\ref{thrm3}, where earlier successes can instead provide increasing support for a reliability trajectory with a lower probability of success on the next demand.

The remaining sensitivity analyses in Figs.~\ref{fig_sensitivity_theta_thm4}--\ref{fig_sensitivity_eps_theta_thm4} show that, over the parameter ranges considered, increasing either $\varepsilon$ or $\theta$ leads to a stronger conservative posterior claim. The claim is more sensitive to $\varepsilon$ than to $\theta$, as in Theorem~\ref{thrm3}. 
$\varepsilon$ and $\theta$ also differ in their asymptotic influence on the claim as $n\rightarrow\infty$. For fixed $w$, $\phi_n^*\rightarrow\varepsilon^{1/w}$, so $\varepsilon$ determines the limiting conservative posterior claim, whereas $\theta$ influences the finite-history assessment but does not appear in the limiting value. 

\begin{figure*}[pos=!t]
\centering
\begin{subfigure}[t]{0.49\linewidth}
    \centering
    \includegraphics[width=\linewidth]{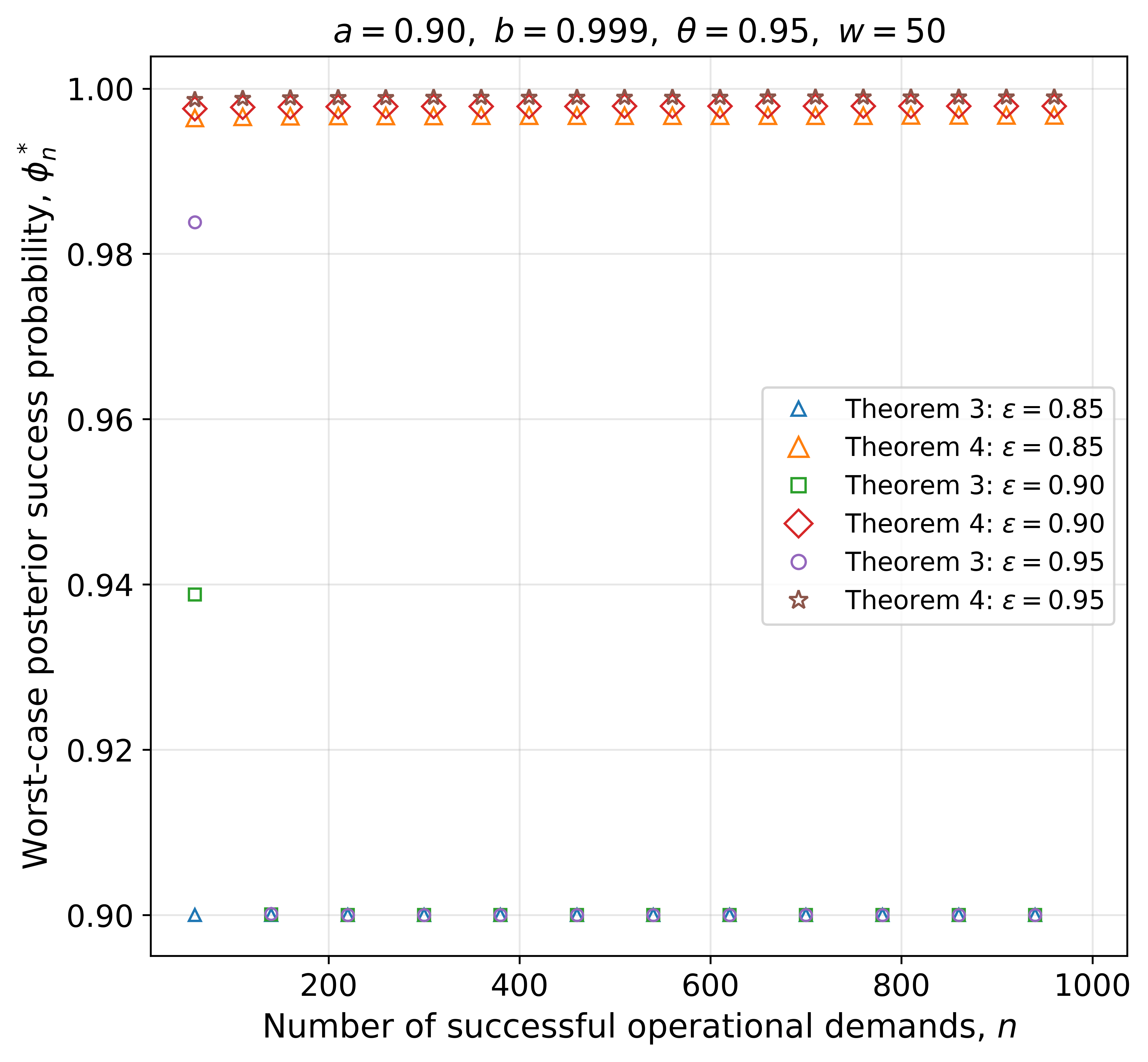}
    \caption{Comparison for different values of $\varepsilon$.}
    \label{fig_thm3_vs_thm4_Epsilon}
\end{subfigure}\hfill
\begin{subfigure}[t]{0.49\linewidth}
    \centering
    \includegraphics[width=\linewidth]{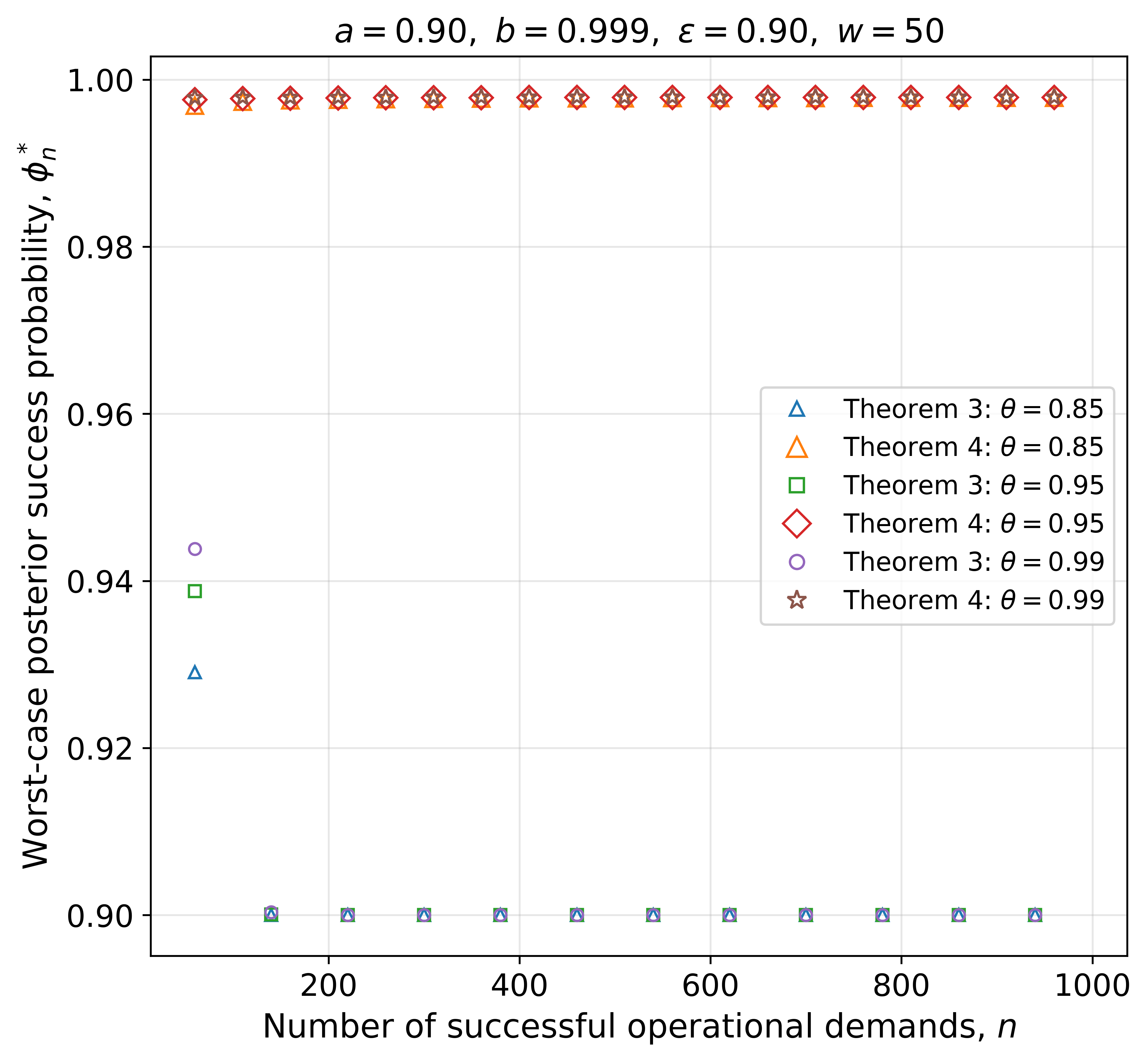}
    \caption{Comparison for different values of $\theta$.}
    \label{fig_thm3_vs_thm4_Theta}
\end{subfigure}

\caption{Comparison of the worst-case posterior probabilities
obtained from Theorems~\ref{thrm3} and~\ref{thrm4}.}
\label{fig_thm3_thm4_comparison}
\end{figure*}

Fig.~\ref{fig_thm3_thm4_comparison} numerically compares Theorems~\ref{thrm3} and \ref{thrm4}, highlighting the contrasting conservative claims under evolving and stationary reliability, their limiting behaviour, and their sensitivity to $\varepsilon$ and $\theta$, as discussed above.

\rabiu{this section should talk about the different forms of evidence suitable for justifying different forms of PK; strength of evidence justifies strength of PK}

\subsection{Practical Guidance}
\label{sec_practical_guidance}
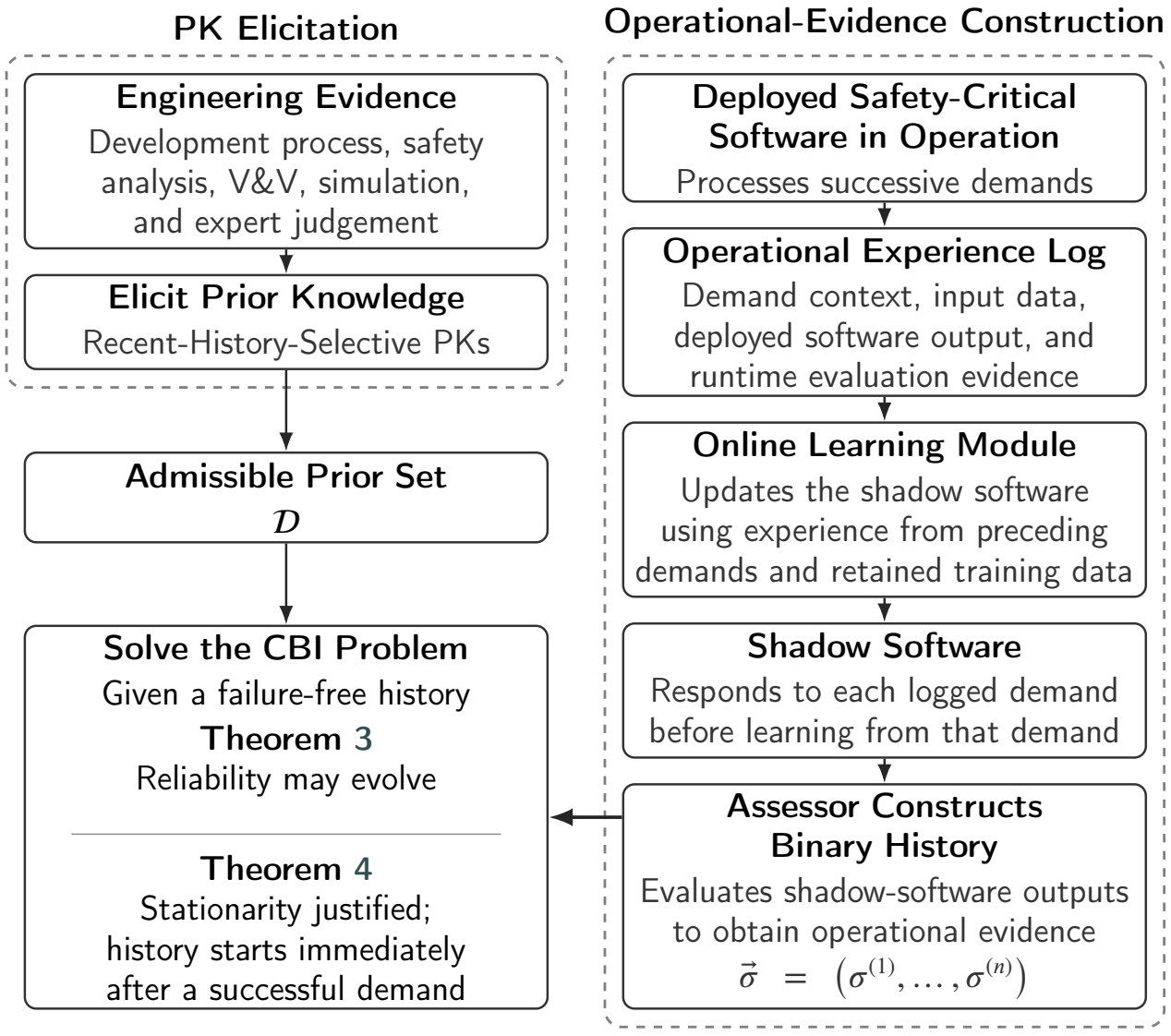
\begin{figure}[pos=!htbp]
\centering
\resizebox{1.0\linewidth}{!}{%
\begin{tikzpicture}[
    font=\large,
    >=Latex,
    thick,
    node distance=3mm and 8mm,
    boxSide/.style={
        draw=black!80,
        line width=0.8pt,
        rounded corners=4pt,
        align=center,
        fill=white,
        minimum height=11mm,
        text width=62mm,
        text=black,
        inner sep=3pt
    },
    process/.style={
        draw=black!80,
        line width=1.1pt,
        rounded corners=4pt,
        align=center,
        fill=white,
        minimum height=16mm,
        text width=66mm,
        text=black,
        inner sep=5pt
    },
    standardArrow/.style={
        ->,
        draw=black!85,
        line width=0.8pt
    },
    groupArrow/.style={
        ->,
        draw=black!85,
        line width=1.2pt
    },
    promotionArrow/.style={
        ->,
        dashed,
        draw=black!70,
        line width=0.8pt
    }
]
\node[boxSide] (eng) {
    \textbf{Engineering Evidence}\\[0.6mm]
    \color{black!80}
    Development process, safety analysis,
    V\&V, simulation, and expert judgement
};
\node[boxSide, below=of eng] (pk) {
    \textbf{Elicit Prior Knowledge}\\[0.6mm]
    \color{black!80}
    Recent-History-Selective PKs
};
\node[boxSide, anchor=north west] (sys) at ([xshift=9mm]eng.north east) {
    \textbf{Deployed Safety-Critical Software in Operation}\\[0.6mm]
    \color{black!80}
    Processes successive demands
};
\node[boxSide, below=of sys] (experience) {
    \textbf{Operational Experience Log}\\[0.6mm]
    \color{black!80}
    Demand context, input data, deployed software
output, and runtime evaluation evidence
};
\node[boxSide, below=of experience] (learning) {
    \textbf{Online Learning Module}\\[0.6mm]
    \color{black!80}
    Updates the shadow software using experience
    from preceding demands and retained training data
};
\node[boxSide, below=of learning] (shadow) {
    \textbf{Shadow Software}\\[0.6mm]
    \color{black!80}
    Responds to each logged demand before
    learning from that demand
};
\node[boxSide, below=of shadow] (sequence) {
    \textbf{Assessor Constructs Binary History}\\[0.6mm]
    \color{black!80}
   Evaluates shadow-software outputs to obtain operational evidence\\[0.6mm]
    
    $\displaystyle\vec{\sigma} = \bigl(\sigma^{(1)},\ldots,\sigma^{(n)}\bigr)$
};
\begin{pgfonlayer}{background}
    \node[
        draw=black!50,
        dashed,
        line width=0.9pt,
        rounded corners=6pt,
        fit=(eng) (pk),
        inner xsep=6pt,
        inner ysep=6pt,
        label={[font=\bfseries\large, text=black, yshift=2pt]above:PK Elicitation}
    ] (groupPK) {};
    \node[
        draw=black!50,
        dashed,
        line width=0.9pt,
        rounded corners=6pt,
        fit=(sys) (sequence),
        inner xsep=6pt,
        inner ysep=6pt,
        label={[font=\bfseries\large, text=black, align=center, yshift=2pt]above:Operational-Evidence Construction}
    ] (groupOps) {};
\end{pgfonlayer}
\node[boxSide, anchor=south] (cbi) at (eng.center |- sequence.south) {
    \textbf{Solve the CBI Problem}\\[0.6mm]
    Given a failure-free history\\[0.6mm]

    \textbf{Theorem~\ref{thrm3}}\\
    Reliability may evolve\\[0.6mm]

    {\color{black!50}\rule{0.85\linewidth}{0.4pt}}\\[0.6mm]

    \textbf{Theorem~\ref{thrm4}}\\
Stationarity justified; history starts immediately after a successful demand
};
\node[boxSide] (prior) at ($(pk.south)!0.5!(cbi.north)$) {
    \textbf{Admissible Prior Set}\\[0.6mm]
    $\mathcal{D}$
};
\draw[standardArrow] (eng) -- (pk);
\draw[standardArrow] (pk) -- (prior);
\draw[standardArrow] (sys) -- (experience);
\draw[standardArrow] (experience) -- (learning);
\draw[standardArrow] (learning) -- (shadow);
\draw[standardArrow] (shadow) -- (sequence);
\draw[standardArrow] (prior) -- (cbi);
\draw[groupArrow] (sequence.west |- cbi.east) -- (cbi.east);
\end{tikzpicture}%
}

\caption{
The conservative Bayesian assessment pipeline combines
recent-history-selective PKs with operational evidence
concerning the shadow software to obtain a conservative
reliability claim given a failure-free history.
}
\label{fig_methodology_pipeline}
\end{figure}

Evidence used to justify the PKs and modelling assumptions is distinct from the operational outcomes (from testing or deployment) used for Bayesian updating. The proposed methodology combines these forms of evidence. Fig.~\ref{fig_methodology_pipeline} summarises the workflow. At each assessment point, the assessor determines which PKs are supported by the available evidence and which assumptions about the evolution of the reliability characteristics are defensible. Operational evidence is then combined with the admissible prior set $\mathcal{D}$ to obtain the conservative posterior probability of success on the next demand. This workflow can be repeated as new evidence becomes available.

Given the practical relevance of recent-history-selective PKs (\textbf{PKC\ref{pkc1}} and \textbf{PKC\ref{pkc2}}) established in Sections~\ref{subsec_implicationsofrecenthistory} and \ref{subsec_practicalimplications_stationarymodel}, the usefulness of this workflow depends on how convincingly evidence supports these PKs' specification. In particular, the assessor must justify prior $\theta\times100\%$ confidence in the probability of a failure-free window of length $w$ satisfying the reliability target $\varepsilon$. For the relevant operational profile, the threshold $\varepsilon$ may be specified directly as a reliability requirement for failure-free operation over the window, or derived from other
reliability requirements through a probabilistic argument. Paterson et al. \cite{paterson2025safety} derive ML-component performance requirements from system safety requirements.

Justifying the prior confidence $\theta$ requires evidence of the learning algorithm's ability to achieve and sustain the required level of reliability over the specified window. Such evidence may concern the reliability of successive learned states and the learning procedure's ability to avoid reliability degradation. For example, Pham and Sun \cite{pham2024certified} develop a certified continual-learning approach aimed at preserving verified neural-network correctness properties during retraining. Koller et al. \cite{koller2018learning} demonstrate how learning-based control can maintain high-probability safety guarantees over successive decisions, while Katz et al. \cite{katz2023generating} combine neural-network verification with probabilistic model checking to bound the probability of unsafe behaviour over sequences of decisions. For very small failure probabilities, Arief et al. \cite{arief2021deep} develop statistically justified rare-event simulation methods, suggesting a means of assessing the probability of at least one failure within a specified window. Applying such methods to the shadow software would require accounting for its continual adaptation between demands. The resulting evidence can inform the assessor's judgement that the window probability satisfies $\varepsilon$, but does not uniquely determine $\theta$. That judgement must also account for the credibility and applicability of the underlying assumptions, the representativeness of the operational conditions, and the possibility of performance degradation or catastrophic forgetting. Structured expert elicitation provides established methods for making such probabilistic judgements explicit and auditable \cite{OHagan2019,Garthwaite2005Eliciting}.

The bounds $l_1$ and $l_2$ in \textbf{PKC\ref{pkc1}} and \textbf{PKC\ref{pkc2}}, instantiated as $a^w$ and $b^w$ in Theorems~\ref{thrm3} and \ref{thrm4}, require separate justification of the underlying success-probability limits $a$ and $b$. Evidence supporting the lower bound $a$ could come from identifying regions of the operational input space where successful operation can be established, and determining their prevalence under the relevant operational profile. Zhao et al. \cite{zhao2021assessing} demonstrate how ground-truth-oriented robustness evidence and operational-profile information can be combined to assess software reliability. The assessor must additionally justify the persistence of such guarantees across learned states; Pham and Sun \cite{pham2024certified} provide a precedent for preserving verified correctness properties during retraining. Justifying the upper bound $b<1$ requires different evidence: evidence that
errors persist with at least some minimum probability despite continued learning. Berisha et al. \cite{berisha2016bounds} derive empirically estimable bounds on the minimum achievable classification error, while Ishida et al. \cite{ishida2023bayes} estimate Bayes error arising from uncertainty in class assignments. Such analyses could support a small non-zero error floor, provided the relevant sensing limitations, class ambiguity and operating conditions persist as learning proceeds. Importantly, the bounds constrain first-demand success
probability and, thereafter, success probabilities conditional on immediately preceding success. The assessor must justify assigning zero prior probability to these probabilities lying outside $[a,b]$ as learning proceeds, which finite testing alone cannot generally justify. Evidence about bounds on unconditional per-demand success probabilities is not enough.

The choice of $w$ can be guided by the number of consecutive demands for which high reliability needs to be demonstrated under the relevant operational profile. Evidence supporting the corresponding PKs could be obtained by testing the
continually learning software using representative sequences of operational inputs, examining its ability to sustain reliability over the required number of demands. Gama et al.~\cite{gama2013evaluating} provide methods for evaluating evolving classifiers on temporally ordered data, while Raunak et al. \cite{raunak2025sequence} demonstrate how sequence-coverage analysis can expose failures associated with particular combinations of preceding inputs. Such evidence can help establish how far the assessor's belief about sustained successful operation may defensibly extend, accounting for the representativeness of tested sequences, dependence between outcomes, and uncertainty arising from finite testing. The selected $w$ must also be consistent with the reliability target $\varepsilon$ and the bounds $a^w<\varepsilon<b^w$. A shorter horizon should not be substituted merely because the available evidence cannot support the operationally required one, nor should a longer horizon be chosen merely because it produces a stronger conservative reliability claim.

Theorem~\ref{thrm4} may be applied where evidence supports assuming stable reliability despite continued learning. Evidence supporting this judgement could come from ongoing
verification and validation activities comparing reliability across successive learned states, supplemented where necessary by targeted evaluations under familiar and newly encountered operational conditions. Lopez-Paz and Ranzato \cite{lopezpaz2017gradient} establish evaluation measures for performance retention and knowledge transfer across successive learning tasks, while Soutif-Cormerais et al. \cite{soutifcormerais2023comprehensive} assess accuracy, forgetting and stability throughout online continual learning. De Lange et al. \cite{delange2023continual} show that evaluation only at task boundaries can conceal substantial temporary performance degradation, motivating more frequent evaluation of successive learned states. Consistently good performance across successive learned states, evaluated under comparable operational profiles and including conditions encountered during adaptation, could indicate further learning no longer materially changes the software's reliability. Such evidence does not prove the exact equality of the conditional transition probabilities in Theorem~\ref{thrm4}, since similar overall performance can conceal differences in the dependence between successive outcomes. The applicability of Theorem~\ref{thrm4} therefore remains an engineering judgement about the credibility of its stationarity assumption; where this cannot be justified, Theorem~\ref{thrm3} permits reliability to evolve.

Different reasonable interpretations of engineering evidence may support different values of $\theta$, $a$ and $b$. Sensitivity analysis can establish whether resolving such residual subjectivity would materially affect the conservative reliability claim. The analyses in Sections~\ref{subsec_implicationsofrecenthistory} and \ref{subsec_practicalimplications_stationarymodel} illustrate that the effects of these choices can differ substantially: the conservative posterior probability can be relatively insensitive to $\theta$, while whether reliability has
stabilised or not can have a much greater influence. Previous CBI applications provide further examples where reducing uncertainty does not necessarily strengthen reliability claims. Salako and Zhao \cite{salako2023independence} show that, with failure-free testing, conservative confidence can be insensitive to variations in prior belief about negative dependence between test outcomes, while Salako and Muhammad \cite{salako2026impact} demonstrate that distinguishing failure types does not affect conservative confidence when no failures are observed. For the present assessment, the conservative posterior probability could be recalculated over evidence-supported ranges of $\theta$, $a$ and $b$, including less restrictive support bounds, while respecting $a^w<\varepsilon<b^w$. Alternative choices of $w$ or $\varepsilon$ should be considered only as separately justified assessment scenarios, rather than adjustments made to strengthen the claim. Where both stationarity and non-stationarity are defensible, the results of Theorems~\ref{thrm3} and \ref{thrm4} could be compared. If the claim remains acceptable across defensible alternatives, greater precision in the underlying judgements may be unnecessary; otherwise, sensitivity analysis identifies where stronger evidence or a more qualified reliability claim is required.

\section{Limitations and Future Work}
\label{sec_limitation}


\kizito{PKs can be expressed over longer horizons that include future outcomes. Posterior probabilities over longer future horizons are also interesting but give more conservative claims (or do they necessarily?).}
\rabiu{relate this to what we found in this paper; as a consequence, increasing future demands in the posterior prob. will likely give more conservative prob because the event with more future demands is a subset of a single future demand. However, if we extend the horizon in the PK as well, that gives another CBI problem, which may yield a similar feature learnt from our data-fidelity paper---changing the amount of information used in the assessment doesn't preserve the ordering between probabilities of events.} 

The methodology could be extended to incorporate additional forms of prior knowledge beyond beliefs about learning effectiveness. Previous CBI studies show that prior confidence in software perfection can combine with accumulating failure-free operational evidence to strengthen claims \cite{bishop2010toward,strigini2013software,zhao2015conservative}. For continually learning software, however, perfection may be difficult to justify, and a failure-free history may be consistent with reliability trajectories that explain all observed successes but permit substantial deterioration following subsequent learning. Alternative PKs could express the assessor's degree of confidence that learning does not degrade reliability, or beliefs about conditional expected improvement across learning updates. Unlike perfection beliefs, these alternatives allow the software to remain imperfect, while still permitting occasional reliability regressions. Nevertheless, even high prior confidence in non-degradation, or bounds on the magnitude of possible regressions, might not exclude the adverse reliability trajectories responsible for weakening reliability claims. Future work should investigate PKs that prevent the asymptotic decline in reliability claims from Theorem~\ref{thrm3}.


A related direction is examining the robustness of the Theorem~\ref{thrm4} result. That theorem shows that conservative reliability claims strengthen with accumulating failure-free operational evidence when reliability stabilises. However, exact stationarity may be difficult to justify. Future work could investigate PKs expressing confidence in the stability of reliability across learning updates to determine conditions under which this favourable behaviour persists despite departures from stationarity. Of particular interest are constraints on the magnitude, direction, and cumulative effects of reliability changes, and the strength of the corresponding PKs.

The binary success/failure representation does not distinguish failure types with potentially different safety consequences. For example, in the ODD-violation classifier of Section~\ref{sec_example_av_scenario}, a false negative could leave a hazardous operating condition undetected, whereas a false positive could trigger an unnecessary fallback. Aggregating these outcomes into a single failure category may conceal changes in the relative frequencies of safety-critical errors as learning proceeds, even when overall reliability improves. Previous CBI research has shown how distinguishing failure types can materially affect conservative assessments when failures are observed \cite{salako2026impact}. Future work could extend our methodology to multi-category outcomes. 


The operational history is assumed available and trustworthy. In practice, operational evidence may be incomplete, delayed, incorrectly labelled, or affected by logging errors. Future work could incorporate uncertainty about the history itself, particularly where the ordering or recency of observations affects the assessment.

The recent-history-selective assessments in Theorems~\ref{thrm3} and~\ref{thrm4} are restricted to failure-free operation. This limits their applicability where failures persist despite continued learning; e.g. classification errors may be irreducible due to uncertainty in class assignments given the available inputs \cite{berisha2016bounds,ishida2023bayes}. Previous CBI research shows that operational histories containing both successes and failures can support conservative assessments when reliability is fixed \cite{salako2025conservative}. Extending such assessments to continually learning software, however, must avoid the combinatorial complexity of the history-robust PK formulation. One possibility is to formulate a fixed number of PKs expressing prior confidence in bounds on the probabilities of failure conditional on preceding successes or failures across successive learning updates. Such PKs would constrain reliability trajectories without requiring separate beliefs about individual operational histories. Under these bounds, the likelihood of an observed mixed history could be bounded using counts of the four possible outcome transitions, even as the transition probabilities evolve through learning. Future work could investigate whether these PKs can support informative and computationally tractable conservative claims without unduly restricting reliability evolution.



\section{Conclusion}
\label{sec_conclusion}

Consider an assessor seeking to demonstrate the required reliability of continually learning safety-critical software. Operational outcomes provide reliability evidence, but the software's learning can change its reliability. Development and verification evidence may engender confidence in the learning algorithm's ability to produce highly reliable
software. The challenge is to use such confidence to obtain meaningful assurance without making assessment impractical. Our conservative Bayesian inference (CBI) framework formalises this confidence as learning-effectiveness prior knowledge (PK)
and establishes the lowest predicted probability of next-demand success consistent with these beliefs and the observed outcomes.

An assessor may expect learning to deliver acceptable reliability on the next demand. History-agnostic PKs express this confidence in the overall chance of next-demand success, not in reliability after any particular sequence of successes and failures.
Even near-certainty of very high overall reliability leaves zero as the greatest defensible lower bound on next-demand success probability, whatever sequence is observed. This is because success can be highly probable overall yet impossible after the sequence actually observed. History-robust PKs instead
express separate beliefs about the likelihood of every possible sequence ending in next-demand success. If evidence warrants a positive minimum probability for every sequence ending in next-demand success, the conservative prediction is positive.
Yet each additional demand doubles the number of PK statements in this formulation. Substantiating and quantifying these beliefs and computing the predictions soon become prohibitive.

A more manageable compromise uses a ``window'' comprising the most recent demands in the assessed history together with the next demand. The assessor expresses confidence that the software meets a reliability target for the window, specified as a minimum probability of uninterrupted success (recent-history-selective PKs). While learning
can still alter reliability, a long failure-free record may be more likely for software that was highly reliable earlier but has poorer next-demand prospects than for software that attained higher reliability more recently. With a fixed-length window and unchanged PKs, accumulating successes can thus erode assurance: the conservative prediction approaches the model's lowest permitted next-demand success probability despite exceptionally favourable prior beliefs. The decline is avoided if engineering evidence allows the assessor to maintain the same confidence in the software meeting the reliability target over progressively longer windows encompassing all observed demands and the next demand.

Engineering investigations (e.g. of successive learned states) may justify treating reliability as having stabilised despite continued learning. Our analysis identifies conditions under which further successes improve or preserve assurance. Even so, continued successful testing brings the conservative prediction towards a ceiling set by the fixed window length and the software's reliability target for that window. Further evidence warranting greater prior confidence in meeting this target can improve predictions during testing, but cannot raise the ceiling.

This work extends earlier CBI methods for assessing the reliability of software with fixed reliability characteristics (including assessments incorporating prior confidence in the software being fault-free) and across changes in operating conditions. Our extensions accommodate dependence between successive operational outcomes without stipulating how reliability evolves. Outstanding challenges include developing practicable assessments using histories containing successes and failures, identifying alternative PKs that prevent declining assurance, distinguishing failure types with different safety consequences, accounting for uncertainty in operational records, and understanding how conservative claims behave when reliability has only approximately stabilised.

Our findings help assessors judge the prospects of a reliability-demonstration programme before committing to further testing. Comparing predictions under alternative evidence-supported beliefs and assumptions, and reassessing as experience grows, can guide further assurance work. A shortfall in demonstrated reliability may call for evidence
of learning effectiveness over longer sequences of demands or evidence of reliability stability, rather than simply more successful tests.

\appendix
\renewcommand{\thesection}{Appendix \Alph{section}}

\numberwithin{equation}{section}
\renewcommand{\theequation}{\Alph{section}.\arabic{equation}}
\renewcommand{\theHequation}{appendix.\Alph{section}.\arabic{equation}}

\section{ Proof of Theorem~\ref{thrm1}}
\label{app_prof_of_thrm1}
\begin{proof}
The proof proceeds in three steps:
\begin{description}
    \item[\hspace{0.5cm}\bfseries Step I:]
 Restrict the optimisation to feasible two-point priors with corresponding masses $\theta$ and $1-\theta$.

    \item[\hspace{0.5cm}\bfseries Step II:]
    Use the gradient of the objective function and the PK constraints to determine the optimal values for $q^{(n+1)}_{\sigma^{*(n)}1j}$ and $q^{(n+1)}_{(1-\sigma^{*(n)})1j}$ where $j=1,2$. Using these optimal values, optimal values for the $q$-variables that do not appear in the objective function can be deduced---this ensures that the likelihood of any other history that ends in the same $n$-th event as the observed history becomes zero. The optimal values for the remaining $q$-variables that appear in the objective function are determined using the gradient of the objective function w.r.t. the likelihood of the observed history $g(\vec{q}_j)$ for $j=1,2$.

    \item[\hspace{0.5cm}\bfseries Step III:]
    Construct the extremal support points $\qvstar_1$ and $\qvstar_2$ consistent with the $q$-values determined in step II, and derive the resulting objective function.
\end{description}
\noindent The proof proceeds in detail below.

\textbf{Step I:}  Begin by restricting the optimisation to
a two-point feasible prior.

For an observed history $\sigma^*\in U$, define $f(\Vec{q})=L_{\vec{\sigma}^*}(\vec{q})$ and $g(\Vec{q})=G_{\vec{\sigma}^*}(\vec{q})$. 
 \textbf{PKA\ref{pka1}} and \textbf{PKA\ref{pka2}} partition $\Theta_{\mathrm{feas}}
=
\left\{
\vec q\in\Theta:
L(\vec q)\geqslant l
\right\}$ into \begin{align*}
         &\Theta_1=\big\{\Vec{q}\in \Theta \mid\varepsilon \leqslant L(\Vec{q})\leqslant 1 \big\},\\&\Theta_2=\big\{\Vec{q}\in \Theta\mid l \leqslant L(\Vec{q})  <\varepsilon \big\},
 \end{align*} where $L_{\vec{\sigma}}$ and $L$ are defined in \eqref{eq_scenario_b} and \eqref{eq_scenario_a}, respectively. Let $\phi$ represent the objective function in \eqref{eq_obj}. From $\Theta_1$ consider only parameters satisfying $g(\vec q)\geqslant\delta$ for some $0<\delta<1-\varepsilon$; the end of the proof will show that this choice is not restrictive. Then, for such $\vec{q}_{j}\in\Theta_j$ ($j=1,2$), applying Proposition~2.2 of \cite{salako2026fixedpoint} allows us to restrict the form of the objective function to $\phi=\frac{\sum_{j=1}^{2}f(\Vec{q}_{ j})x_j}{\sum_{j=1}^{2}g(\Vec{q}_{ j})x_j}$, where $x_1=\theta, \,x_2 = 1-\theta$. Let $num=\sum_{j=1}^{2}f(\Vec{q}_{ j})x_j$ and $den=\sum_{j=1}^{2}g(\Vec{q}_{ j})x_j$.
 
 \textbf{Step II:} We now use the gradient of $\phi$ to determine
the boundary values at which the objective is minimised.

 For $\vec{q}_j
=
(
q_{1j}^{(1)},
q_{01j}^{(2)},
q_{11j}^{(2)},
\ldots,
q_{01j}^{(n+1)},
q_{11j}^{(n+1)}
)\in \Theta_j$, given an observed history $\vec{\sigma}^*$, differentiating $\phi$ w.r.t. $q^{(1)}_{1j}$ and $\, q^{(i)}_{\sigma^{*(i-1)}1j}$ for $i=2,\ldots,n$ yields \[ \dfrac{\partial \phi}{\partial q^{(1)}_{1j}}=\begin{cases}
\dfrac{g(\Vec{q}_{ j})x_j((1-{q}^{(n+1)}_{\sigma^{*(n)}1j})-\phi)}{q^{(1)}_{1j}den} \hspace{0.2cm}\text{ if }\,\,\sigma^{*(1)}=1\\\\\dfrac{-g(\Vec{q}_{ j})x_j((1-{q}^{(n+1)}_{\sigma^{*(n)}1j})-\phi)}{(1-q^{(1)}_{1j})den}\hspace{0.1cm}\text{ if }\,\,\sigma^{*(1)}=0 
  \end{cases}\]and
\[ \dfrac{\partial \phi}{\partial q^{(i)}_{\sigma^{*(i-1)}1j}}=\begin{cases}
\dfrac{g(\Vec{q}_{ j})x_j((1-{q}^{(n+1)}_{\sigma^{*(n)}1j})-\phi)}{q^{(i)}_{\sigma^{*(i-1)}1j}den} \hspace{0.2cm}\text{ if }\,\,\sigma^{*(i)}=1\\\\\dfrac{-g(\Vec{q}_{ j})x_j((1-{q}^{(n+1)}_{\sigma^{*(n)}1j})-\phi)}{(1-q^{(i)}_{\sigma^{*(i-1)}1j})den}\hspace{0.1cm}\text{ if }\,\,\sigma^{*(i)}=0 
  \end{cases}\]
   Similarly, 
  \begin{equation}
      \dfrac{\partial \phi}{\partial {q}^{(n+1)}_{\sigma^{*(n)}1j}} =\dfrac{-g(\Vec{q}_{ j})x_j}{den}\,.
  \label{eq_grad}  
  \end{equation}
The r.h.s. of \eqref{eq_grad} is non-positive and independent of \(q_{\sigma^{*(n)}1j}^{(n+1)}\), and is strictly negative whenever \(g(\vec q_j)>0\). Thus, for a support point with positive likelihood for the observed history, \(q_{\sigma^{*(n)}1j}^{(n+1)}\) should be made as large as possible, whatever the values of the other $q$ variables. For $\vec{q}\in\Theta$, let $\beta(\vec
q)$ be the probability of observing the outcome $\sigma^{*(n)}$ on the $n^{\mathrm{th}}$ demand; that is, the probability of the event $\{\Sigma^{(n)}=\sigma^{*(n)}\}$. For $\vec q_1\in\Theta_1$ we must have 
$\varepsilon\leqslant L(\Vec{q}_{1})\leqslant1$, equivalently, \begin{equation}
    \varepsilon\leqslant (1-\beta(\vec{q}_1))(1-{q}^{(n+1)}_{(1-\sigma^{*(n)})11})+\beta(\vec{q}_1)(1-q^{(n+1)}_{\sigma^{*(n)}11})\leqslant1\label{eq_thm1_ineq1}\end{equation} Note that $\phi$ is independent of ${q}^{(n+1)}_{(1-\sigma^{*(n)})11}$, so we can simplify \eqref{eq_thm1_ineq1} by choosing ${q}^{(n+1)}_{(1-\sigma^{*(n)})11}=0$. Thus, 
\begin{equation}
    \varepsilon\leqslant (1-\beta(\vec{q}_1))+\beta(\vec{q}_1)(1-q^{(n+1)}_{\sigma^{*(n)}11})\leqslant1\label{eq_thm1_ineq2}\end{equation}
Since a support point with \(\beta(\vec q_1)=0\) also has \(g(\vec q_1)=0\) and therefore does not contribute to the posterior objective, we consider \(\beta(\vec q_1)>0\). Then, \eqref{eq_thm1_ineq2} gives
\begin{equation}
     0\leqslant {q}^{(n+1)}_{\sigma^{*(n)}11}
\leqslant \dfrac{1-\varepsilon}{\beta(\vec{q}_1)}\label{eq_ineq_upperbound}
\end{equation}
We want to maximise
$q^{(n+1)}_{\sigma^{*(n)}11}$, so choose the value to be the upper bound in \eqref{eq_ineq_upperbound}, i.e. $q^{(n+1)}_{\sigma^{*(n)}11}
=
\frac{1-\varepsilon}{\beta(\vec{q}_1)}$.
The feasibility of this boundary with
$q^{(n+1)}_{\sigma^{*(n)}11}\leqslant 1$
is established below by the explicit support-point construction.

Note that $\beta(\vec{q}_1)=g(\vec{q}_1)+\alpha(\vec{q}_1)$ where $\alpha(\vec{q}_1)$ is the sum of the likelihoods of all possible histories ending in $\sigma^{*(n)}$, other than the observed history $\vec{\sigma}^{*}$. The remaining $q$-variables in $\vec{q}_1$ that do not appear
in $g(\vec{q}_1)$ can be altered (without changing the objective function value) so that the likelihood
of every other history ending in $\sigma^{*(n)}$ is zero\footnote{The following alterations are for the $q$-variables in $\vec{q}_1$ that do not appear in the objective function, thus do not affect the objective function value. Start with the likelihood of any history that is not the observed history but ends in $\sigma^{*(n)}$. \textbf {Step} $\mathbf{(i)}$ Beginning from the second term, check each term in that likelihood to see if there is any $q$ variable that does not appear in the likelihood $g(\vec{q}_1)$ of the observed history. If we find one, \textbf{step }$\mathbf{(ii)}$ check if the next term has a $q$ variable that appears in the likelihood $g(\vec{q}_1)$. If that is true or if there is no next term, then set the $q$ variable that is not in the expression $g(\vec{q}_1)$ to either $1$ or $0$ to ensure that the likelihood under consideration becomes zero. If, instead, the next term is also a $q$ variable that does not appear in the likelihood $g(\vec{q}_1)$, then move to that term and repeat \textbf{step $(i)$}. Repeat this recursive pair of steps for all other possible histories ending in $\sigma^{*(n)}$, until $g(\vec{q}_1)$ is the only nonzero likelihood among histories ending in $\sigma^{*(n)}$.}, implying $\alpha(\vec{q}_1)=0$.
We then have $\beta(\vec{q}_1)=g(\Vec q_1)$.
Consequently, $q^{(n+1)}_{\sigma^{*(n)}11}
=
\dfrac{1-\varepsilon}{g(\Vec q_1)}$. Analogously, for $\vec{q}_2\in\Theta_2$, we can derive $q^{(n+1)}_{\sigma^{*(n)}12}
=
\dfrac{1-l}{g(\Vec q_2)}$. Substituting $q^{(n+1)}_{\sigma^{*(n)}11}, 
q^{(n+1)}_{\sigma^{*(n)}12}$ into $\phi$ gives $$\phi
=
\dfrac{
(g(\vec{q}_1)-(1-\varepsilon))\theta
+
(g(\vec{q}_2)-(1-l))(1-\theta)
}{
g(\vec{q}_1)\theta+g(\vec{q}_2)(1-\theta)
}.$$
Differentiating with respect to $g(\vec{q}_j)$ yields
\[
\frac{\partial\phi}{\partial g(\vec{q}_j)}
=
\frac{x_j}
{g(\vec{q}_1)\theta+g(\vec{q}_2)(1-\theta)}
(1-\phi)
\geqslant0.
\]
Hence, viewed as a function of $g(\vec{q}_j)$, $\phi$ is minimised by
decreasing $g(\vec{q}_j)$ as far as the corresponding
PK constraints permit. Since we require $q^{(n+1)}_{\sigma^{*(n)}11}
=
\dfrac{1-\varepsilon}{g(\vec{q}_1)}$ and $
q^{(n+1)}_{\sigma^{*(n)}12}
=
\dfrac{1-l}{g(\vec{q}_2)}$ to be probability values,  $g(\vec{q}_1)$ and $g(\vec{q}_2)$ can only be made as small as 
$1-\varepsilon$ and $1-l$, respectively. This makes  $q^{(n+1)}_{\sigma^{*(n)}11}=q^{(n+1)}_{\sigma^{*(n)}12}=1$.
We show in Step III that we can construct $\vec{q}_1$ and $\vec{q}_2$ such that $g(\vec{q}_1)=1-\varepsilon$ and $g(\vec{q}_2)=1-l$.

\textbf{Step III:} It remains to construct feasible support points
attaining the boundary values identified in Step II and to verify the
PK constraints. Let \[
a_j=
\begin{cases}
(1-\varepsilon)^{1/n}, & j=1,\\
(1-l)^{1/n}, & j=2.
\end{cases}
\]
For $j=1,2$, choose
\begin{align*}
q^{(1)}_{1j}&=\begin{cases}a_j,\quad\hspace{0.65cm} \text{if }\sigma^{*(1)}=1,\\1-a_j,\quad\ \text{if }\sigma^{*(1)}=0,\end{cases}
\\[2pt]
q^{(i)}_{\sigma^{*(i-1)}1j}&=\begin{cases}a_j,\quad\hspace{0.68cm} \text{if }\sigma^{*(i)}=1,\\1-a_j,\quad\ \text{if }\sigma^{*(i)}=0,\end{cases}
\end{align*}
where $i=2,\ldots,n$. Denote these choices as $\qstar^{(1)}_{1j}$ and $\qstar^{(i)}_{\sigma^{*(i-1)}1j}$.

It follows that the likelihood of the observed history $\vec{\sigma}^*$ is $g(\vec{q}_j)
=
a_j^n$. Hence, $g(\vec{q}_1)=1-\varepsilon,
\,\,
g(\vec{q}_2)=1-l$, implying 
\[
q^{(n+1)}_{\sigma^{*(n)}11}
=
\frac{1-\varepsilon}{g(\vec{q}_1)}
=1,
\qquad
q^{(n+1)}_{\sigma^{*(n)}12}
=
\frac{1-l}{g(\vec{q}_2)}
=1.
\] Denote these choices as $\qstar^{(n+1)}_{\sigma^{*(n)}11}$ and $\qstar^{(n+1)}_{\sigma^{*(n)}12}$. Denote the earlier choices of $q^{(n+1)}_{(1-\sigma^{*(n)})11}=q^{(n+1)}_{(1-\sigma^{*(n)})12}=0$ as $\qstar^{(n+1)}_{(1-\sigma^{*(n)})11}$ and $\qstar^{(n+1)}_{(1-\sigma^{*(n)})12}$. 
The other $q$-variables that do not appear in the likelihood are chosen as described in Step II to make $\alpha(\vec{q}_j)$ zero. Altogether, these $q$-variables form the optimal support locations $\qvstar_j
=
\left(
\qstar_{1j}^{(1)},
\qstar_{01j}^{(2)},
\qstar_{11j}^{(2)},
\ldots,
\qstar_{01j}^{(n+1)},
\qstar_{11j}^{(n+1)}
\right)$ for $j=1,2$. Therefore,
$$f(\qvstar_1)
=
g(\qvstar_1)(1-\qstar^{(n+1)}_{\sigma^{*(n)}11})=
f(\qvstar_2)
=
g(\qvstar_2)(1-\qstar^{(n+1)}_{\sigma^{*(n)}12})=0.$$
The marginal success probability at support
point $j$ is
\[\begin{aligned}
L(\qvstar_j)
&=
(1-g(\qvstar_j))
\left(
1-\qstar^{(n+1)}_{(1-\sigma^{*(n)})1j}
\right)
+
g(\qvstar_j)
\left(
1-\qstar^{(n+1)}_{\sigma^{*(n)}1j}
\right)\\
&=
1-g(\qvstar_j).
\end{aligned}\]
Hence, $L(\qvstar_1)
=
1-(1-\varepsilon)
=
\varepsilon$ and $
L(\qvstar_2)
=
1-(1-l)
=
l$. Consequently, the support points $\qvstar_1\in\Theta_1,
\,\,
\qvstar_2\in\Theta_2$, satisfy
\textbf{PKA\ref{pka1}} and
\textbf{PKA\ref{pka2}}.
Thus, $
\theta g(\qvstar_1)+(1-\theta)g(\qvstar_2)>0$ and
\[
\phi
=
\frac{
\theta f(\qvstar_1)+(1-\theta)f(\qvstar_2)
}{
\theta g(\qvstar_1)+(1-\theta)g(\qvstar_2)
}
=0.
\]
Since $\phi$ is nonnegative for every admissible prior, zero is the
infimum. This means our initial restriction to ``positive likelihood'' parameters in $\Theta_1$ still gives the global infimum.
\end{proof}

\section{Proof of Theorem~\ref{thrm3}}
\label{app_prof_of_thrm3}
\begin{proof}
The proof proceeds in three steps:
\begin{description}
    \item[\hspace{0.5cm}\bfseries Step I:]
    Restrict the optimisation to feasible two-point priors with corresponding masses $1-\theta$ and $\theta$. Define demand-wise success probabilities $s_{ij}$ for $i=1,\ldots,n,\, j=1,2$ and next-demand success probabilities $s_j$ for $j=1,2$, pre-window success probabilities $u_j$ and within-window success probabilities $v_j$.

    \item[\hspace{0.5cm}\bfseries Step II:]
    Use the PK constraints and the gradient of the objective function
    to determine the optimal values of $s_j,\,u_j$ and $v_j$, hence the optimal values for the $q$-variables that appear in both the objective function and the PK constraints, i.e. $q^{(1)}_{1j},\,\{q^{(i)}_{01j}\}_{i=2}^{n+1}$ for $j=1,2$.

    \item[\hspace{0.5cm}\bfseries Step III:]
    Construct extremal support points $\qvstar_1$ and $\qvstar_2$ consistent with the optimal $q$-values in step II, while choosing optimal values for the remaining $q$-variables that do not appear in the objective function. Finally, derive the
    resulting conservative posterior probability.
\end{description}
\noindent The proof proceeds in detail.

\textbf{Step I:} By Proposition~2.2 of
\cite{salako2026fixedpoint}, it suffices to consider two support
points $\vec q_1$ and $\vec q_2$ with prior masses $1-\theta$ and
$\theta$, respectively.

For each support point $\vec{q}_j$, $j=1,2$, define demand-wise success probabilities
\begin{align*}
s_{1j}:=&1-q^{(1)}_{1j},
\\
s_{ij}:=&1-q^{(i)}_{01j},
\text{ for }  i=2,\ldots,n,
\\ s_j:=&1-q^{(n+1)}_{01j}.  
\end{align*}
By the assumed bounds $a,b$ on the demand-wise success probabilities, we have \begin{equation}\label{eq_success_bound}
    a\leqslant s_{ij}\leqslant b, \quad a\leqslant s_j\leqslant b
\end{equation}

The window consists of the most recent $(w-1)$ observed successful
demands together with a success on demand $(n+1)$.
Define the likelihoods of the observed failure-free demands before the window as
\begin{align}
u_j
&:=
\prod_{i=1}^{n-w+1}s_{ij},
\label{eq_thm3_uj}\end{align} and within the window as\begin{align}
v_j
&:=
\prod_{i=n-w+2}^{n}s_{ij},
\label{eq_thm3_vj}
\end{align}
with empty products equal to $1$ and empty index ranges omitted. Hence,
\begin{equation}
 \label{eq_uv_bound}
a^{n-w+1}\leqslant u_j\leqslant b^{n-w+1},
\qquad
a^{w-1}\leqslant v_j\leqslant b^{w-1}   
\end{equation}
Since $\vec{\sigma}^*$ has no failures, the likelihood of the
observed history at support point $\vec q_j$ is $G_{\vec{\sigma}^*}(\vec q_j)=u_jv_j$, while the joint probability of the observed history followed by
success on the $(n+1)^{\mathrm{th}}$ demand is $L_{\vec{\sigma}^*}(\vec q_j)=u_jv_js_j$. The success probability associated with the recent window is $v_js_j$. Under \textbf{PKC\ref{pkc1}} and \textbf{PKC\ref{pkc2}}, the two
support points satisfy
\[
l_1\leqslant v_1s_1<\varepsilon,
\qquad
\varepsilon\leqslant v_2s_2\leqslant l_2,
\]
with prior masses $1-\theta$ and $\theta$, respectively.
Consequently, the objective function in \eqref{eq_obj3} reduces to
\begin{equation}
\phi_n
=
\frac{
(1-\theta)u_1v_1s_1
+
\theta u_2v_2s_2
}{
(1-\theta)u_1v_1
+
\theta u_2v_2
}.
\label{eq_thm3_phi_uvs}
\end{equation}

\textbf{Step II:} We now determine the optimal values of
$s_j$, $u_j$, and $v_j$ in \eqref{eq_thm3_phi_uvs}. Let $den$ denote the denominator of
\eqref{eq_thm3_phi_uvs} and let $x_1=1-\theta,
\,\,
x_2=\theta$. For fixed $u_j$ and $v_j$,
\[
\frac{\partial\phi_n}{\partial s_j}
=
\frac{x_ju_jv_j}{den}>0.
\]
Hence, $\phi_n$ is increasing in each $s_j$, so the next-demand
success probabilities should be made as small as permitted by the
corresponding PK and probability constraints.

For the support point in the lower PK band, we must have $$l_1\leqslant v_1s_1<\varepsilon,$$
so that $s_1\geqslant\frac{l_1}{v_1}$. Recall $l_1=a^w$ and $v_1\geqslant a^{w-1}$ by \eqref{eq_uv_bound}, so that $l_1/v_1\leqslant a$. Since $s_1\geqslant a$ by \eqref{eq_success_bound}, reducing $s_1$ to $a$ preserves feasibility because $l_1=a^w\leqslant v_1a\leqslant v_1s_1<\varepsilon$. Hence, the optimal $s_1$ value is
\begin{equation}\label{eq_thrm3_s1star}
 s_1^*=\max\left\{\frac{l_1}{v_1},\,a\right\}=a\,.   
\end{equation}

For the support point in the upper PK band, we have $$\varepsilon\leqslant v_2 s_2\leqslant l_2,$$ thus $s_2\geqslant\frac{\varepsilon}{v_2}$. Recall $l_2=b^{w}$ and $v_2\leqslant b^{w-1}$ by \eqref{eq_uv_bound} while $s_2\geqslant a$ by \eqref{eq_success_bound}. Whenever $s_2=\varepsilon/v_2$ prevents further reduction in $s_2$ above $a$, increasing $v_2$ (if not already at its upper bound) and correspondingly decreasing $s_2$ preserves the numerator of \eqref{eq_thm3_phi_uvs} while increasing its denominator. It follows that
\begin{equation}
s_2^*
=
\max\left\{
a,\frac{\varepsilon}{b^{w-1}}
\right\}.
\label{eq_thm3_s2star}
\end{equation}
\eqref{eq_thrm3_s1star} and \eqref{eq_thm3_s2star} give the two cases stated in Theorem~\ref{thrm3}.

\paragraph{Case 1:} assume $\max\{
a,\frac{\varepsilon}{b^{w-1}}
\}= a $ (i.e. $\varepsilon\leqslant ab^{w-1})$ and consider \eqref{eq_thm3_s2star}, so that $s_1^*=s_2^*=a$. Since \eqref{eq_thm3_phi_uvs} is a weighted average of $s_1$ and
$s_2$, we get $\phi_n^*=a$. The feasibility of support points attaining this value is verified in
Step III.

\paragraph{Case 2:} assume $\max\{
a,\frac{\varepsilon}{b^{w-1}}
\}= \frac{\varepsilon}{b^{w-1}}>a $ (i.e. $\varepsilon> ab^{w-1})$ and consider \eqref{eq_thm3_s2star}, so that \begin{equation}
s_1^*=a,
\quad
s_2^*
=
\frac{\varepsilon}{b^{w-1}}.
\label{eq_thm3_sstars}
\end{equation}

For fixed $v_j$ and $s_j$, differentiation of
\eqref{eq_thm3_phi_uvs} with respect to $u_j$ gives
\[
\frac{\partial\phi_n}{\partial u_j}
=
\frac{x_jv_j}{den}
\left(s_j-\phi_n\right).
\]
Since \eqref{eq_thm3_phi_uvs} is a weighted average of $s_1$ and
$s_2$, and $s_1<s_2$, we have $s_1<\phi_n<s_2$. Consequently, $\frac{\partial\phi_n}{\partial u_1}<0,
\,\,
\frac{\partial\phi_n}{\partial u_2}>0$. This means $\phi_n$ is minimised by maximising $u_1$ and minimising $u_2$. From \eqref{eq_uv_bound} we get
\begin{equation}
u_1^*=b^{n-w+1},
\qquad
u_2^*=a^{n-w+1}.
\label{eq_thm3_ustars}
\end{equation}

It remains to determine the optimal values for $v_1$ and $v_2$. Again, since $s_1<\phi_n<s_2$,
\[
\frac{\partial\phi_n}{\partial v_1}
=
\frac{x_1u_1}{den}
\left(s_1-\phi_n\right)<0.
\]
Hence, $\phi_n$ is minimised by making $v_1$ as large as possible. From \eqref{eq_uv_bound}, $v_1\leqslant b^{w-1}$.
Under the present case $\varepsilon> ab^{w-1}$, choosing $v_1=b^{w-1}$ ensures that the lower-band PK requirement
$v_1s_1<\varepsilon$ is satisfied because $s_1^*=a$; i.e. $v_1s_1^*=b^{w-1}a<\varepsilon$. Thus,
\begin{equation}
v_1^*=b^{w-1}
\label{eq_thm3_v1star}
\end{equation}
For the upper PK band, $v_2s_2^*\geqslant\varepsilon$. Since $s_2^*=\varepsilon/b^{w-1}$, we have $v_2\geqslant b^{w-1}$. Together with \eqref{eq_uv_bound}, this gives
\begin{equation}
v_2^*=b^{w-1}
\label{eq_thm3_v2star}
\end{equation}
\textbf{Step III:} We now construct support points attaining the
worst-case success probabilities identified in Step II.

For Case~1, where $\varepsilon\leqslant ab^{w-1}$, Step II gives
$s_1^*=s_2^*=a$. From $\varepsilon\leqslant ab^{w-1}$ we know that $\varepsilon<a$. Also recall that $l_1=a^w<\varepsilon$ and $l_2=b^{w}$. Thus, we may choose $v_1$ and $v_2$ to satisfy the PK bands as follows\[
v_1\in
\left[a^{w-1},\frac{\varepsilon}{a}\right),
\quad
v_2\in
\left[\frac{\varepsilon}{a},b^{w-1}\right],
\]
so that $l_1\leqslant v_1a<\varepsilon$ and $\varepsilon\leqslant v_2a\leqslant l_2$. For $u_1$ and $u_2$, one can choose any value within the feasible interval in \eqref{eq_uv_bound}. Since every admissible next-demand success probability is bounded
below by $a$ (see \eqref{eq_success_bound}), no posterior value smaller than $a$ is possible.
Therefore, the worst-case posterior probability of success is $\phi_n^*=a$.

Now consider Case~2, where $\varepsilon> ab^{w-1}$. From Step II,
we obtained \[
s_1^*=a,
\quad
u_1^*=b^{n-w+1},
\quad
v_1^*=b^{w-1},
\]
\[
s_2^*=\frac{\varepsilon}{b^{w-1}},
\quad
u_2^*=a^{n-w+1},
\quad
v_2^*=b^{w-1}.
\]

These values are attained by choosing the support points
$\qvstar_1$ and $\qvstar_2$ as follows. 


\[
\begin{aligned}
1-\qstar_{1j}^{(1)}
=&\,
\begin{cases}
b, & j=1,\\
a, & j=2,\quad w\leqslant n,\\
b, & j=2,\quad w=n+1,
\end{cases}
\\[1ex]
1-\qstar_{01j}^{(i)}
=&\,
\begin{cases}
b,
& j=1,\quad i=2,\ldots,n,\\
a,
& j=2,\quad i=2,\ldots,n-w+1,\\
b,
& j=2,\quad i=\max\{2,n-w+2\},\ldots,n,\\
a,
& j=1,\quad i=n+1,\\
\dfrac{\varepsilon}{b^{w-1}},
& j=2,\quad i=n+1.
\end{cases}
\end{aligned}
\]
The remaining components of $\qvstar_j$, that is
$\qstar_{11j}^{(i)}$ for $i=2,\ldots,n+1$, do not affect either the
objective function or the window-based PK constraints and may therefore be chosen arbitrarily in
$[0,1]$. Hence, \begin{align}
G_{\vec{\sigma}^*}(\qvstar_1)
&=
u_1^*v_1^*
=
b^{n-w+1}b^{w-1}
=
b^n,
\label{eq_thm3_G1}\\
L_{\vec{\sigma}^*}(\qvstar_1)
&=
u_1^*v_1^*s_1^*
=
ab^n,
\label{eq_thm3_L1}\\
G_{\vec{\sigma}^*}(\qvstar_2)
&=
u_2^*v_2^*
=
a^{n-w+1}b^{w-1},
\label{eq_thm3_G2}\\
L_{\vec{\sigma}^*}(\qvstar_2)
&=
u_2^*v_2^*s_2^*
=
a^{n-w+1}\varepsilon.
\label{eq_thm3_L2}
\end{align}

Since $l_1=a^w\leqslant ab^{w-1}= v_1^*s_1^*< \varepsilon$ and $\varepsilon\leqslant v_2^*s_2^*
=\varepsilon\leqslant  b^w=l_2$,
the two support points satisfy
\textbf{PKC\ref{pkc1}} and
\textbf{PKC\ref{pkc2}}.

Substituting \eqref{eq_thm3_G1}--\eqref{eq_thm3_L2} and the prior
masses $1-\theta$ and $\theta$ into
\eqref{eq_thm3_phi_uvs} gives
\[
\phi_n^*
=
\frac{
ab^n(1-\theta)
+
a^{n-w+1}\varepsilon\theta
}{
b^n(1-\theta)
+
a^{n-w+1}b^{w-1}\theta
}.
\]

Combining Cases~1 and~2,
\[
\phi_n^*
=
\begin{cases}
a,
&
\varepsilon\leqslant ab^{w-1},
\\[2mm]
\dfrac{
ab^n(1-\theta)
+
a^{n-w+1}\varepsilon\theta
}{
b^n(1-\theta)
+
a^{n-w+1}b^{w-1}\theta
},
&
\varepsilon> ab^{w-1}.
\end{cases}
\]
\end{proof}

\subsection{Asymptotics of Theorem~\ref{thrm3} Solution}\label{app_prof_of_thmr3_convergence}
\begin{proof}
 For fixed $w$, from Theorem~\ref{thrm3}, if $\varepsilon\leqslant ab^{w-1}$, then $\phi^*_n=a$ for all $n$ and the result is immediate. The non-trivial value of the conservative posterior probability of success  is given by $\phi_n^*
=
\frac{
ab^{n}(1-\theta)
+
 a^{n-w+1}\varepsilon \theta
}{
b^{n}(1-\theta)
+ a^{n-w+1}b^{w-1} \theta}$ for $\varepsilon > ab^{w-1}$. Let $\varepsilon=\rho b^w$ for $\rho\in(a/b,1)$, then $\phi^*_n$ becomes $\phi_n^*
=
\frac{
ab^{n}(1-\theta)
+
 a^{n-w+1}\rho b^w \theta
}{
b^{n}(1-\theta)
+
 a^{n-w+1}b^{w-1} \theta}$. Thus, $\phi_n^*
=
\frac{aA_n+\rho b B_n}{A_n+B_n}$, where $A_n=b^n(1-\theta)$ and $B_n=a^{n-w+1}b^{w-1}\theta$. This means, $\phi_n^*$ is a convex combination of $a$ and
$\rho b$ where $a<\rho b$, and therefore $a\leqslant \phi_n^*\leqslant \rho b$. To determine the limiting value of $\phi^*_n$, observe that
\begin{align*}
\frac{B_n}{A_n}
=
\frac{a^{n-w+1}b^{w-1}\theta}
     {b^n(1-\theta)}=
\frac{\theta}{1-\theta}
a^{1-w}b^{w-1}
\left(\frac{a}{b}\right)^n.
\end{align*}
Since $0<a<b<1$, we have $\lim_{n\to\infty} \left({a}/{b}\right)^n\longrightarrow 0$, and consequently, because $0<\theta<1$, $\lim\limits_{n\to\infty} B_n/A_n\longrightarrow 0$.
Dividing the numerator and denominator of $\phi_n^*$ by
$A_n$ gives
\[
\phi_n^*
=
\frac{a+\rho b(B_n/A_n)}
     {1+(B_n/A_n)}.
\]
Therefore, $\lim_{n\to\infty}\phi_n^*=a$. Monotonicity of the convergence follows because $(a/b)^n$ is monotonic in $n$ and 
\[
\phi^*_n=a+(\rho b-a)\frac{(B_n/A_n)}{1+(B_n/A_n)}
\]
is monotonic in $B_n/A_n$.
\end{proof}

\section{Proof of Theorem~\ref{thrm4}}
\label{app_prof_of_thrm4}
\begin{proof}
The proof proceeds in three steps:
\begin{description}
    \item[\hspace{0.5cm}\bfseries Step I:]
     Restrict the optimisation to the class of feasible two-point priors and express the
    objective function in terms of success
    probabilities $y_1$ and $y_2$ with corresponding masses  $1-\theta$ and $\theta$.

    \item[\hspace{0.5cm}\bfseries Step II:] Using the gradient of the objective function and PK constraints, 
    determine the optimal value for $y_2$, hence the optimal value for the support location $q_{012}$ in the upper PK band.

    \item[\hspace{0.5cm}\bfseries Step III:]
   Apply step II again to $y_1$ instead to determine the optimal value for $q_{011}$, and derive the resulting conservative posterior probability.
\end{description}
\noindent The proof proceeds in detail below.

\textbf{Step I:}
By Proposition~2.2 of \cite{salako2026fixedpoint}, the optimisation
may be restricted to a class of two-point feasible priors, with masses
$1-\theta$ and $\theta$ in the lower and upper PK bands,
respectively. Given a support location $\vec q_j=(q_{01j},q_{11j})$, let the corresponding success probabilities be denoted by $y_j:=1-q_{01j}$ for $j=1,2$. For the observed failure-free history $\vec{\sigma}^*$, the likelihood of the observed
history and the joint probability of the observed history followed by
success on demand $(n+1)$ at support point $j$ are $G_{\vec{\sigma}^*}(\vec q_j)=y_j^n$ and $
L_{\vec{\sigma}^*}(\vec q_j)=y_j^{n+1}$, respectively. The PK constraints require \begin{equation}
    \label{eq_window_prob_bound}
l_1\leqslant y_1^w<\varepsilon,\quad \varepsilon\leqslant y_2^w\leqslant l_2.\end{equation}
Hence, the objective function becomes
\begin{equation}
\label{eq_thm4_twopoint_y}
\phi_n(y_1,y_2)
=
\frac{
(1-\theta)y_1^{n+1}
+
\theta y_2^{n+1}
}{
(1-\theta)y_1^n
+
\theta y_2^n
}
\end{equation}

\textbf{Step II:}
Let the denominator of \eqref{eq_thm4_twopoint_y} be denoted by
$den$. Differentiating $\phi_n$ with respect to $y_2$ gives
\begin{align}
\frac{\partial\phi_n}{\partial y_2}
&=
\frac{
\theta y_2^{n-1}
}{
den
}
\left(
(n+1)y_2-n\phi_n
\right).
\label{eq_thm4_grad_y2}
\end{align}
Since \eqref{eq_thm4_twopoint_y} is a weighted average of $y_1$ and
$y_2$, and $y_1<y_2$, we have $y_1<\phi_n<y_2$. Therefore, $(n+1)y_2-n\phi_n >y_2>0$,
and hence $\frac{\partial\phi_n}{\partial y_2}>0$. Thus, $\phi_n$ is minimised by choosing $y_2$ as small as possible. Since success probabilities are bounded, i.e. $a\leqslant y_j\leqslant b$, and $\varepsilon \leqslant y_2^{w}$ by \eqref{eq_window_prob_bound}, we choose $y_2=\max\{a,\,\varepsilon^{1/w}\}$.  Consequently,
\begin{equation}
\label{eq_thm4_y2star}
y_2^*=\varepsilon^{1/w},
\end{equation} because $l_1=a^w<\varepsilon$.

Substituting \eqref{eq_thm4_y2star} into
\eqref{eq_thm4_twopoint_y} gives the objective function in terms of $y_1$
\begin{equation}
\label{eq_thm4_reduced_y}
F_n(y_1)
=
\frac{
(1-\theta)y_1^{n+1}
+
\theta\varepsilon^{(n+1)/w}
}{
(1-\theta)y_1^n
+
\theta\varepsilon^{n/w}
},
\end{equation}
where $l_1^{1/w}\leqslant y_1<\varepsilon^{1/w}$.

\textbf{Step III:}
Differentiating \eqref{eq_thm4_reduced_y} with respect to $y_1$
gives
\begin{equation}
\label{eq_thm4_Fprime}
F_n'(y_1)
=
\frac{
(1-\theta)y_1^{n-1}
}{
\left[
(1-\theta)y_1^n+\theta\varepsilon^{n/w}
\right]^2
}
H_n(y_1),
\end{equation}
where
\begin{equation}
\label{eq_thm4_H}
H_n(y_1)
=
(1-\theta)y^{n+1}_1
+
\theta\varepsilon^{n/w}
\left(
(n+1)y_1-n\varepsilon^{1/w}
\right)
\end{equation}
The factor multiplying $H_n(y_1)$ in
\eqref{eq_thm4_Fprime} is strictly positive. Hence, the sign of
$F_n'(y_1)$ is determined by the sign of $H_n(y_1)$. Differentiating \eqref{eq_thm4_H} gives
\[
H_n'(y_1)
=
(n+1)
\left[
(1-\theta)y^n_1+\theta\varepsilon^{n/w}
\right]
>0.
\]
Thus, $H_n$ is strictly increasing. Moreover, from \eqref{eq_thm4_H}, $H_n(0)
=
-n\theta\varepsilon^{(n+1)/w}
<0$ and $H_n(\varepsilon^{1/w})
=
\varepsilon^{(n+1)/w}
>0$. Therefore, \textit{intermediate value theorem} (IVT) guarantees the existence of a unique $\tilde y_{1n}
\in
(0,\varepsilon^{1/w})$ such that $H_n(\tilde y_{1n})=0$. Since $H_n$ is strictly increasing, then $F_n'(y_1)<0$ for $y_1<\tilde y_{1n}$
and $F_n'(y_1)>0$ for $y_1>\tilde y_{1n}$. Hence, $F_n$ decreases up to $\tilde y_{1n}$ and increases
thereafter. Its minimum over the feasible interval $l_1^{1/w}\leqslant y_1<\varepsilon^{1/w}$ is therefore attained at
\begin{equation}
\label{eq_thm4_y1star_proof}
y_1^*
=
\max\left\{
l_1^{1/w},
\tilde y_{1n}
\right\}
\end{equation}

Substituting \eqref{eq_thm4_y2star} and \eqref{eq_thm4_y1star_proof} into
\eqref{eq_thm4_twopoint_y} gives
\[
\phi_n^*
=
\frac{
(1-\theta)(y_1^*)^{n+1}
+
\theta(y_2^*)^{n+1}
}{
(1-\theta)(y_1^*)^n
+
\theta(y_2^*)^n
}.
\] So, $\qstar_{01j}=1-y_j^*$ and $\qstar_{11j}\in[0,1]$ for $ j=1,2$.
Note that for a failure-free history $\vec{\sigma}^*$, neither the objective function nor the
window-based PK constraints involve $q_{11j}$. Hence,
$\qstar_{11j}$ may be chosen arbitrarily in $[0,1]$. Therefore, the worst-case support locations are $\qvstar_j=(\qstar_{01j},\qstar_{11j})
\in\widetilde{\Theta}$ for $j=1,2$.
\end{proof}

\subsection{Asymptotics of Theorem~\ref{thrm4} Solution}\label{app_convergnce_thm4}
\begin{proof}

Let $r=\varepsilon^{1/w}$, and for a fixed $y_1\in[l_1^{1/w},\,\varepsilon^{1/w})$, let $N_n(y_1)
=
(1-\theta)y_1^{n+1}
+
\theta r^{n+1}$ and $D_n(y_1)
=
(1-\theta)y_1^n
+
\theta r^n$.
Then $F_n(y_1)
=
\frac{N_n(y_1)}{D_n(y_1)}$. Since $D_n(y_1)>0$ and $D_{n+1}(y_1)>0$, the sign of
$F_{n+1}(y_1)-F_n(y_1)$ can be deduced from the sign of the determinant
\[
\Delta_n(y_1)
=
\begin{vmatrix}
N_{n+1}(y_1) & N_n(y_1)\\[1mm]
D_{n+1}(y_1) & D_n(y_1)
\end{vmatrix}.
\]
Using the multilinearity and antisymmetry of the determinant,
together with the fact that a determinant vanishes when two of its columns are proportional, we obtain
\[
\Delta_n(y_1)
=
\theta(1-\theta)y_1^nr^n(r-y_1)^2
\geqslant0.
\]
Hence, $F_{n+1}(y_1)\geqslant F_n(y_1)$ for every admissible $y_1$. Since the feasible interval $l_1^{1/w}\leqslant y_1<r$ does not depend on $n$, taking infima gives
\[
\phi_{n+1}^*
=
\inf_{y_1} F_{n+1}(y_1)
\geqslant
\inf_{y_1} F_n(y_1)
=
\phi_n^*.
\]
Therefore, for fixed $w$, the sequence $\{\phi_n^*\}_{n\ge w-1}$ is non-decreasing.

Moreover,
\[
F_n(y_1)
=
\frac{
(1-\theta)y_1^ny_1+\theta r^nr
}{
(1-\theta)y_1^n+\theta r^n
},
\]
so $F_n(y_1)$ is a weighted average of $y_1$ and $r$ where $y_1<r$. Thus, $y_1\leqslant F_n(y_1)\leqslant r$, and 
consequently, $
0\leqslant\phi_n^*\leqslant r$. Therefore, $\{\phi_n^*\}$ is non-decreasing and bounded above, and hence
converges.

It remains to identify its limit. Let $\tilde y_{1n}$ denote the
unique solution of
\begin{equation}
  (1-\theta)y_1^{n+1}
+
\theta r^n\bigl((n+1)y_1-nr\bigr)
=
0  \label{eq_root_eq}
\end{equation}
and let $\tilde t_n={\tilde y_{1n}}/{r}$. Dividing the root equation, \eqref{eq_root_eq} by $r^{n+1}$ gives $(1-\theta)\tilde t_n^{\,n+1}
+
\theta\bigl((n+1)\tilde t_n-n\bigr)
=
0$. Rearranging then gives $$n-(n+1)\tilde t_n
=
\frac{1-\theta}{\theta}
\tilde t_n^{\,n+1}.$$
Since $0<\tilde t_n<1$, we have
$0<\tilde t_n^{\,n+1}<1$. Therefore,
\[
0
<
n-(n+1)\tilde t_n
<
\frac{1-\theta}{\theta},
\]
which implies $\frac{
n-\frac{1-\theta}{\theta}
}{
n+1
}
<
\tilde t_n
<
\frac{n}{n+1}$. Both bounds converge to $1$ as $n\longrightarrow\infty$. Hence, by the squeeze
theorem,
$\tilde t_n\longrightarrow1$. This implies $\tilde y_{1n}
=
r\tilde t_n
\longrightarrow r$. Since $y_1^*
=
\max\left\{
l_1^{1/w},\tilde y_{1n}
\right\}$,
and both $l_1^{1/w}<r$ and $\tilde y_{1n}<r$ hold, it follows that $y_1^*<r$ and $y_1^*\longrightarrow r$. Finally, $\phi_n^*$ is a weighted average of $y_1^*$ and $r$, so $y_1^*
\leqslant
\phi_n^*
\leqslant
r$. Taking limits and applying the squeeze theorem gives $\lim_{n\to\infty}\phi_n^*
=
r
=
\varepsilon^{1/w}$.
\end{proof}

\bibliographystyle{cas-model2-names}

\bibliography{cas-refs}





\end{document}